\documentclass[a4paper,fleqn]{cas-dc}

\usepackage{pgfplots} 
\usepackage{longtable} 
\usepackage[online]{threeparttablex} 
\usepackage{array} 
\usepackage{amsmath}
\usepackage{lineno}
\usepackage{etoolbox}

\pretocmd\equation{\linenomath}{}{}
\apptocmd\endequation{\endlinenomath}{}{}

\usepackage{rotating}
\usepackage{caption}
\usepackage{subcaption}

\newcommand{\micron}{\qty{}{\micro\meter} }
\newcommand{\microns}{\qty{}{\micro\meter}}

\usepackage{hyperref}
\hypersetup{colorlinks=true,linkcolor=blue, citecolor=blue,  linktocpage}

\newcommand\inputpgf[2]{{
		\let\includegraphicsWithoutPath\includegraphics
		\renewcommand{\includegraphics}[2][]{\includegraphicsWithoutPath[##1]{#1/##2}}
		\input{#1/#2}
}}
\pgfplotsset{compat=1.17} 

\usepackage{adjustbox} 
\usepackage{printlen} 

\usepackage{supertabular} 
\usepackage{booktabs} 

\usepackage{xcolor} 

\usepackage{siunitx} 

\usepackage[authoryear]{natbib}

\def\tsc#1{\csdef{#1}{\textsc{\lowercase{#1}}\xspace}}
\tsc{WGM}
\tsc{QE}

\usepackage{placeins}

\begin{document}
\let\WriteBookmarks\relax
\def\floatpagepagefraction{1}
\def\textpagefraction{.001}

\shorttitle{}    

\shortauthors{}  

\title [mode = title]{Compositional mapping of Saturn's mid-sized icy moon Dione.}  



%

\author[1]{M. Galinier}[orcid=0000-0001-7920-0133]



\ead{marjorie.galinier@inaf.it}



\affiliation[1]{organization={Istituto di Astrofisica e Planetologia Spaziali, Istituto Nazionale di Astrofisica},
            addressline={via del Fosso del
            	Cavaliere, 100}, 
            city={Rome},
            postcode={00133},
            country={Italy}}

\affiliation[2]{organization={Sapienza University of Rome},
            addressline={P.za Aldo Moro 5}, 
            city={Rome},
            postcode={00185},
            country={Italy}}

\author[1]{M. Ciarniello}


\ead{mauro.ciarniello@inaf.it}



            
\author[1]{G.~Filacchione}


\ead{gianrico.filacchione@inaf.it}

\author[1]{A.~Raponi}

\ead{andrea.raponi@inaf.it}

\author[1]{V.~ Galluzzi}


\ead{valentina.galluzzi@inaf.it}

\author[1]{E.~D’Aversa}


\ead{emiliano.daversa@inaf.it}

\author[1,2]{B.~Gorga}


\ead{beatrice.gorga@inaf.it}

\cortext[1]{Corresponding author}



\begin{abstract}
Saturn's icy moons are characterised by icy surfaces affected by endogenous activity and exogenous processes, such as cratering events, UV irradiation, accumulation of E-ring particles, and weathering from the interaction with solar wind particles, interplanetary dust, and energetic particles trapped in Saturn's magnetosphere. The agents darkening the surfaces of Saturn’s icy moons are possibly the same over the whole Saturn system, yet there is no consensus to date on what these darkening agents are. Exploiting the VIMS dataset of spatially resolved spectra, we aimed to determine a potential composition of the agents contaminating Dione's surface and to deduce the mechanisms leading to the darkening of Saturn's moons. Relying on previous works and developing new filtering steps, we produced updated photometrically corrected spectral maps of Dione at full VIMS spectral resolution for the first time. The maps were sampled at intervals of 0.5$^{\circ}$ in a longitude and latitude grid, resulting in a spatial resolution of 4.5 km/bin at the equator for Dione. Then, we applied a well-tested Hapke radiative transfer model to perform spectral unmixing on the corresponding map, considering populations of icy grains, amorphous carbon, and tholins, and obtain compositional maps of the moon's surface. We observe a strong correlation between the abundance of amorphous carbon and tholins on the trailing hemisphere of Dione. This correlation could be indicative of a genetic link between the two populations, or that two phenomena such as irradiation by cold plasma electrons and micrometeorites impacts process Dione's surface at the same coordinates. It could also indicate that the darkening and reddening observed are characteristic of an ageing of tholins, instead of the increased presence of amorphous carbon. The procedure defined in this work will be applied to all five mid-sized icy moons of Saturn in the future, to try to deduce a global scenario of contamination of the moons. \nocite{*}
\end{abstract}


\begin{highlights}
\item Photometrically-corrected maps of Dione at full VIMS resolution for the first time
\item Hapke radiative transfer model applied to Dione's spectral map
\item Strong correlation in the abundance of amorphous carbon and Triton tholins
\item The processing of tholins could explain the observed reddening and darkening of Dione
\end{highlights}


\maketitle


\section{Introduction}
\FloatBarrier

Dione is the second largest mid-sized icy moon of Saturn with a diameter of 1120 km, orbiting Saturn in a prograde synchronous rotation at a distance of 6.3 Saturn radii \citep{Clark2008}. Along with Saturn's other four inner mid-sized icy moons (Mimas, Enceladus, Tethys, and Rhea), Dione's surface is predominantly composed of water ice, and the moon is embedded in Saturn's E-ring.

The E-ring is a diffuse ring mainly composed of almost pure water ice grains with diameters $\leq$~\qty{10}{\micro\meter} designated as Type-1 grains \citep{Nicholson1996,Kempf2008,Postberg2008}, and a smaller population of nanograins ($\sim$10~nm) \citep{Kempf2018}, produced and maintained by the active plumes of Enceladus \cite[see][and references therein]{Kempf2018,Postberg2018}. Traces of organics have been found in grains designated as Type-2, comprising about 25\% of E-ring grains according to measurements performed in Enceladus' plumes \citep{Postberg2008,Postberg2018_organics}; and a population of Type-3 grains rich in sodium and potassium salts comprise about 10\% of E-ring grains \citep{Postberg2009,Nolle2024}. Type 4 grains represent mineral dust and are not part of the E-ring \citep{Altobelli2016,Nolle2024}. A population of Type-5 grains has been recently identified in the E-ring by \cite{Nolle2024}, which have a very high salts concentration, and could derive from the erosion by plasma sputtering effects of Type-3 grains during their outward migration in the E-ring. These last grains were found to be most abundant between the orbits of Dione and Rhea \citep{Nolle2024}.

Among Saturn's inner mid-sized icy moons, Dione shows the highest albedo contrast between its bright leading (0$^{\circ}$$\leq$lon$\leq$180$^{\circ}$) and dark and red trailing (180$^{\circ}$$\leq$lon$\leq$360$^{\circ}$) hemisphere \cite[see e.g.][and references therein]{Kempf2018,Filacchione2022}. This dichotomy comes from the fact that Dione is affected both by endogenous and exogenous processes. It is in a 1:2 mean motion resonance with Enceladus, resulting in a tidal heating of both moons and causing endogenous activity \citep{Castillo-Rogez2018}. A network of chasmata resulting from this activity is clearly visible on the trailing hemisphere of Dione, consisting in steep faults of tectonic origin nicknamed `wispy terrain' that appear bright because of the exposure of fresh water ice \cite[e.g][]{Newman2009,White2017,DalleOre2021}. Moreover, bright craters are visible at its surface, such as Sagaris (104$^{\circ}$W, 5$^{\circ}$N), Herbesus (156$^{\circ}$W, 35$^{\circ}$N), and Creusa crater (76$^{\circ}$W, 49$^{\circ}$N), the latter being the largest of the three and one of the youngest geological features of the moon \citep{Stephan2010,Scipioni2013,HirataMiyamoto2016}. Cratering events on Dione excavate fresh water ice from the subsurface, making young craters relatively uncontaminated regions \citep{Scipioni2013}.

In the first studies of the Saturn system, it was proposed that meteoritic bombardment was able to `fluff up' the regolith at the surface of Saturn's mid-sized icy moons, leading to their brightening, to explain their observed surface albedo dichotomy \citep{Smith1981,Plescia1983}. Instead, the impact of meteoritic bombardment has been invoked to explain the moon's surface darkening, by adding dark meteoritic material to it \citep{McCord2012,Clark2008}. A population of interplanetary dust likely originating from Kuiper Belt objects, Jupiter-family comets and centaurs has been found to cross Saturn's system, participating to the weathering of Saturn's rings and icy moons' surfaces \citep{Altobelli2025}. These particles are considered to be mostly made of silicate material \citep{Cuzzi2018,Altobelli2016,Altobelli2025}, and could participate in the darkening of rings and moons in Saturn's system.

Conversely, the transport of water-ice particles from the diffuse E-ring across Saturn's system, and their deposition on the surface of the embedded inner mid-sized icy moons, was found to be the main responsible for the moons' brightening \citep{Verbiscer2007}. Because of Dione's prograde synchronous rotation, E-ring grains get preferentially deposited on the apex of its leading hemisphere \citep{Kempf2018,Filacchione2022}, participating in the observed albedo dichotomy of its surface.

The bombardment by energetic charged particles plays a role as well in Dione's surface albedo dichotomy. The moon's trailing hemisphere is preferentially bombarded by electrons of energies $\sim$10-100~keV \citep{Carbary2009,Schenk2011,Hendrix2018_exogenic}, that are taken responsible for its darkening and reddening via different processes, such as radiolysis, photolysis, and sputtering of water ice \citep{Cassidy2010,Galli2018}. This hemisphere is also bombarded by cold plasma particles \citep[cold ions of energy $<$100~eV, electrons energy $\sim$0.5-8~eV,][]{Wahlund2005,Wahlund2009,Schenk2011} almost co-rotating with Saturn's magnetosphere \citep{Wahlund2005,Paranicas2012}. Although this bombardment cannot be neglected, it is not the dominant process affecting Dione’s surface \citep{Johnson2008,Schenk2011}.

Energetic electron ($\gtrsim$1~Mev) in Saturn's inner magnetosphere were found to bombard the leading hemispheres of Saturn's inner moons \citep{Schenk2011,Paranicas2014}. Their effect results in the formation of lens-shaped regions such as those visible on the leading hemispheres of Mimas and Tethys, mapping the electron surface distribution and showing altered spectral and thermal properties \citep{Schenk2011,Howett2011,Paranicas2012,Howett2012,Nordheim2017}. The MeV electron fluxes however decrease by several orders of magnitude with increasing distance from Saturn, hence the impact of such energetic electrons on Dione can be considered negligible \citep{Paranicas2012}.

Darkening and reddening phenomena have been observed across the Saturnian system, from the inner mid-sized icy moons to the main rings of Saturn \citep{Filacchione2013,Ciarniello2024}. The darkening agents could be the same over the whole system, but there is no consensus to date on what these darkening agents are \citep[see e.g.][and references therein]{Clark2008, Clark2012}. The main hypotheses suggest that they could be iron-based \citep[e.g. a mixture of nanophase metallic iron and hematite, see e.g.][]{Clark2012}, or carbon-based \cite[e.g. amorphous carbon and tholins, see][and references therein]{Poulet2003,Hendrix2010,Ciarniello2011,Postberg2018,Ferrari2026}.

Regarding carbon-based contaminants, tholins are complex organic species that can be synthesised in the laboratory from mixtures of carbon-, oxygen-, and nitrogen-bearing species, either in the solid phase (ices) or the gas phase, through UV irradiation or cold-plasma electron bombardment, among other techniques \citep{Moroz2004,Cruikshank2005,Wu2013,Coll2013}. These laboratory experiments allow the determination of their optical constants \citep[see e.g.][and references therein]{Khare1984,Imanaka2004,Quirico2008,Coll2013,SciammaOBrien2023,He2022}. Tholins show a dark brown or red colour, and can be used as a proxy of the organic residues produced by the irradiation of icy surfaces \citep{Moroz2004,Cruikshank2005,He2022}. Indeed, irradiation of hydrocarbon-rich ices can form a complex refractory organic residue, which shows reflectance spectra with a red slope from 400 to 800 nm that become more neutral and darker with increasing radiation doses \citep[see][and references therein]{Strazzulla1998,Moroz2004}. We will refer to the hypothetical organic residues coating Saturn's icy moons as tholins in the following.

To explain the reddening trend of Saturn's mid-sized moons, \cite{Hendrix2018_exogenic} proposed that organics embedded in Type 2 E-ring grains get irradiated during their travel to the mid-sized moons via weathering by charged particles bombardment, leading to the deposition of tholin-rich icy grains at the surface of the moons. These deposited organic-rich grains would therefore get more processed with increasing distance from Enceladus. Tholins could then get further processed at the surface of the moons, from the action of energetic particles bombardment.

To test this hypothesis and relying on previous studies \citep{Ciarniello2011,Filacchione2012,Filacchione2022}, we aimed to characterise the agents darkening the surface of Dione (this paper) and Rhea (Ciarniello et al. in prep.). Exploiting the Cassini-VIMS (Visual Infrared Mapping Spectrometer) dataset of hyperspectral images allows to study the surface properties of Saturn's moons and rings \citep[see e.g.][]{Brown2006,Clark2008,Ciarniello2011,Clark2012,Filacchione2012,Filacchione2016_temp_maps,Hendrix2018,Ciarniello2019} and to produce spectral maps of the moons \citep[see e.g.][]{Filacchione2022}.

In this work, we produced photometrically corrected spectral maps of Dione at the full spectral resolution of VIMS for the first time. Section~\ref{sec:data} presents the Cassini-VIMS dataset of spatially resolved spectra used to generate these maps. To produce them, we followed well-established procedures \citep{Filacchione2022} described in Sects.~\ref{sec:phot_corr} and \ref{sec:maps}, introducing and developing new filtering steps to improve the quality of the resulting maps. We then applied Hapke radiative transfer modelling \citep{Hapke2012,Ciarniello2011} to the photometrically corrected spectral data of Dione, as described in Sect.~\ref{sec:radiative_transfer_modelling}, to derive compositional maps of the moon and investigate amorphous carbon and tholins as carbon-based darkening agents. Such modelling was performed across the whole surface of Dione in a systematic way for the first time. The resulting compositional maps were subsequently used to investigate the surface distribution of the contaminants and relate it to the processes altering Dione's surface, thereby testing the compositional paradigm investigated in this study, as presented in Sect.~\ref{sec:results} and discussed in Sect.~\ref{sec:discussion}.

\section{Data}
\label{sec:data}

In this work, we used the Cassini-VIMS dataset of spatially resolved spectra to produce photometrically corrected maps of Saturn's mid-sized icy moons. The Visual and Infrared Mapping Spectrometer (VIMS) is a dual imaging spectrometer that was onboard the Cassini spacecraft, designed to measure scattered and emitted light from atmospheres and surfaces \citep{Brown2004}. It spanned the 300-5100 nm wavelength range in 352 spectral bands, and it was divided into two optical systems operating together, the visual VIMS-VIS and infrared VIMS-IR channels \citep{Brown2004}. The VIMS-VIS channel spanned the 300-1050 nm range in 96 bands, with a spectral sampling of $\Delta\lambda$ = 7.3 nm/band. The VIMS-IR channel operated in the 810-5100 nm range and used 256 bands, with a spectral sampling of $\Delta\lambda$ = 16.6 nm/band. The wavelengths from 850 to 1050 nm, where the two channels overlap, allow the bridging between the VIS and IR parts of the spectrum \citep{Miller1996}.

The optical system of VIMS generated two-dimensional images of up to 64$\times$64 pixels simultaneously, each in a separate and successive waveband. Three modes of spectral and spatial resolution of VIMS-VIS and VIMS-IR could be selected: high, nominal, or low resolution mode. In nominal mode, the field of view (FOV) of both channels is of 1.86$^{\circ}$ giving square-shaped pixels, with an instantaneous field of view (IFOV) of 0.5 mrad. When VIMS is in high spatial resolution mode, the IFOV decreases to 166 µrad for the VIS channel (square-shaped pixels) and to 250$\times$500 µrad for the IR channel (rectangular-shaped pixels) \citep{Filacchione2012}. The pixels were then combined to produce hyperspectral data cubes, spanning the independent wavelength range of VIMS-VIS and VIMS-IR, where each pixel in these cubes represents a spectrum. However, since VIMS-VIS and VIMS-IR operated independently, some pixels were not necessarily observed by both channels at the same time. The VIMS spectra we used were processed through a calibration pipeline \citep{Filacchione2012} that converts the raw data to radiance factor units I/F (see below for the definition of the radiance factor). The RC17 calibration \citep{Clark2012} was used for the VIMS-IR channel, while the VIMS-VIS data were calibrated as described in \cite{McCord2004}.

During the duration of the Cassini mission from 2004 to 2017, VIMS collected thousands of hyperspectral data cubes of the surface of the five inner mid-sized moons of Saturn in a wide range of illumination/viewing geometries and spatial resolutions. In this work, we considered only spectra acquired with incidence angle i$\leq$70$^{\circ}$, emission angle e$\leq$70$^{\circ}$, phase angle 10$\leq$g$\leq$120$^{\circ}$, to avoid grazing lighting geometries and significant shadowing effects, and a Cassini -- satellite distance D$\leq$100\,000 km, to select only disk-resolved observations with on-ground resolution better than 50 km/pixel \citep{Filacchione2022}. The high redundancy of the data in both the VIS and IR wavelength ranges enables the production of detailed spectral maps of Saturn’s moons \citep{Filacchione2022}. The quality of these maps is particularly important to perform spectral unmixing of Dione's spectra using radiative transfer modelling, and to be able to constrain the abundance and spatial distribution of surface contaminants.

\section{Photometric corrections}
\label{sec:phot_corr}

\subsection{Calculation of photometric parameters}
\label{subsec:phot_param}

\begin{figure*}[!h]
	\centering 
	\begin{adjustbox}{clip,trim=0.cm 0.cm 0.5cm 0.5cm,max width=\linewidth}
		\includegraphics[scale=0.4]{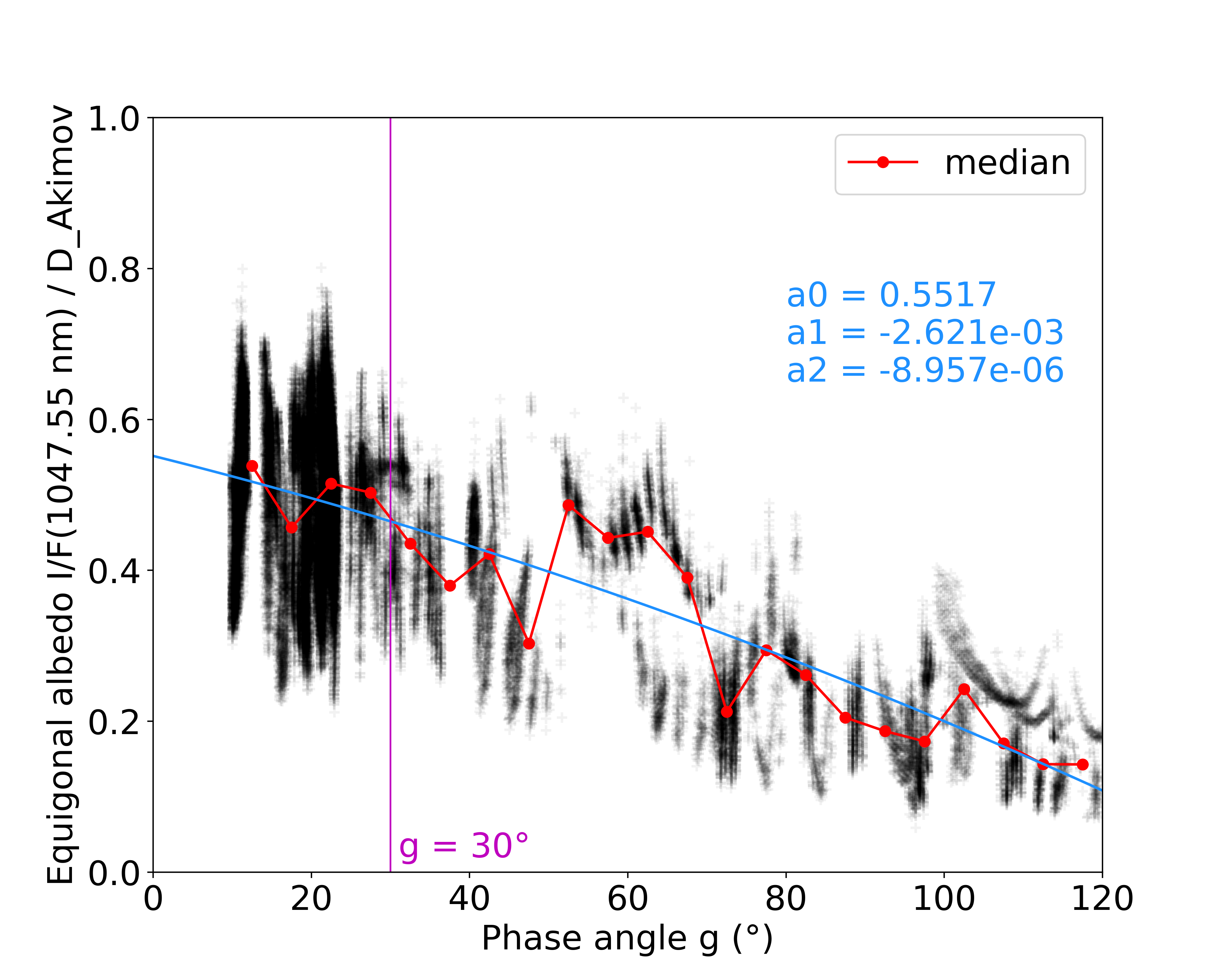}
	\end{adjustbox}
	\caption{Dione phase curve fits at 1047.55 nm. Black crosses are the observed I/F data, red dots are the median equigonal albedo values computed across bins of 5 degrees in phase angle, and the blue curve is the second degree polynomial fit with parameters a0 (normal albedo, adimensional), a1 (in deg$^{-1}$), a2 (in deg$^{-2}$) reported in the figure. A line at g=30$^\circ$ is highlighted in magenta.}
	\label{fig:phot_param}
\end{figure*}

In order to study the contaminants and to be able to correlate them with the processes altering Dione’s surface, it is necessary to correct VIMS observations from illumination and geometric effects. We therefore performed photometric correction of VIMS observations to a standard observation geometry.

As explained in \cite{Hapke2002} and summarised in \cite{Schroder2017}, the bidirectional reflectance of the surface of a planetary body is defined as the ratio of the radiance scattered by the observed source at the detector to the normal solar irradiance:
\begin{equation}
    \mathrm{r(cos(i), cos(e), g, \lambda) = \frac{I(cos(i), cos(e), g, \lambda)}{J(\lambda)}},
    \label{eq:r}
\end{equation}
with i the incidence angle, e the emission angle, g the phase angle, and $\mathrm{\lambda}$ the wavelength of the observation; I the radiance (W m$^{-2}$ $\mu$m$^{-1}$ sr$^{-1}$), and J the normal solar irradiance (W m$^{-2}$ $\mu$m$^{-1}$). The radiance factor $\mathrm{r_F=\pi r}$ can be defined as $r_F$=I/F, with F=J/$\pi$. It represents the ratio between the radiance of a real surface in given illumination and observation conditions, to the radiance of a perfectly diffusing medium observed in the same conditions.

We derived and implemented the average photometric response of Dione's surface using the same photometric correction method applied in \cite{Filacchione2022}. This global photometric model provides an expression for the radiance factor (also referred to as `reflectance' in the following), which can be used to correct the observed radiance factor of Dione's surface for specific illumination and observation geometries, by dividing the observed values by those predicted by the model in the same geometry. This method employs the reflectance model of \cite{Shkuratov2011}, for which the observed radiance factor I/F can be described as the product of a disk function D(i,e,g) and a phase function $\mathrm{f(\lambda,g)}$:
\begin{equation}
    \mathrm{\frac{I}{F}(\lambda,i,e,g) = D(i,e,g) \times f(\lambda,g)}.
    \label{eq:I_F}
\end{equation}
Using the Akimov model, the disk function is defined as follows \citep{Shkuratov1999}:
\begin{multline}
\mathrm{D(i,e,g) = D(\beta,\gamma,g)} \\
= \cos\!\left(\frac{g}{2}\right)
\cos\!\left[\frac{\pi}{\pi-g}
\left(\gamma-\frac{g}{2}\right)\right] \times \frac{\cos(\beta)^{\frac{g}{\pi-g}}} {\cos(\gamma)}.
\label{eq:D}
\end{multline}
with $\gamma$ and $\beta$ the photometric longitude and latitude, respectively:
\begin{equation}
    \mathrm{\gamma = \arctan\!\left(\frac{\cos(i) - \cos(e)\cos(g)}{\cos(e)\sin(g)}\right)}
    \label{eq:gamma}
\end{equation}
\begin{equation}
    \mathrm{\beta= \arccos\!\left(\frac{\cos(e)}{\cos(\gamma)}\right)}.
    \label{eq:beta}
\end{equation}
As described in \cite{Filacchione2022}, the phase function $\mathrm{f(\lambda,g)}$ can thus be expressed as $\mathrm{\frac{I}{F}(\lambda,g)/D(g)}$ and can be modelled by means of a second degree polynomial fit:
\begin{equation}
	\mathrm{\mathrm{f(\lambda,g) = a_0+a_1g+a_2g^2}}.
	\label{eq:polyfit}
\end{equation}
In this equation, $a_0$, $a_1$ (in deg$^{-1}$) and $a_2$ (in deg$^{-2}$) are the photometric parameters. More specifically, $a_0$ is the normal albedo, which corresponds to an observation at zero phase angle and is approximated by the best fit solution to the observed I/F data.


When the phase angle of an observation gets close to zero, coherent backscattering and shadow-hiding opposition effects start dominating. This causes a non-linear increase of the reflectance (the  opposition surge) and variations in the acquired spectra \citep{Pitman2017}. Modelling such effects require more complicated definition of the phase function, such as the ones described in \cite{Shkuratov2011}. In this work, we took into account only observations acquired at phase angle g$\geq$10 where the phase curve can be modelled by a second degree polynomial, filtering out observations taken at such low phase angles \citep[see e.g.][for details]{Filacchione2022}.


First, we calculated the photometric parameters associated to each VIMS wavelength band, increasing the number of bands considered compared to \cite{Filacchione2022}, from 65 to 352. When identified, pixels with irregular photometric responses (e.g., partially filled pixels or spurious data cubes) were filtered out, as well as spectra saturated in any VIS or IR wavelength band. The saturation check was computed on raw data on which we added back dark current. The maximum amount of data numbers that can be recorded by VIMS-VIS and VIMS-IR is of 4095 Digital Numbers (DN) \citep{McCord2004}, so signals with DN=4095 were filtered out for both the IR and VIS parts. That way, only pixels with complete VIS or IR spectra were retained.


After retrieving the radiance factor I/F of the pixels that passed our selection criteria defined in Sect.\ref{sec:data}, we filtered out the pixels with I/F$\leq$0.01 and I/F$>$1 at 1047.55 nm for the IR range. This wavelength band was selected to filter out any remaining saturated pixels, because water ice exhibits minimal absorption at 1047.55 nm, and because it corresponds to a maximum in the DN count (since the responsivity of the instrument is high there). Thus, a pixel identified as spurious at this wavelength is likely saturated. Consequently, when such spurious pixel was identified, we discarded the entire IR spectrum associated with it. This approach enables the removal of most residual spurious pixels, while significantly reducing computational time compared to the procedure used in \cite{Filacchione2022}, as the photometric parameters are computed here on the same subset of pixels for each IR wavelength band. For the VIS range, pixels corresponding to I/F$\leq$0.01 and I/F$>$1 at 549.54 nm were filtered out, because this wavelength corresponds to a maximum in the DN count of the VIMS-VIS instrument, so pixels identified as spurious at this wavelength are likely saturated in the visible range.

For each wavelength band, we calculated $\gamma$, $\beta$ and D(i,e,g), to be able to derive the equigonal albedo $\frac{I}{F}(\lambda)/D$ out of the observed I/F. The total number of pixels considered for Dione in the VIS is 100\,558, and 70\,803 pixels were considered in the IR. The difference in the number of pixels considered in the VIS and IR channels is explained by the fact that the two imaging spectrometers did not work necessarily simultaneously, resulting in slightly different coverages of the surface.

On the phase curve plots as displayed in Fig.\ref{fig:phot_param}, we calculated the median equigonal albedo in 5$^\circ$-wide phase-angle bins for each wavelength of VIMS-VIS and VIMS-IR. Then, we performed a second degree polynomial fit on the binned data. The parameters of the polynomial fit correspond to the photometric parameters of Eq.\ref{eq:polyfit} $a_0$, $a_1$ and $a_2$, calculated for each of the 352 wavelengths covered by VIMS. Choosing 5$^\circ$- rather than 1$^\circ$-wide phase-angle bins as in \cite{Filacchione2022} allowed to reduce the influence of potential outliers on the calculation of the fit. The phase curve plot and fit for Dione is shown in Fig.\ref{fig:phot_param}, for the wavelength band 1047.55 nm. The values of $a_0$, $a_1$ and $a_2$ obtained for the 352 VISIR wavelengths for Dione are given in Appendix \ref{app:phot_param} Table \ref{tab:phot_param_dione}.

\subsection{Photometric corrections and outlier filtering}
\label{subsec:phot_corr_filt_maps}

To produce the spectral maps of Dione, we considered only the spectra acquired with the same constraints on Cassini -- Saturn distance, incidence and emission angle as mentioned in Sect.\ref{sec:data}. However, following \cite{Filacchione2022}, we considered observations with 10$\leq$g$\leq$90$^{\circ}$ instead of with 10$\leq$g$\leq$120$^{\circ}$ to avoid spurious spectra acquired at extreme phase angles. We then filtered out the pixels saturated (DN=4095) at each wavelength band independently, for the VIS and IR range.

As explained in Sect.\ref{subsec:phot_param}, we calculated $\gamma$, $\beta$ and D(i,e,g). To perform photometric corrections of the observed radiance factor data I/F, we used the model presented in equation (2) of \cite{Filacchione2022}:
\begin{equation}
\begin{aligned}
\mathrm{I/F_{std}(30^{\circ},0^{\circ},30^{\circ})}
&= \mathrm{\frac{I/F(i,e,g)}{I/F_{model}(i,e,g)}} \\
&\quad \times \mathrm{I/F_{model}(30^{\circ},0^{\circ},30^{\circ})}.
\end{aligned}
\label{eq:I_Fstd}
\end{equation}
This equation allows to scale the observed I/F to standard illumination conditions, with i=30$^{\circ}$, e=0$^{\circ}$, g=30$^{\circ}$, using Eq.\ref{eq:I_F} and the Akimov model to evaluate $\mathrm{I/F_{model}}$. We evaluated $\mathrm{f(\lambda,g)}$ using Eq.\ref{eq:polyfit} and the photometric parameters determined in Sect.\ref{subsec:phot_param} (see \cite{Filacchione2022} for further details).

\begin{figure*}[!htbp]
	\centering 
		\centering
	\begin{subfigure}{0.48\textwidth}
		\centering
		\begin{adjustbox}{clip,trim=0.cm 0.2cm 0.9cm 0.5cm,max width=\linewidth}
			\includegraphics{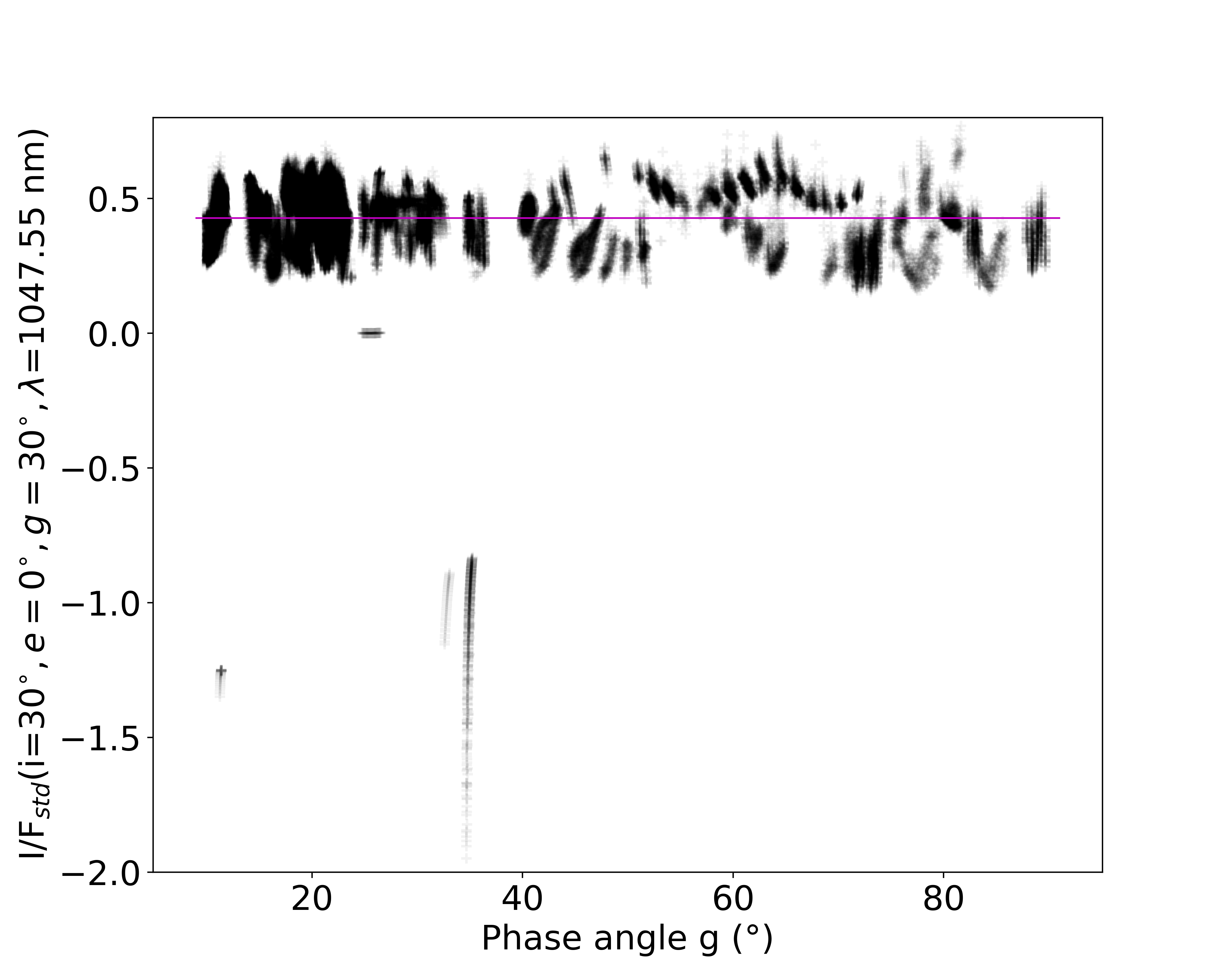}
		\end{adjustbox}
	\end{subfigure}
	\hfill
	\begin{subfigure}{0.48\textwidth}
		\centering
		\begin{adjustbox}{clip,trim=0.cm 0.2cm 0.9cm 0.5cm,max width=\linewidth}
			\includegraphics{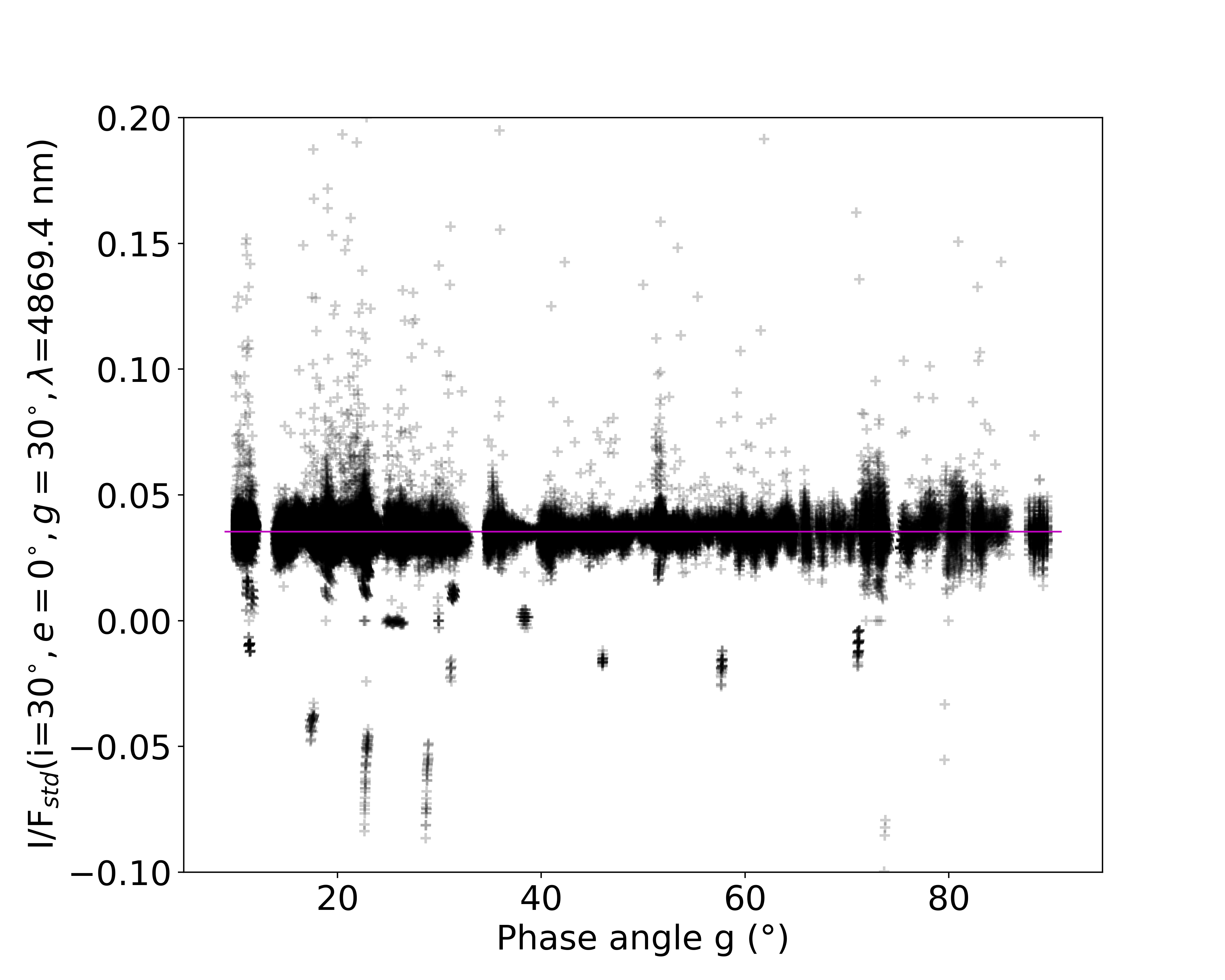}
		\end{adjustbox}
	\end{subfigure}
	\caption{Dione's observed I/F at 1047.55 nm (left panel) and at 4869.4 nm (right panel) scaled to standard illumination conditions: i=30$^{\circ}$, e=0$^{\circ}$, g=30$^{\circ}$. A line corresponding to $I/F_{model}(30^{\circ},0^{\circ},30^{\circ})$ is highlighted in magenta.}
	\label{fig:plot_IFstd}
\end{figure*}

The obtained $\mathrm{I/F_{std}}$ at 1047.55 nm for Dione's pixels that passed our selection criteria is displayed in Fig.\ref{fig:plot_IFstd}, along with the one at 4869.4 nm, to show the result of the photometric corrections over the range of the IR spectrum. All points have been normalised towards the average value of the normal albedo of Dione. A line corresponding to $\mathrm{I/F_{model}(30^{\circ},0^{\circ},30^{\circ})}$ is highlighted in the figure, showing how the $\mathrm{I/F_{std}}$ values scatter around the theoretical value of the radiance factor at 30$^{\circ}$ of phase angle. It can be noted that the $\mathrm{I/F_{std}}$ values appear no longer dependent on phase angle, indicating that the photometric correction has been applied successfully for the two wavelengths shown. However, we can notice groups of pixels that plot outside of the main distribution at both wavelengths. Such values of $\mathrm{I/F_{std}}$ are not physical, and these pixels could be saturated ones, partially filled pixels on the limb of the moon, pixels corresponding to inaccurate geometry calculation, or any other pixel with irregular photometric response that remains after the filtering steps.

To get rid of these spurious pixels, we developed a new filtering step, that we applied at each wavelength independently: we applied a Gaussian mixture model to the photometrically corrected data, considering two components. A Gaussian mixture model is a probabilistic model that assumes the data points are generated from a combination of a finite number of Gaussian distributions, each characterised by its own set of unknown parameters \citep{Reynolds2009gaussian}. We chose to consider two Gaussian distributions here, one to represent the main distribution of pixels and one centred on the outlier cluster, when existing. At each wavelength, we fitted the distribution of $\mathrm{I/F_{std}}$ with the two Gaussians (`left' and `right' Gaussian), each described by a mean $\mu$, a standard deviation $\sigma$, and a weight representing the amount of data encompassed by each Gaussian. To allow for the best filtering of outliers possible, we considered different cases. We made use of the Ashman's bimodality index $\mathrm{D_{Ashman}}$, defined as
\begin{equation}
    \mathrm{D_{Ashman} = \frac{|\mu_1-\mu_2|}{\sqrt{2(\sigma_1^2+\sigma_2^2)}}},
    \label{eq:D_ashman}
\end{equation}
with $\mu_1$, $\sigma_1$ and $\mu_2$, $\sigma_2$ the mean and standard deviation associated with the left and right Gaussian distributions, respectively \citep{Ashman1994,Maltese2025_AshmanD}. When $\mathrm{D_{Ashman}}<2$, the two Gaussian distributions are considered superimposed \citep{Ashman1994,Maltese2025_AshmanD}. Therefore, a $\mathrm{D_{Ashman}}>2$ is indicative of well-separated distributions, and can be used in our case to distinguish a main distribution of pixels from a secondary grouping of outliers. We found the main distribution of pixels to be always associated to the largest-weight Gaussian in our case.

\begin{figure*}[t]
	\centering
	\begin{subfigure}{0.48\textwidth}
		\centering
		\begin{adjustbox}{clip,trim=0.cm 0.cm 0.9cm 0.5cm,max width=\linewidth}
			\includegraphics{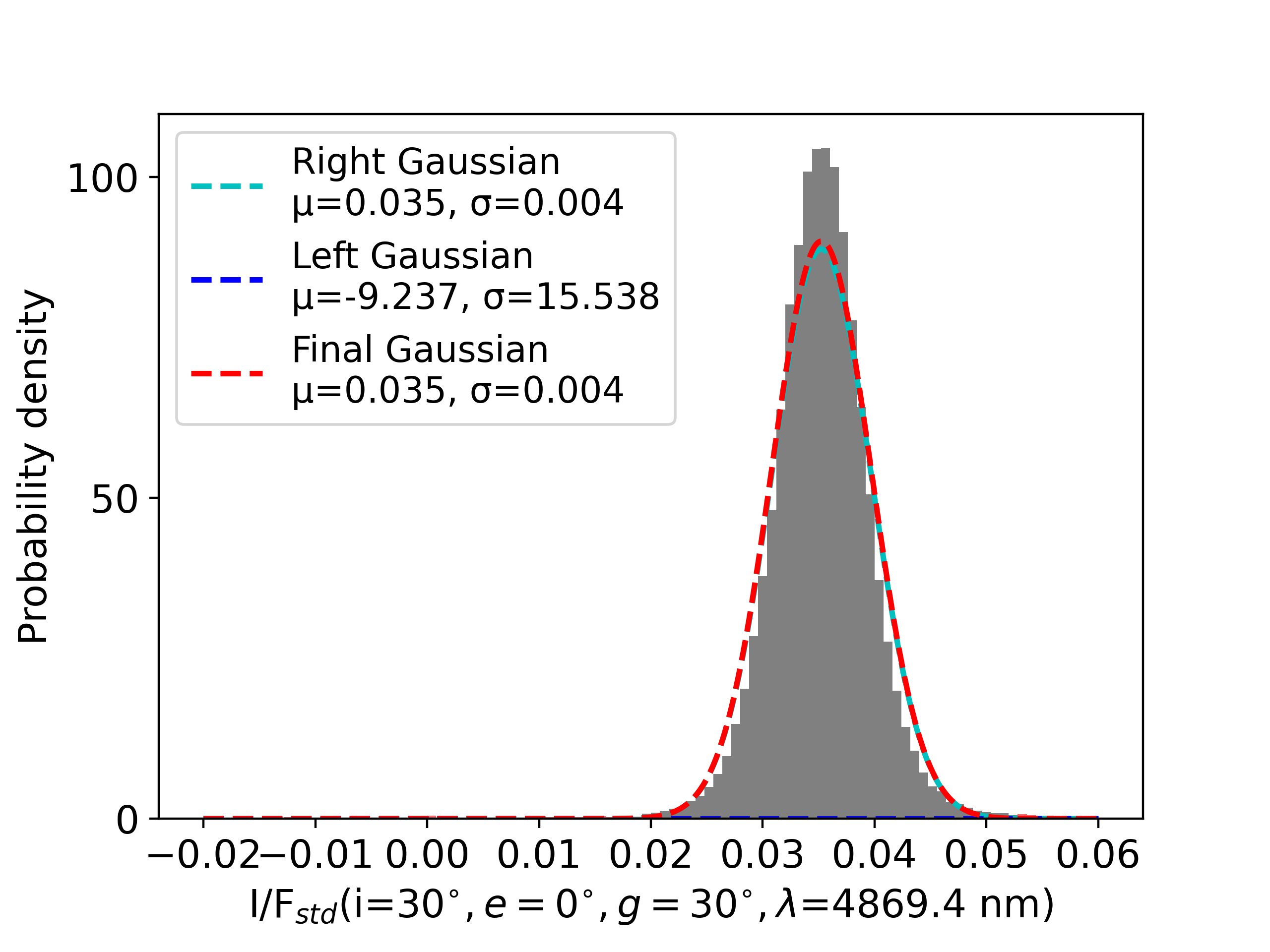}
		\end{adjustbox}
	\end{subfigure}
	\hfill
	\begin{subfigure}{0.48\textwidth}
		\centering
		\begin{adjustbox}{clip,trim=0.cm 0.cm 0.5cm 0.5cm,max width=\linewidth}
			\includegraphics{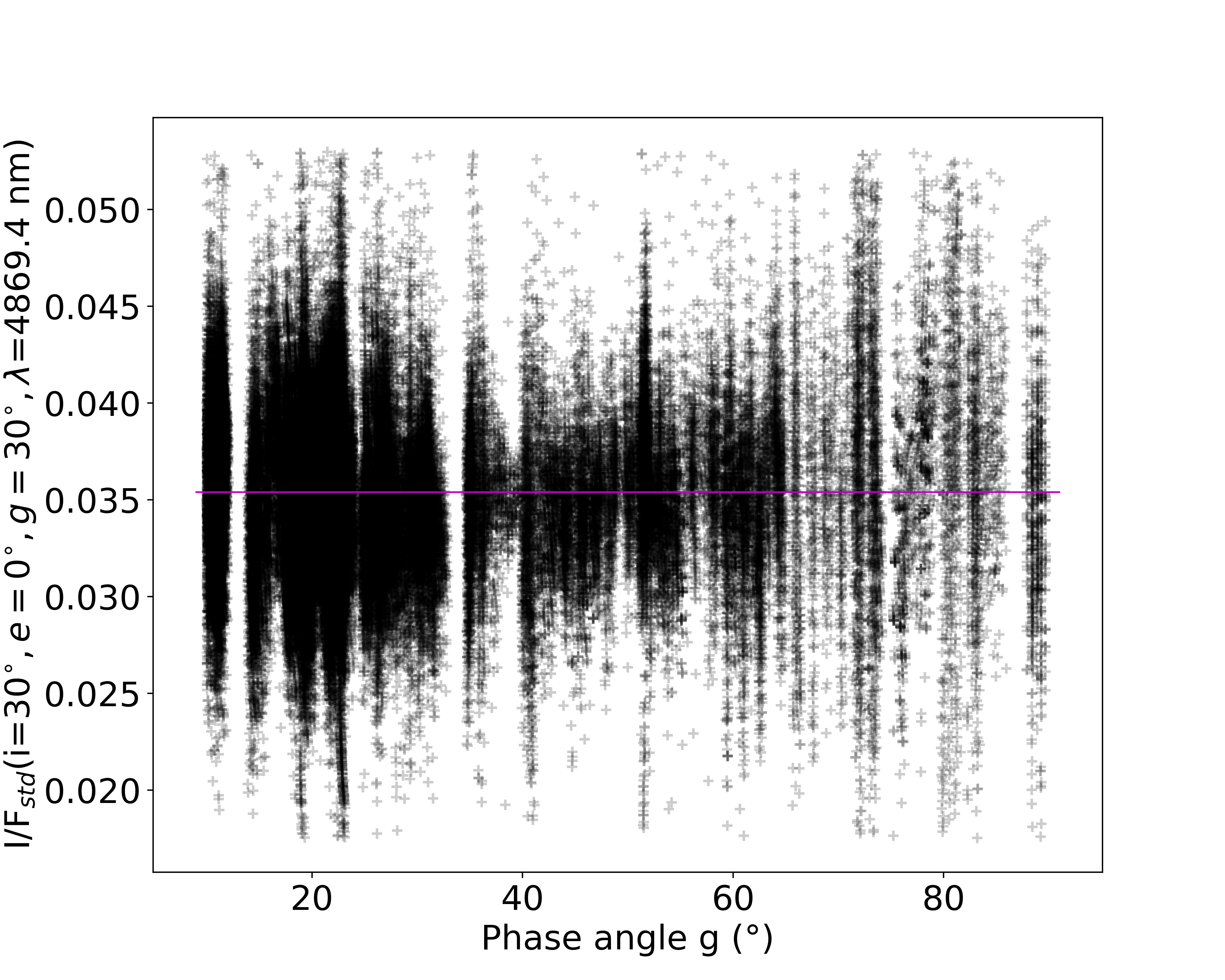}
		\end{adjustbox}
	\end{subfigure}
	\caption{Filtering of spurious pixels using a Gaussian mixture model. Left panel: histogram of the probability density of the observed $\mathrm{I/F_{std}}$ scaled to standard illumination conditions at 4869.4 nm. Each bin displays the amount of pixels in a bin divided by the total number of pixels and the bin width, considering a hundred bins of equal width, so that the area under the histogram integrates to 1. The Gaussian fits are shown as dotted lines: right Gaussian of the Gaussian mixture model in cyan, left Gaussian in blue. The final Gaussian considered is shown in red. The mean $\mu$ and standard deviation $\sigma$ of each Gaussian distribution is indicated in the legend. Right panel: Dione's $\mathrm{I/F_{std}}$ at 4869.4 nm scaled to standard illumination conditions, after filtering out outliers with the Gaussian mixture model procedure.}
	\label{fig:plot_IFstd_filt}
\end{figure*}

In cases where the two distributions overlapped, we distinguished between two procedures: (i) if the least populated distribution has a weight under a certain threshold (10$\%$ for the VIS, 30$\%$ for the IR), the parameters of the most populated distribution are used as representative of the whole pixels pool; (ii) if the least populated distribution has a weight above the threshold (10$\%$ for the VIS, 30$\%$ for the IR), the pixel distribution was modelled using a single unimodal Gaussian characterised by a mean and standard deviation $\mu_{global}$ and $\sigma_{global}$. The 10\% (30\%) weight threshold for the lower-weight Gaussian component in the VIS (IR) wavelength range, was chosen as the one providing the most satisfactory fit to the data according to a trial-and-error approach, testing a range of threshold values from 10 to 50\%. The fitting of the distribution of pixels for Dione at 4869.4 nm is shown in the left panel of Fig.\ref{fig:plot_IFstd_filt}. This wavelength has been chosen to best show the efficiency of the filtering procedure.

After fitting the distribution with the appropriate Gaussian, we performed a sigma-clipping procedure: we filtered out every pixel further away than 4$\sigma$ of the centre of the distribution. Using 4$\sigma$ allowed to filter out most outliers, while keeping pixels corresponding to less observed or darker regions at the surface of the moons. The result of this filtering procedure at $\lambda$=4869.4 nm is shown in the right panel of Fig.\ref{fig:plot_IFstd_filt}. By comparing the distribution of data in this panel with that of Fig.\ref{fig:plot_IFstd}, it can be noted that most outliers have been successfully filtered out by this procedure.

Finally, we observed that spectra of Dione in the sequences S15-DIONE205-1507741653 and S15-DIONE342-1507737791 show anomalously red spectral slopes, no matter the position of the pixel at the surface of the moon. We thus filtered out these sequences, to increase the quality of the spectral maps.

\section{Production of the spectral maps}
\label{sec:maps}

\subsection{Mapping}

Exploiting the filtered dataset of Cassini-VIMS spatially resolved spectra scaled to standard illumination conditions, we produced photometrically corrected maps of Dione at full VIMS spectral resolution for the first time. To produce the maps, we followed the method described in \cite{Filacchione2016_temp_maps,Filacchione2022}, considering $\mathrm{I/F_{std}}$ instead of the equigonal albedo. The maps were generated by projecting each pixel of Dione’s surface, together with its corresponding spectrum, onto a cylindrical map using the mean latitude and longitude of the pixel’s four corners. The position of each pixel's four corners on Dione's surface was calculated considering the ellipsoidal shape of Dione \citep{Filacchione2022}. The maps were sampled at intervals of 0.5$^{\circ}$ in both longitude and latitude, corresponding to a spatial resolution of 2 pixels per degree (ppd), therefore 4.5 km/bin at the equator. The worst spatial resolution in the VIMS dataset is given by IFOV x D(km) = 5$.10^{-6}\times$99\,732 $\simeq$ 50 km/px. The highest pixel ground resolution reached by VIMS is of 2--7.5 km/pixel, it was achieved in October 2005 with a Cassini -- Dione distance of 5075 km. The 0.5$\times$0.5$^{\circ}$ grid used to render the maps therefore gives a spatial resolution at the equator in the range of the best pixel ground resolution reached by VIMS, and is a factor 10 better than the worst spatial resolution in the VIMS dataset. Finally, the median value of $\mathrm{I/F_{std}}$ was calculated for each map tile (or bin) at each wavelength \citep{Filacchione2022}.

The median was computed independently for each wavelength. To ensure a consistent and accurate calculation of median spectra, it is essential to consider the same number of spectra at each wavelength for a given bin. Indeed, if a given spectrum contained spurious values at certain wavelengths, those values would subsequently be filtered out by the saturation check or by the procedure described in Sect.~\ref{subsec:phot_corr_filt_maps}. Such a spectrum would thus exhibit missing data at those wavelengths. Consequently, such a spectrum would be excluded from the median calculation at those specific wavelengths, while being included at others, where valid data are present. Pooling from different spectra at different wavelengths, especially in cases in which only a few spectra are averaged for a given location on the surface of Dione, might introduce spurious wavelength-to-wavelength variations in the resulting median $\mathrm{I/F_{std}}$ spectrum, depending on whether spectra with missing data are included or excluded at each wavelength.

To avoid such an issue, we introduced another filtering step, distinguishing between the following cases: 
\begin{itemize}
\item \emph{Missing data in the first and/or last wavelength bands:} if the first or the last band on the edge of the VIS or IR range were found missing (e.g had been filtered out by the saturation or the Gaussian mixture filtering procedure), the spectrum was discarded. 
\item \emph{Saturated spectra}: To minimize the impact of partially saturated spectra, we considered the spectral intervals from 461 to 747 nm for the VIS, and from 884.21 to 1376.95 nm for the IR range, where most of the saturation happens \citep[e.g.][]{McCord2004}. If in this range, a third of the values of $\mathrm{I/F_{std}}$ were found missing, then the spectrum was considered too heavily saturated and discarded. Otherwise, the missing values were interpolated using a linear interpolation function (\textit{scipy interp1d} on \textit{python}).
\item \emph{Isolated missing data}: Isolated or small groupings of missing data (in median, three consecutive data points for the IR, 10 for the VIS) outside the first and last bands on the edge of the VIS or IR range was interpolated.
\end{itemize}
This procedure allowed us to keep good quality spectra that showed little saturated data, and to perform a robust calculation of the median spectrum in each wavelength band.

For Dione, we ended up considering 76\,201 spectra in the IR and 98\,263 in the VIS. We did not consider the wavelengths 1625.23 and 1641.60 nm, which correspond to bandpass filter junctions of the VIMS-IR instrument and negatively affect the quality of the data recorded here \citep{Cruikshank2010}. In total, 43\,552 spectra have been interpolated and 37\,335 spectra have been discarded in the IR, and 6\,390 have been interpolated and 20\,641 discarded in the VIS. In the VIS, only 6.5\% of the final dataset has been interpolated. Therefore, although the interpolated gaps in the data are typically larger in the VIS than in the IR, this procedure affects only a very limited portion of the VIS dataset. In the IR, most interpolated data points occur at longer wavelengths, where the signal-to-noise ratio (S/N) is low, and many spurious data points have been filtered out by the Gaussian Mixture procedure. Most importantly, this procedure neither introduces nor removes spectral features for Dione, and does not impact the interpretation of key spectral indicators, such as water-ice band depths and visible and near-UV spectral slopes.

\begin{figure*}[!htbp]
	\centering
	\begin{subfigure}{0.9\textwidth}
		\centering
		\begin{adjustbox}{clip,trim=0cm 0.2cm 1.3cm 0.cm,max width=0.9\linewidth}
			\includegraphics{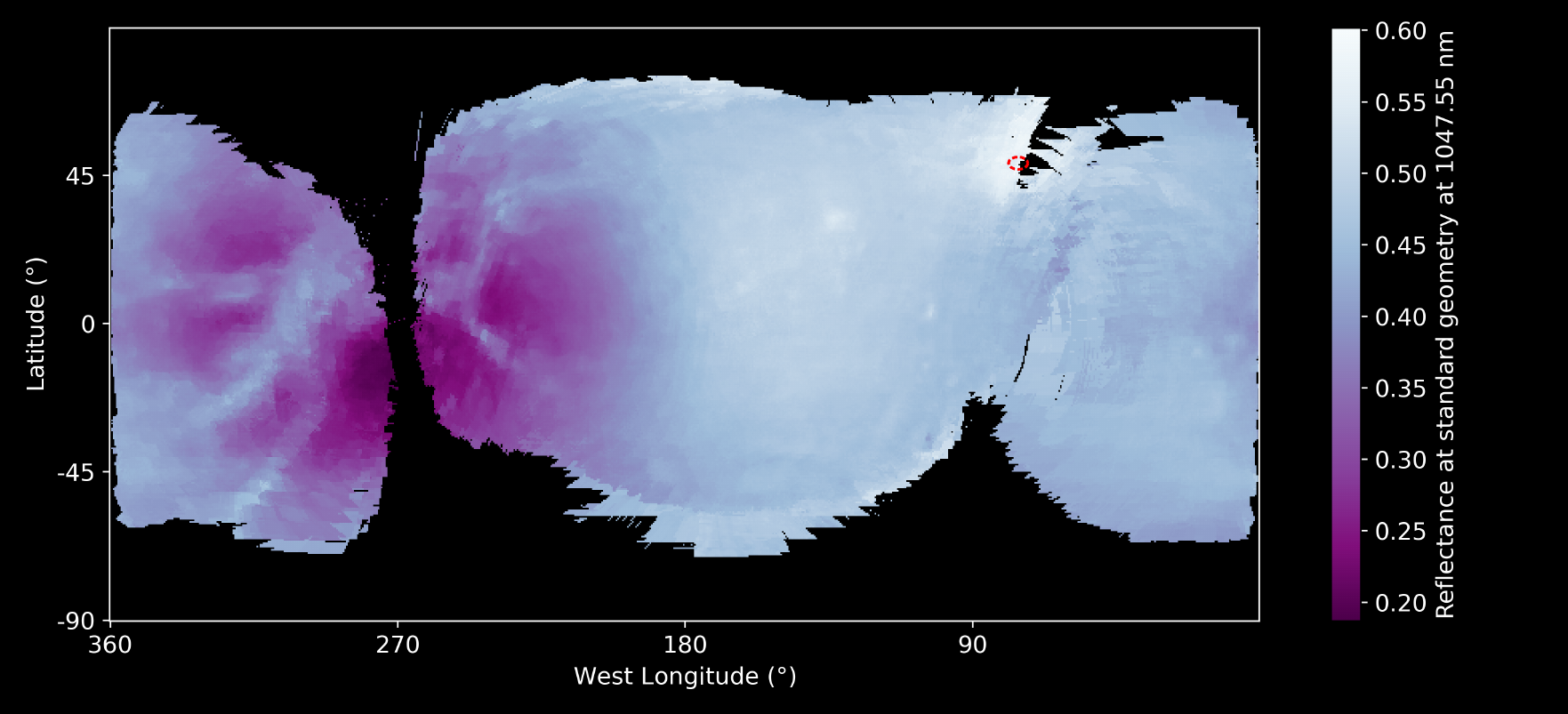}
		\end{adjustbox}
	\end{subfigure}
	\begin{subfigure}{0.9\textwidth}
		\centering
		\begin{adjustbox}{clip,trim=0cm 0.2cm 1.3cm 0.cm,max width=0.9\linewidth}
			\includegraphics{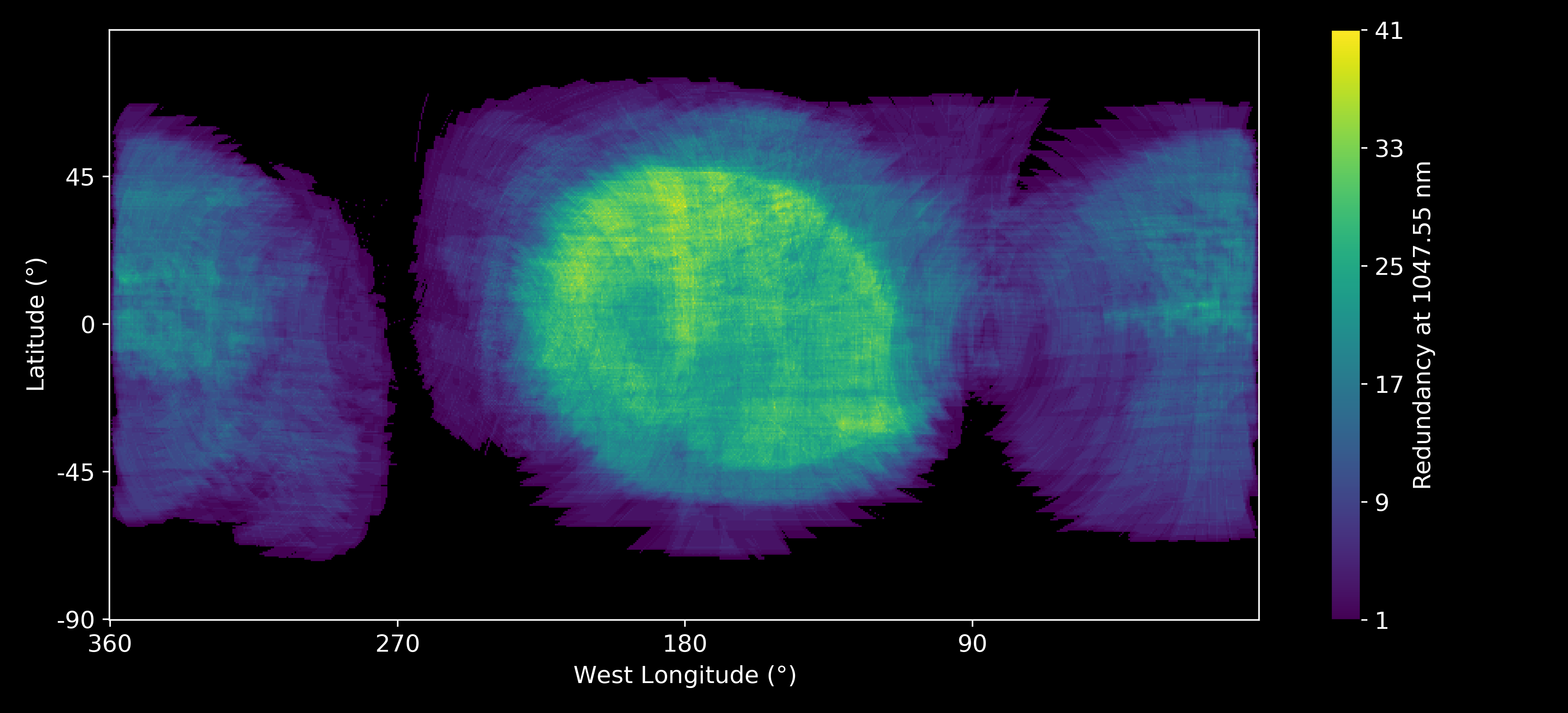}
		\end{adjustbox}
	\end{subfigure}
	\caption{Right panel: spectral map of $\mathrm{I/F_{std}}$ of Dione at 1047.55 nm after VISIR bridging. The location of Creusa crater is highlighted with a red dotted ellipse. Left panel: Redundancy map of Dione at 1047.55 nm, showing the number of spectra considered per map bin. In both maps, the black colour represents null pixels.}
	\label{fig:map_VISIRbridge_redundancy}
\end{figure*}

\subsection{VIS-IR bridging}
\label{sec:VISIR_bridging}

In order to perform spectral modelling on Dione's photometrically corrected maps, we needed to consider the full VIS-IR spectra. Therefore, we bridged the VIS and the IR parts of the spectrum of each pixel in Dione's hyperspectral maps. To do so, we linearly fitted the VIS spectrum from 549 to 900 nm, and the IR spectrum from 1014 to 1359 nm, using IDL's \textit{LINFIT} function. We extrapolated the values of both linear fits in the overlap range from 966 to 1045 nm, considering a common sampling of one point per nanometre in this range. We then determined the normalisation factor $f$ to be applied to the IR part to align it with the VIS part, by minimising the mean square error between the two linear fits in the common interval:
\begin{equation}
	\mathrm{MSE = \frac{1}{N}\sum_{i=1}^{N}(R_i^{VIS}-f \times R_i^{IR})^2}.
	\label{eq:Chi2}
\end{equation}
N is the total number of sampled wavelengths from 966 to 1045 nm, $R_i$ is the linearly fitted reflectance value at the $i$-th wavelength, and $f$ is defined as varying from 0.6 to 1.40 with steps of 0.01. The best value of the normalisation factor corresponds to the lowest MSE \citep{Christou2021,Popescu2014}. We applied $f$ to each IR spectrum to align it with the VIS, considering the VIS wavelengths up to 981 nm and the IR wavelengths from 983 nm, as done in \cite{Filacchione2016_temp_maps}.

Following VISIR bridging, we performed a final linear interpolation of the full VISIR spectra (using IDL's \textit{interpol} function), to interpolate any data points with $\mathrm{I/F_{std}}$=0. When necessary, we extrapolated the values of the first and/or last available data points (at 350.54 and 5122.5 nm). This additional step allowed us to retain 1\,475 good-quality spectra, that would have been excluded from the modelling otherwise, due to the presence of a few (up to five) zero-valued data points.

The produced map of photometrically-corrected $\mathrm{I/F_{std}}$ at 1047.55 nm for Dione is displayed in Fig.\ref{fig:map_VISIRbridge_redundancy}, along with the redundancy map showing the number of spectra considered per map bin. Due to the available set of observations, the imposed constraints on observation geometry, and further selection to ensure VIS and IR data overlap, 36\% of the surface of the moon remains unmapped. The map displays the well-known high albedo contrast between Dione's leading and trailing hemispheres, as described from previous studies \citep{Scipioni2013,Hendrix2018,Hendrix2018_exogenic,Filacchione2022}. The bright wispy terrains \citep{White2017,DalleOre2021} are clearly distinguishable across the moon's trailing side. The highest value of $\mathrm{I/F_{std}}=0.6$ at 1047.55 nm on Dione is measured on the fresh Creusa crater (76$^{\circ}$W, 49$^{\circ}$N) highlighted by a red dotted ellipse in Fig.\ref{fig:map_VISIRbridge_redundancy}, consistently with previous findings \citep{Stephan2010,Scipioni2013,HirataMiyamoto2016}. The quality of the newly produced maps is generally improved compared to previous maps \citep{Filacchione2022}, and they are now available at full VIMS spectral resolution. A study of these maps in terms of spectral indicators, as done in \cite{Filacchione2022}, is presented briefly in Appendix \ref{app:spectral_indic}. The derived maps are found consistent with those of \cite{Filacchione2022}, and showing less photometric residual seams. The analysis of Dione's surface performed by \cite{Filacchione2022} remains valid. The spectral maps of Dione presented in this work are available here: \url{https://doi.org/10.5281/zenodo.21533377}.

\begin{figure*}[!htbp]
	\centering
	\begin{subfigure}{0.49\textwidth}
		\centering
		\begin{adjustbox}{clip,trim=0.cm 0.cm 0.9cm 0.cm,max width=0.9\linewidth}
			\includegraphics{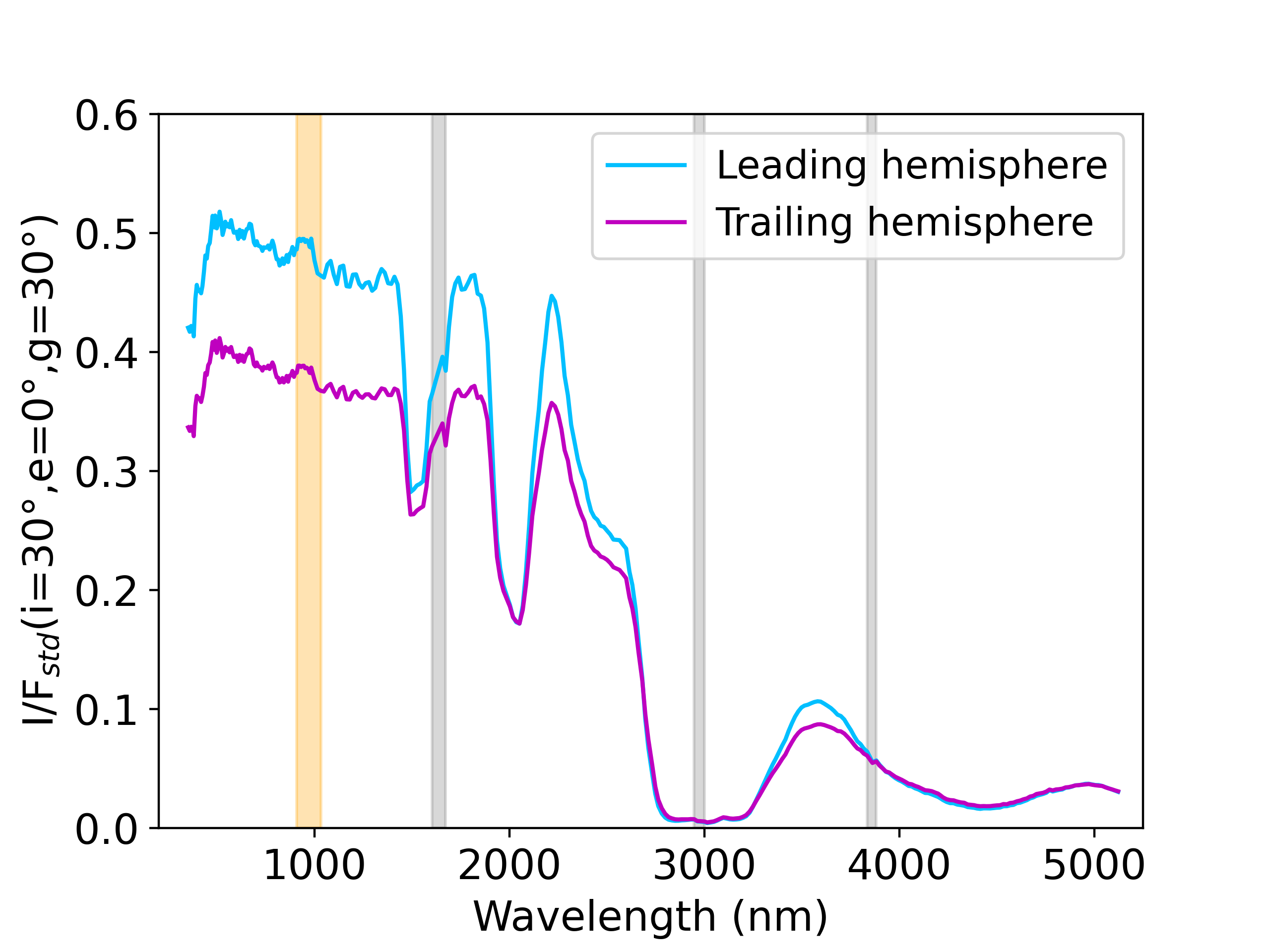}
		\end{adjustbox}
	\end{subfigure}
	\begin{subfigure}{0.49\textwidth}
		\centering
		\begin{adjustbox}{clip,trim=0.cm 0.cm 0.5cm 0.cm,max width=0.9\linewidth}
			\includegraphics{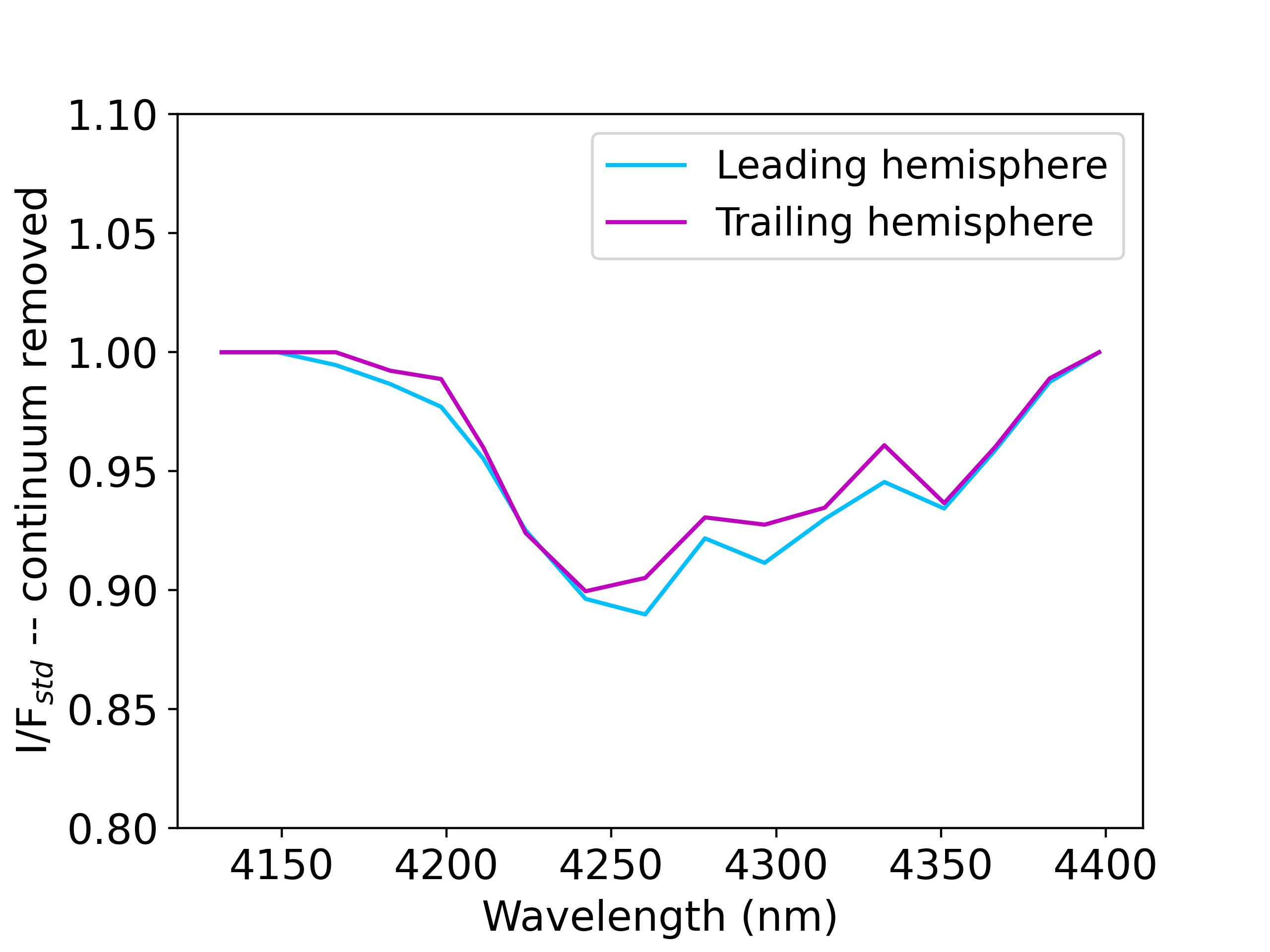}
		\end{adjustbox}
	\end{subfigure}
	\caption{Left panel: Medium spectrum of Dione's leading (blue) and trailing (magenta) hemisphere. The median spectrum of the leading hemisphere was calculated from 88\,733 spectra, and from 76\,649 spectra for the trailing hemisphere. Orange shaded area: VISIR bridging zone. Grey shaded areas: order sorting filters of the detector. Right Panel: continuum-removed spectra in the CO$_2$ absorption spectral range.}
	\label{fig:median_spec}
\end{figure*}

\section{Radiative transfer modelling}
\label{sec:radiative_transfer_modelling}

To further characterise Dione's surface and to derive estimates of the composition and physical properties of different regions of the moon, we used a radiative transfer model to perform unmixing of Dione's spectral maps. For the first time, the modelling was performed in a systematic way across the whole surface of the moon, while it was only applied to average spectra up to now \citep{Ciarniello2011, Clark2012, Filacchione2012}. Following previous works \citep{Poulet2002,PouletCuzzi2002,Cruikshank2005_moons,Ciarniello2019}, we used the Hapke radiative transfer model in the isotropic scattering approximation, that relies on the computation of the single scattering albedo $w$ to derive the reflectance of a mixture of components as a function of their optical constants \citep{Hapke2002}. The isotropic scattering approximation, widely used to estimate surface compositions of planetary surfaces \citep{Poulet2002,Cruikshank2005_moons,Ciarniello2011,Ciarniello2019}, assumes that light is scattered isotropically by the particles composing the medium, in the case of multiple scattering events.

Saturn moons' surfaces, although dominated by water ice, host significant amounts of non-icy contaminants \citep[see e.g.][and references therein]{Filacchione2022}. In Fig.\ref{fig:median_spec}, we report the median spectra of Dione's leading and trailing hemispheres, as obtained from the spectral map presented above. They display the well-known water ice absorption features at 1500, 2000, 3000 and 4500 nm \citep[see e.g.][]{Hendrix2018}, and a small Fresnel peak is noticeable at 3100 nm on the median spectra of both hemispheres. The occurrence of non-icy materials is primarily indicated by the UV-absorption shortward of $\sim$500 nm. In the case of Dione, the UV-downturn is preceded by a reflectance peak at $\sim$500 nm, which has been interpreted by \cite{Clark2012} as the effect of Rayleigh scattering from sub-\micron grains, including non-icy materials. Along with this, contaminants act also as darkening agents, determining albedo variability across the surface and reducing the depth and contrast of the spectral bands, as visible on the median spectrum of the trailing hemisphere compared to the one of the leading hemisphere in Fig.\ref{fig:median_spec}. Removing the continuum of the median spectra using a convex hull considering the wavelength range from 1376.95 to 2266.22 nm, we obtain a band depth of 0.39 for the leading hemisphere, against 0.29 for the trailing hemisphere, for the band centred at $\sim$1500 nm. For the band centred at $\sim$2000 nm, we obtain a band depth of 0.6 for the leading hemisphere, and of 0.51 for the trailing. Thus, the median band depth decreases by about 17\% between the leading and the trailing hemisphere.

The CO$_2$ characteristic absorption band absorption at $\sim$ 4260 nm has been detected at the surface of Dione from VIMS data after extensive averaging, and from JWST data \citep{Clark2008,Brown2025}. To examine this band, we removed the continuum of the median spectra of the leading and trailing hemispheres of Dione considering the range between 4131.83 and 4431.72 nm. On the right panel of Fig.\ref{fig:median_spec}, the CO$_2$ absorption centred at about 4260 nm is visible in both hemispheres, consistently with previous findings \citep{Clark2008,Brown2025}. This band is less resolved than the ones observed by \cite{Brown2025} from JWST data, and it is not detectable with reliability on individual pixels' spectra, due to the low S/N at long wavelengths. We therefore did not consider the CO$_2$ in the radiative transfer modelling.

The non-icy contaminants affecting Dione's surface have been hypothesised to be iron-based \citep{Clark2012} or carbon-based \citep{Poulet2003,Hendrix2010,Ciarniello2011,Postberg2008}. Due to the lack of evidence of iron-rich silicates in the Saturnian system \citep[see e.g.][]{Hsu2015,Postberg2018} and following previous studies showing that amorphous carbon and tholins are plausible candidates to account for the darkening and reddening of Saturn’s rings and moons \citep{Moroz2004,Cruikshank2005,Poulet2003,Ciarniello2011,Filacchione2012,Ferrari2026}, we considered these carbon-based contaminants in the spectral unmixing of Dione’s maps in this study.

Using Hapke radiative transfer theory \citep{Hapke2002}, we fitted the spectrum of each pixel in Dione's spectral maps by considering different populations of components and varying their grain size, abundance, or fraction, in order to determine their presence and relative contribution across the moon's surface. To reproduce the UV absorption observed in the spectra, we considered tholins, which have been successfully used as chromophores in intra-particle mixtures with water ice in previous modelling studies of Saturn's mid-sized moons \citep{Ciarniello2011, Filacchione2012, Ferrari2026} and rings \citep{Cuzzi2018, Ciarniello2019}. In this respect, we tested different types of tholins and found a best match with Triton tholins, in line with the results of \cite{Ciarniello2011, Filacchione2012} (see Appendix \ref{app:tholins}).
As an additional contaminant, and similar to other carbon-based compositional paradigms of the non-icy components for Saturn's moons and rings, we included amorphous carbon. Amorphous carbon acts as a broadband absorber capable of lowering the albedo of a surface and reducing the depth and contrast of water ice absorption bands \citep{Clark2008,Ciarniello2011,Filacchione2012, Cuzzi2018, Ciarniello2019, Ferrari2026}, while contributing to Rayleigh scattering when considered as sub-micrometer grains.

Following from this, and after extensive attempts, we considered four different grain populations to model Dione's surface:
(i) large (above micron) water ice grains mixed with tholins in an intra-particle mixture: this population primarily addresses water-ice absorption features and the UV absorption; 
(ii) sub-\micron amorphous carbon grains \citep{Clark2008,Ciarniello2011}, acting as a darkening agent and providing Rayleigh scattering;
(iii) large (above micron) water ice grains mixed with sub-\micron amorphous carbon grains in an intra-particle mixture: this population, even at sub-percent-level fraction of amorphous carbon, acts primarily as a broadband absorber with an overall positive VIS-NIR spectral slope and reduced water ice features;
(iv) sub-\micron water ice grains, contributing to Rayleigh scattering and complementing the larger-scale icy populations by accounting for a fine-grained fraction \citep{Domingue1995,Clark2012,Ferrari2026}.

For the modelling, we considered an intimate mixture of the above-mentioned populations of components, following previous studies \citep{Ciarniello2011,Ciarniello2019}. The modelling relies on the calculation of the reflectance factor according to Hapke theory in the isotropic scattering approximation \citep{Hapke2002}:
 \begin{equation}
 	\mathrm{I/F(i,e,g) = \frac{w}{4\pi}  \frac{\mu_0}{\mu_0+\mu} H(w,\mu_0)H(w,\mu)},
 	\label{eq:hapke}
 \end{equation}
 with $w$ the single scattering albedo, $\mu_0 = cos(i)$ and $\mu = cos(e)$; i and e being the incidence and emission angles, respectively. H(x) is the Ambartsumian–Chandrasekhar function, approximated in the second order by
\begin{equation}
	\mathrm{H(x) = \!\left(1 - w x \!\left[\, r_0 + \frac{1 - 2 r_0 x}{2}\,\ln\!\left(\frac{1+x}{x}\right) \right]\right)^{-1}},
	\label{eq:H}
\end{equation}
with $r_0=\frac{1-\gamma}{1+\gamma}$, $\gamma$=$\sqrt{1-w}$, and x =  $\mu_0$ or $\mu$. The single scattering albedo $w$ of the mixtures is computed as a linear combination of the single scattering albedo of the different populations, according to their cross-section fraction in the mixture.

The optical properties of the sub-micron water ice and amorphous carbon grains are computed following \cite{Clark2012}, while the equivalent slab model is used to calculate the single scattering albedo for the large water ice grains \citep{Ciarniello2011}. The effective complex optical constants of the intra-particle mixtures are calculated using the Maxwell-Garnett rule \citep{Ciarniello2011,Wu2018}:
\begin{equation}
\mathrm{\epsilon_{eff}=\frac{(2a+1)\epsilon_h}{1-a}},
\label{eq:maxwell_g_epsilon_eff}
\end{equation}
with
\begin{equation}
\mathrm{a=f_1\frac{\epsilon_1-\epsilon_h}{\epsilon_1+2\epsilon_h}}.
\label{eq:maxwell_g_a}
\end{equation}
$\epsilon_h$ is the dielectric constant of the host material (here water ice), $\epsilon_1$ the one of the material embedded in the host material matrix (here tholins or amorphous carbon), and $f_1$ is the volumetric fraction of the embedded component. The dielectric constant is related to optical constants by the formula  $\sqrt{\epsilon} = n+ik$, with n the real and k the imaginary part of the refractive index, respectively.

To perform the modelling, we made use of the optical constants of crystalline water ice, tholins, and hydrogenated amorphous carbon from the literature. To keep the number of free parameters to a minimum, we considered only crystalline and not amorphous water ice in the modelling, because Dione was found to be mostly covered in crystalline water ice from the constant infalling of crystalline E-ring particles on its leading hemisphere, and at the location of fresh craters and tectonic features \citep{Postberg2008,DalleOre2021}. For crystalline water ice, we used the optical constants derived by \cite{Warren1984} at 266.15~K for the range 350–1250 nm, by \cite{Mastrapa2008} at 120~K for the range 1250–2500 nm, by \cite{Mastrapa2009} at 120~K for the range 2500–3200 nm, and the optical constants of \cite{Mastrapa2009} corrected by \cite{Clark2012} at 120~K to better reproduce the reflectance spectrum of ice in the range 3200–5100 nm. We used the optical constants determined by \cite{Zubko1996} for hydrogenated amorphous carbon (ACH2), and the optical constants of Triton tholins from \cite{McDonald1994} and \cite{Cruikshank2005} (personal communication, see \cite{Ciarniello2011}). The choice of tholin type is discussed in Appendix \ref{app:tholins}. 

The best fit selection of each pixel of the moon's map is done using a Levenberg-Marquardt (LM) least square algorithm \citep{Ciarniello2011,Gavin2024levenberg} using \textit{IDL}'s function \textit{MPFITFUN}. In order for the model to find the global minimum and to produce the best fits, we sampled the parameter space using starting parameters and variability ranges of physical sense. Each parameter that varies in the modelling and their variation range is summarised in Table.\ref{tab:modelling_param}.

After extensive trial-and-error attempts, and with the aim to minimize the number of free parameters in the model and possible degeneracies, we kept fixed the parameters that appeared less robustly constrained in the minimization process. In particular, for the water ice sub-micron grains, we assumed a grain size of 0.3 \microns. Similarly, we fixed the sub-micron carbon grains at 0.2 \microns. Finally, the water-ice-carbon grain size was tied to the one of the water-ice-tholins grain, with a fixed 3\% fraction of carbon. These parameters are reported in Table.\ref{tab:modelling_param}, along with the range of the variation of the varying parameters.

  \begin{table*}
 	\centering
 	\begin{tabular}{lccc}
 		\hline
 		\multirow{2}{5em}{Parameter} & \multirow{2}{5em}{Abundance} & Fraction of contaminant & Grain size \\
        &  & inclusions & (\qty{}{\micro\meter}) \\
 		\hline
 		Large water ice grains with tholins & [0,1]  & [0,1] & [10,1000] \\
        Large water ice grains with carbon & [0,1]  & 0.03 & [10,1000] \\
 		Sub-micron water ice grains & [0,1]  & - & 0.3 \\
        Sub-micron amorphous carbon   & [0,1]  & - & 0.2 \\
 		\hline
 	\end{tabular}
 	\caption{Free and fixed parameters in the model. When free, range of their variation.}
 	\label{tab:modelling_param}
 \end{table*}

\section{Results}
\label{sec:results}

\subsection{Spectral fits}

\begin{figure*}[!htbp]
	\centering
	\begin{adjustbox}{clip,trim=0cm 0cm 0.7cm 0cm,max width=\linewidth}
	\includegraphics[width=0.72\linewidth]{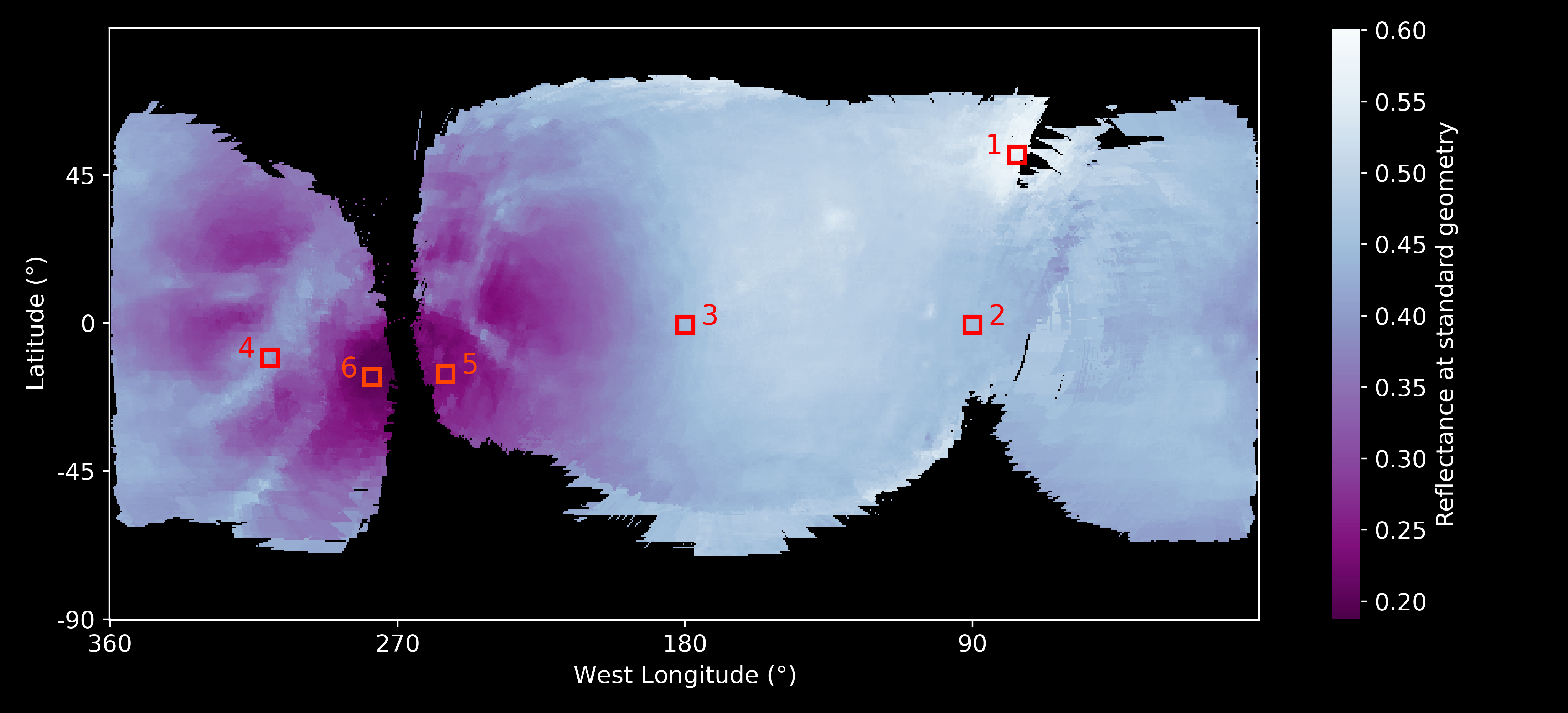}
	\end{adjustbox}
	\vspace{1em} 
	\begin{adjustbox}{clip,trim=0cm 0.7cm 0cm 0cm,max width=\linewidth}
	\includegraphics[width=0.7\linewidth]{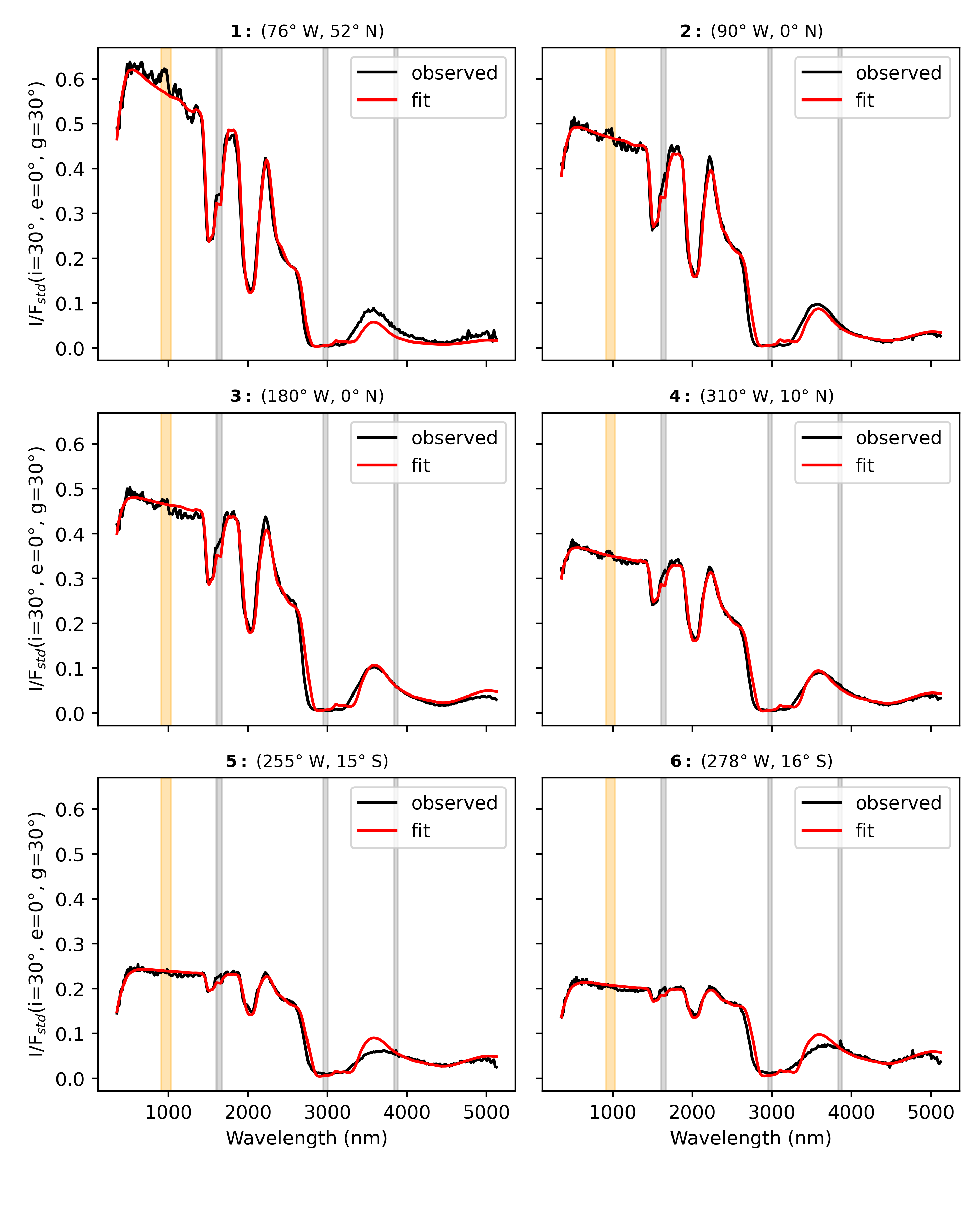}
		\end{adjustbox}
	\caption{Spectra of selected pixels on the surface of Dione, in decreasing albedo. The map of Dione at 1047.55 nm is displayed in the above panel, and the selected regions corresponding to the displayed spectra are highlighted as numbered red squares. The number in the title of each spectral plot is associated to the corresponding red square, with related coordinates. Black: original spectrum, red: spectral fit provided by the model. Orange shaded area: VISIR bridging zone. Grey shaded areas: order sorting filters of the detector.}
	\label{fig:Dione_pix}
\end{figure*}

Fig.~\ref{fig:Dione_pix} presents a sample of spectra selected from regions of the surface of Dione spanning a wide range of albedo, from the least to the most contaminated. The location of bandpass filter junctions affecting the data at 1625.23 and 1641.60 nm, from 2947.26 to 3000.72 nm, and from 3834.72 to 3881.67 nm, are highlighted in grey. We can first note that considering Triton tholins allows a satisfactory fitting of the steep UV slope below 800 nm for every spectra, which is further discussed in Appendix \ref{app:tholins}. Second, we can see that the peak around 500 nm governed by the scattering of sub-micron grains \citep{Clark2008,Clark2012} is well modelled considering amorphous carbon grains.

More precisely, panel 1 of Fig.\ref{fig:Dione_pix} corresponds to the fresh Creusa crater's rays and to material excavated at the moment of the impact that generated this crater \citep{Stephan2010,Scipioni2013,HirataMiyamoto2016}. This crater corresponds to the highest values of the mapped reflectance factor at standard geometry, and we can see a bright area surrounding it on the map of Fig.\ref{fig:Dione_pix}. The observed and modelled spectra of this crater match well before 2600 nm, and they display the deepest water ice absorption bands and the steepest slope from the VIS to around 2600 nm on the surface of Dione, as noted by \cite{Stephan2010}. We can see clearly on the observed spectrum the weak water ice band at 1250 nm, indicative of the purity of water ice in this region \citep[e.g.][]{Scipioni2014}. The presence of an absorption band around 1650 nm, indicative of crystallinity, cannot be confirmed because it is the location of an order sorting filter of the detector \citep{Filacchione2012}.

Panel 2 and 3 of Fig.\ref{fig:Dione_pix} correspond to water-ice-rich zones little contaminated by the darkening agents in the leading hemisphere of Dione, as can be deduced from the high reflectance values and the depth of the spectral bands in these zones. These panels show as well a good agreement between the observed and modelled spectra.

Panel 4 of Fig.\ref{fig:Dione_pix} shows the water-ice-rich spectrum characteristic of the wispy terrains in the trailing side of Dione, and the modelled spectrum is again in good agreement with the observed one. Finally, panels 5 and 6 correspond to the darkest albedo regions of Dione, and show the water-ice spectra the most affected by contaminants: the $\mathrm{I/F_{std}}$ values are the lowest there, and the characteristic spectral bands of water ice are much reduced compared to higher albedo regions. However, the observed and modelled spectra show again a good agreement up to 2600 nm. Overall, the fits obtained with the modelling are of good quality across the entire surface of Dione. The fact that the populations considered for the modelling provide good fitting for both bright and dark regions of the moon shows that tholins and hydrogenated amorphous carbon are reasonable candidates as darkening agents of Dione's surface, which is in agreement with previous findings \citep{PouletCuzzi2002,Poulet2003,Filacchione2012,Ferrari2026}.

\clearpage

To evaluate quantitatively the quality of the fitting, we calculated the mean normalised absolute residuals (or Mean Absolute Percentage Error MAPE) between the observed and predicted spectra, for each wavelength. It expresses as follows:
\begin{equation}
    MAPE(\lambda) = \frac{1}{N_\lambda} \sum_{i=1}^{N_\lambda} \frac{|I/F^{obs}_i(\lambda)-I/F^{pred}_i(\lambda)|}{|I/F^{obs}_i(\lambda)|},
\end{equation}
with $N_\lambda$ the number of spectra at a given wavelength $\lambda$, $I/F^{obs}_i$ the observed reflectance value at a given wavelength for a given spectrum i, and $I/F^{pred}_i$ the predicted one. We calculated the median value of the MAPE over different regions of the spectrum. Up to 2598.07 nm, the MAPE has a median value of 1.9\% and is below 12.5\% for every wavelength, indicating a good quality of the fitting. From 2598.07 to 3415.46 nm, the median value of the MAPE is of 56\%, characteristic of the artificial blow up of the metric because the observed reflectance is close to 0. Finally, longward 3415.46 nm, the median value of the MAPE is of 14.8\%, indicating a moderate quality of the fitting. To summarize, the spectra can be considered well fitted up to 2.6 \microns.

The fact that the spectra are consistently less well-fitted after 2600 nm can have several explanations. First, this portion of the spectrum is difficult to model, because of how single and multiple scattering are treated in the Hapke modelling \citep{Hansen2009}. Moreover, the optical constants available for this wavelength range are not of the best quality. Indeed, \cite{Clark2012} modified the optical constants of water ice derived by \cite{Mastrapa2009}, to improve the matching between Hapke modelling of water ice with laboratory spectra. We are using these modified constants in this study, but the values derived by \cite{Clark2012} may still be affected by the chosen set of parameters of the Hapke modelling \citep{Ciarniello2019}.

Another explanation could be that the penetration depth of photons into the surface changes with the wavelength, with photons penetrating further into the surface where the value of the species' imaginary part of the refractive index is lower \citep{McClure2026}. Thus, we could be sampling a shallower layer of the surface longward of 2600 nm, which could explain the less accurate fitting in this range given that the fit is mostly driven by the spectral features before 2600 nm.

According to \cite{Filacchione2016_temp_maps}, temperature can affect the position of the 3600 nm water ice band, shifting it towards shorter wavelengths when the temperature is lower \citep{Filacchione2016_temp_maps}. Here, the optical constants of water ice considered for wavelengths longward 3200 nm were acquired at 120~K \citep{Mastrapa2009,Clark2012}, which is consistent with the mean temperature of Dione of 98--118$\pm$5~K retrieved by \cite{Filacchione2016_temp_maps}. A maximum temperature of 140~K was found correlated with the darker units on the trailing hemisphere of Dione \citep{Filacchione2016_temp_maps}, and this higher temperature could explain the clear shift in the 3600 nm band position between the observed and the fitted spectra of dark units 5 and 6 on Fig.\ref{fig:Dione_pix}.

Moreover, seasonal variations on Dione impact the temperature of its surface. Indeed, Saturn completes a revolution in about 29 Earth years, thus each of Dione's seasons lasts about 7 Earth years. Cassini arrived in the Saturn system during Saturn's northern winter solstice in 2004, and monitored the System until its northern summer solstice in 2017. Thus, the subsolar point latitude on Dione continuously shifted for the duration of the mission, affecting the surface temperature at a given location, which could add a bias in the distribution of the 3600 nm band.

The position and shape of the 3600 nm peak is affected as well in case of mixing of water ice with materials having absorption features in this spectral range, such as organic materials \citep{Filacchione2016_temp_maps,Imanaka2012}. Thus, the discrepancy between the observed and modelled spectra in this range could indicate the presence of a species mixed with water ice not included in the current model. However, the mismatch alone does not provide enough evidence to identify any specific species. According to their refractive indices (displayed in Fig.\ref{fig:n_k_Tritontholins} Appendix \ref{app:tholins}), the Triton tholins are unlikely to be responsible for the poor fitting longward 2600 nm. In any case, the poor fitting of the observed spectra in this range should not have a significant impact on the inferred abundance of contaminants, as these are primarily constrained by the overall albedo level and the spectral behaviour in the UV range.

Finally, a Fresnel peak at 3100 nm can be seen on the simulated spectra of Dione's surface, and on the observed spectra of bright regions of Dione, such as around Creusa crater (Fig.\ref{fig:Dione_pix} panel 1).  The darker the region, the less visible the Fresnel peak in the observed spectra. This peak is generated by scattered light by large grain particles from surface reflection, and it is characteristic of the crystalline or amorphous nature of water ice depending on its complexity \citep{HansenMcCord2004,Stephan2010}. The intensity of the Fresnel peak is known to weaken with increasing temperature and decreasing grain size \citep{Filacchione2014,Stephan2021}. Since the dark units of Dione were found to show higher temperatures \citep{Filacchione2016_temp_maps} and to be covered in finer grains compared to the rest of Dione's surface \citep[see e.g.][and the following]{Scipioni2013}, the observed decrease in intensity in the Fresnel peak in the dark units is expected. In the modelled spectra, the Fresnel peak is visible and shows the same intensity between the different terrains. A reason for this could be that the increase in temperature in the dark units is not taken into account in the modelling, resulting in an increase in the intensity of the peak in the modelled spectra. Moreover, as mentioned above, we considered only crystalline water ice in the modelling, where the Fresnel peak appears sharper and shows more structure \citep{HansenMcCord2004}. Using optical constants for amorphous ice could have helped damping the Fresnel peak in the dark regions of the moon, since they appear to be composed of up to about 30\% of amorphous ice \citep{Newman2009,DalleOre2021}.

\begin{figure*}[!htbp]
	\centering
	\begin{subfigure}{0.9\textwidth}
		\centering
		\begin{adjustbox}{clip,trim=0cm 0cm 0.3cm 0cm,max width=\linewidth}
			\includegraphics[scale=0.42]{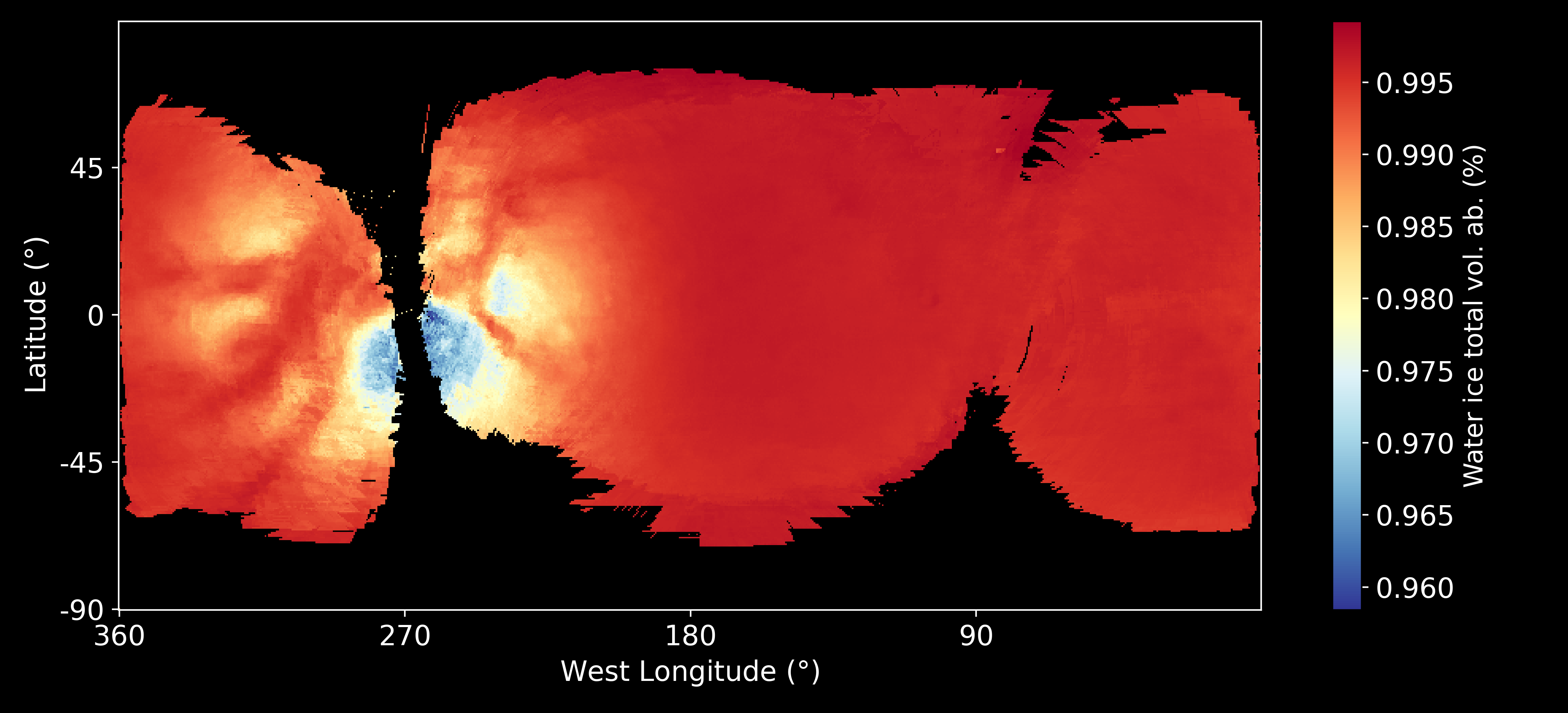}
		\end{adjustbox}
	\end{subfigure}%
    \vspace{-2pt}  
	\begin{subfigure}{0.9\textwidth}
		\centering
		\begin{adjustbox}{clip,trim=0cm 0cm 0.3cm 0cm,max width=\linewidth}
			\includegraphics[scale=0.42]{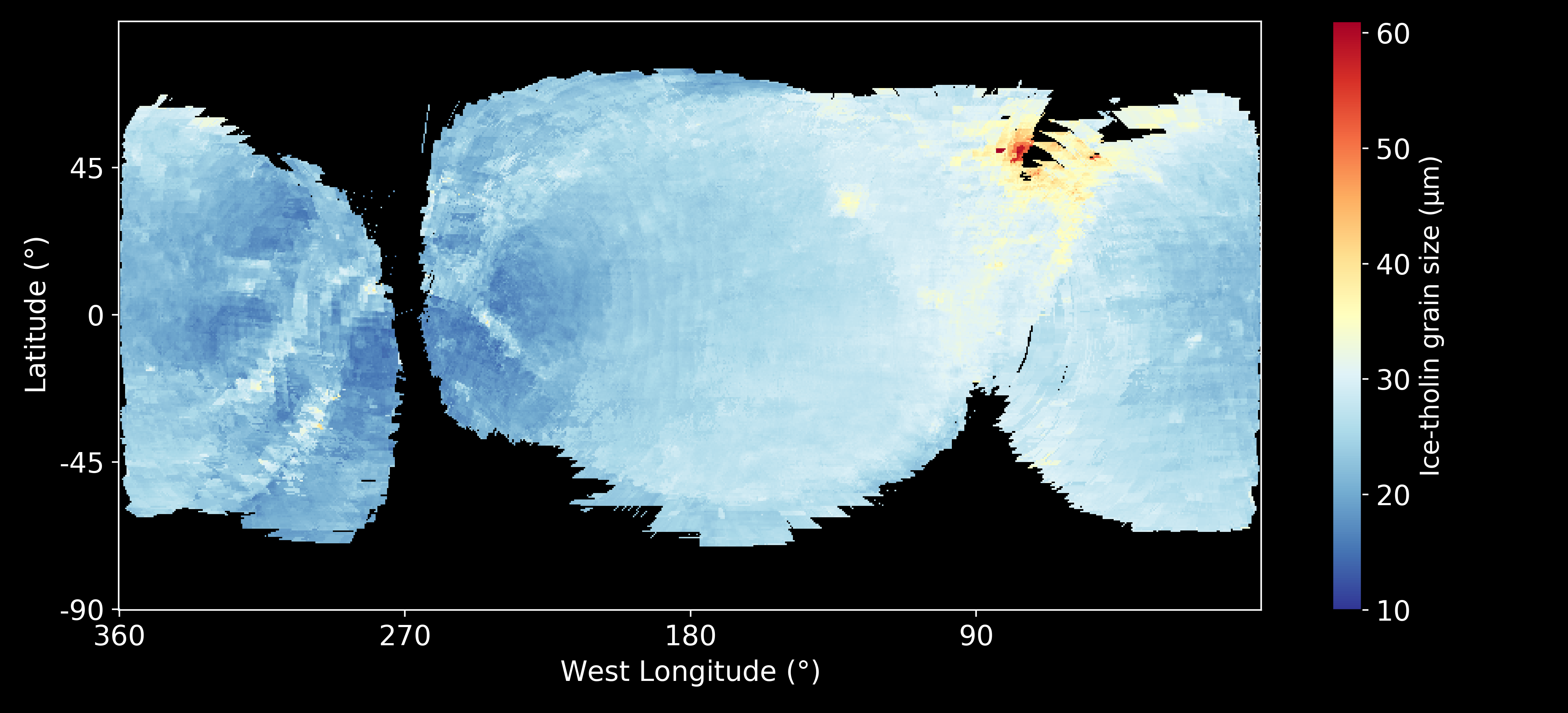}
		\end{adjustbox}
	\end{subfigure}%
	\vspace{-2pt}  
	\begin{subfigure}{0.9\textwidth}
		\centering
		\begin{adjustbox}{clip,trim=0cm 0cm 0.3cm 0cm,max width=\linewidth}
			\includegraphics[scale=0.42]{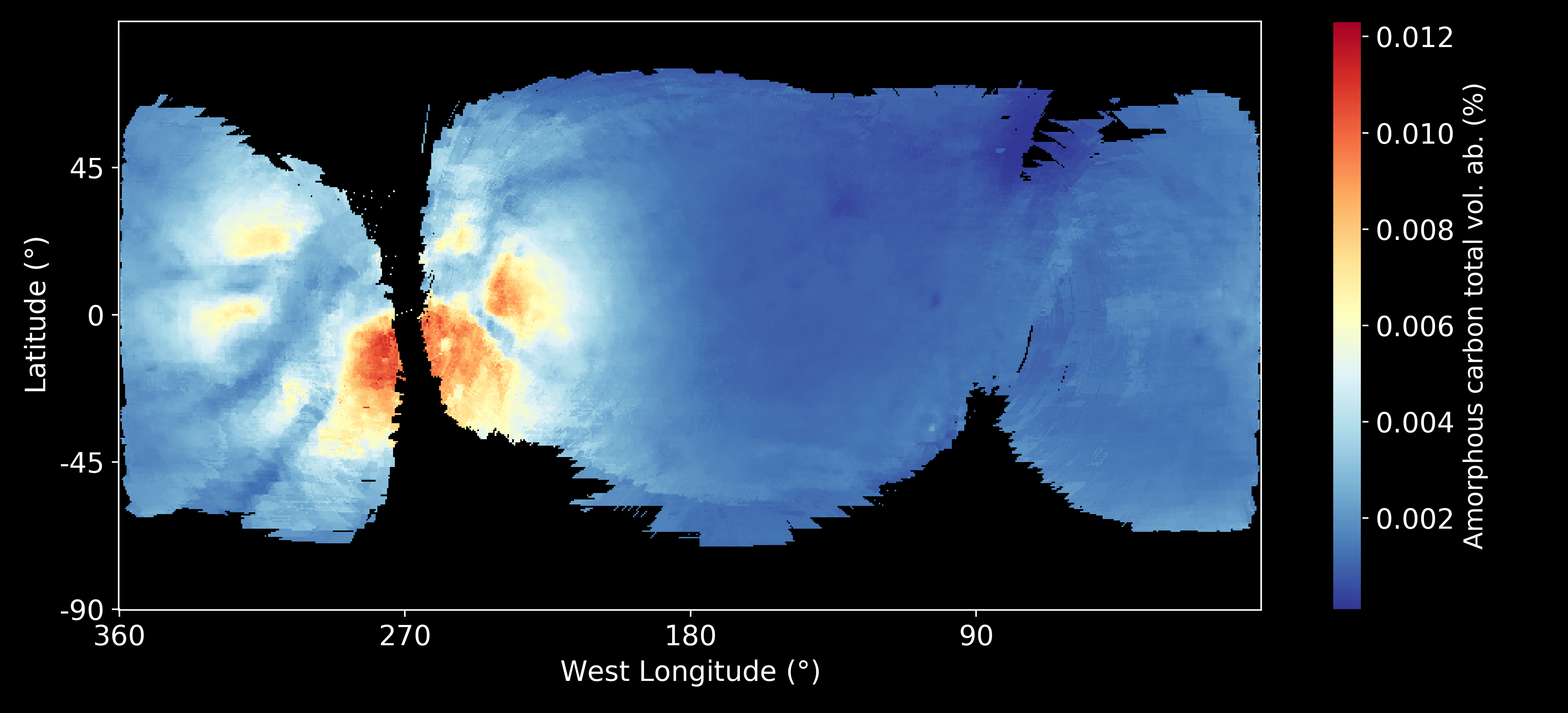}
		\end{adjustbox}
	\end{subfigure}%
    \vspace{-2pt}  
	\begin{subfigure}{0.9\textwidth}
		\centering
		\begin{adjustbox}{clip,trim=0cm 0cm 0.3cm 0cm,max width=\linewidth}
			\includegraphics[scale=0.42]{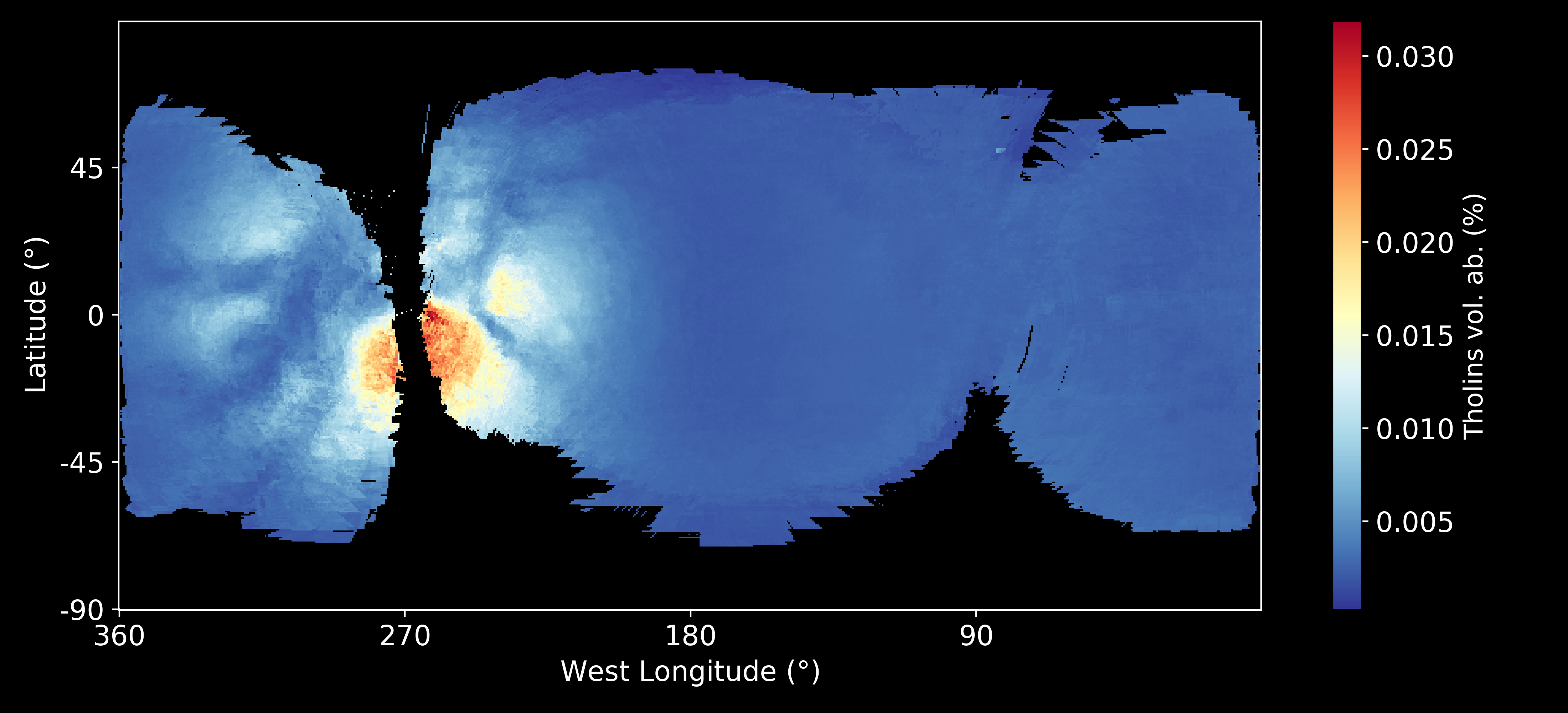}
		\end{adjustbox}
	\end{subfigure}
	\caption{Compositional maps of Dione obtained from the modelling. From top to bottom: total volumetric abundance of water ice; grain size of water ice grains with tholins inclusions; total volumetric abundance of amorphous carbon; and volumetric abundance of tholins. All maps share the same colour palette.}
	\label{fig:compo_maps}
\end{figure*}

\clearpage

\subsection{Compositional maps}

Some of the compositional maps generated for each parameter varied in the model are displayed in Fig.\ref{fig:compo_maps}, and in Fig.\ref{fig:add_compo_maps} in appendix. The pixels located at 82$^{\circ}$W, 50$^{\circ}$N exhibit spurious values in these maps, because the fitting failed due to anomalous data points in the spectra, with reflectance values close to zero at wavelengths longer than 4500 nm. These pixels are not being considered in the following analysis.

According to the map on the top panel of Fig.\ref{fig:compo_maps} showing the volumetric abundance of water ice across the surface, Dione is globally covered in water ice. The contaminants account for at most about 5\% of the total volumetric abundance of the modelled species at the apex of the trailing hemisphere. On the two bottom panels of the figure are shown the volumetric abundance of amorphous carbon and tholins over the whole surface of Dione. From these maps, it is clear that both populations are most abundant in the moon's trailing hemisphere, with the highest abundance being of 1.2 vol\% of amorphous carbon and 3.2 vol\% of tholins on the apex of this hemisphere. The median volumetric abundance for amorphous carbon is of 0.3 vol\% in the trailing and 0.1 vol\% in the leading hemisphere of Dione, and tholins account for a median volumetric abundance of 0.4 vol\% in the trailing and 0.25 vol\% in the leading hemisphere. According to these maps, the least contaminated zones appear to be the moon's leading hemisphere, along with the wispy terrains crossing the trailing hemisphere and fresh craters, such as as Sagaris crater (104$^{\circ}$W, 5$^{\circ}$N), Herbesus crater (156$^{\circ}$W, 35$^{\circ}$N), and Creusa crater (76$^{\circ}$W, 49$^{\circ}$N), where we find less than a fraction of percent of contaminants in volumetric abundance.

The map of the grain size of ice-tholin grains is shown in the second panel of Fig.\ref{fig:compo_maps}. On this map, we can see that the largest grain sizes are found around Creusa crater, which is consistent with the findings of \cite{Stephan2010,Scipioni2013}. Indeed, this region where fresh water ice is exposed has been affected for a shorter timescale by the sputtering to which the moon is subject \citep{Scipioni2013}, hence preserving larger water ice grains. Here, we find water ice grains reaching values around 61 \micron where Creusa crater is located. The Sagaris and Herbesus craters are also associated with larger grain sizes of around 40 \microns, consistent with the excavation of fresher ice there.

The smallest grains are found in the dark terrains of Dione, the lowest albedo region in the trailing hemisphere of the moon. With a median grain size of ice-tholin grains of $\sim$23 \microns, this hemisphere could be more visibly affected by sputtering by charged particles bombardment and micrometeorites impacts. Indeed, this moon's hemisphere is not coated by fresh E-ring grains that can mask the effect of these phenomena, like on the leading hemisphere \citep{Scipioni2013}. The steep faults "wispy terrains" crossing the trailing hemisphere are clearly distinguishable in this map, showing larger grain sizes (of about 30 \microns) than the more contaminated zones. These faults are younger than the dark terrains, and exposed fresher ice subject to sputtering processes for a shorter timescale than the surrounding dark terrains \citep{Newman2009,DalleOre2021}, which could explain their larger grain size.

Moreover, the grain sizes at the surface of Dione have to be small enough to be transparent to CIRS \citep{Ferrari2026}, which constrains the grain size of water ice grains to micrometer sizes. Exploiting the CIRS dataset and applying a Mie-Hapke model \citep{Ferrari2024}, \cite{Ferrari2026} constrained the effective grain size of the regolith of Dione's trailing hemisphere from its thermal emission. Studying the spectral slopes, band depths and Bond albedo of the moon, they found that this hemisphere is covered in millimetre-sized grains (1-5~mm) coated by micrometre-sized grains (2–5~\microns) contaminated with less than 0.1\% of both amorphous carbon and tholins. They considered an intramolecular mixing of both tholins and amorphous carbon in water ice grains. In our modelling, we considered two populations of large and sub-\micron water ice grains, so our results are not directly comparable with those of \cite{Ferrari2026}. However, considering sub-\micron ice grains of 0.3 \microns, we find a grain size of ice-tholin grains for the darkest units of Dione's trailing hemisphere ranging between 13 and 20~\micron (see Fig.\ref{fig:compo_maps}), which is smaller than the median grain size of 25 \micron we obtain for Dione's surface and appears realistic.

\begin{figure*}[!htbp]
	\centering
	\begin{adjustbox}{clip,trim=0cm 0.cm 0.3cm 0cm,max width=\linewidth}
	\includegraphics[width=0.8\linewidth]{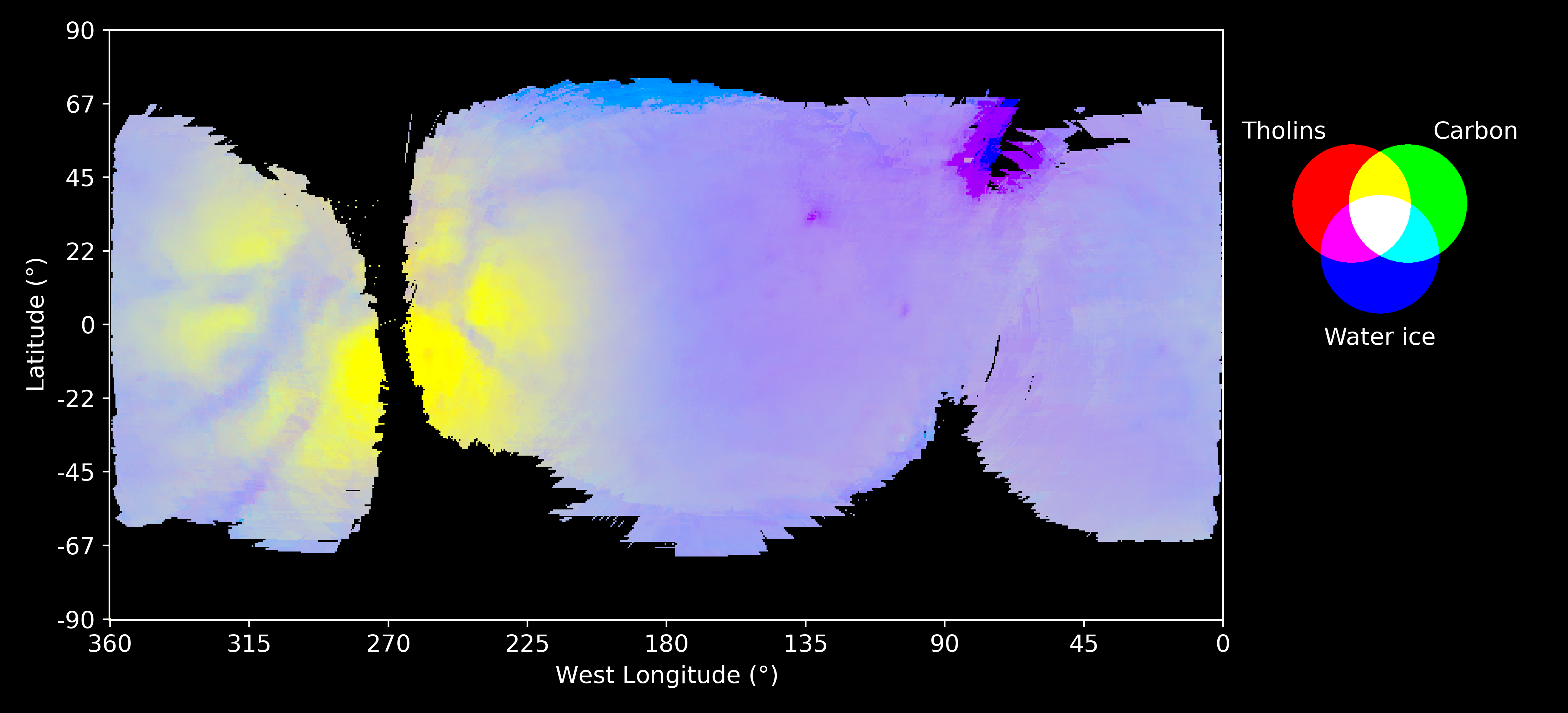}
		\end{adjustbox}
	\caption{Dione RGB overlap of the volumetric abundance of water ice (blue), of tholins (red) and of amorphous carbon (green). The colours corresponding to the abundance of tholins and amorphous carbon have been enhanced for a better visual representation.}
	\label{fig:RGB}
\end{figure*}

On Fig.\ref{fig:RGB} is shown the RGB overlap of the volumetric abundance map of tholins (in red), amorphous carbon (in green) and water ice (in blue). This map was produced by converting the volumetric abundance map of tholins, amorphous carbon and water ice to respective red, green and blue channels. First, the first and 99th percentile of the data used to produce each volumetric abundance map were calculated, in order not to be influenced by potential outliers (that would be encompassed in the 0th and 100th percentiles) for the final visualisation in a composite RGB map. These percentiles were used as the minimal and maximal values of each individual map, and the maps were normalised between 0 and 1 before being grouped into the RGB map, to ensure proper mixing of the three independent maps. On Fig.\ref{fig:RGB}, the colours corresponding to tholins and amorphous carbon have been boosted, by doing data$^{\alpha}$ to the data used to make the maps, respectively considering a boosting parameter $\alpha$ of 0.15 and 0.2. This has been done to allow for a better visualisation of the contaminants' repartition over the whole surface of the moon, since their signals are weaker than the one of water ice. As a note, such RGB plot using different scaling parameters for the three parameters is only useful as a visualisation tool, and does not provide a direct visual comparison of the normalised abundances of the species.

We can see on Fig.\ref{fig:RGB} that the only region of Dione that appears to be unsoiled from both tholins and amorphous carbon is Creusa crater. This result is consistent with the findings of \cite{HirataMiyamoto2016,Stephan2010,Scipioni2013}, who determined that Creusa is one of the youngest geological features on Dione, and has thus been exposed for a shorter time to the exogenic processes impacting its surface. This further confirms that the impact that generated Creusa crater is recent in the geological history of the moon. On the contrary, Dione's whole leading hemisphere appears enriched in tholins, including the small craters of Sagaris and Herbesus. This result is in agreement with the hypothesis of \cite{Hendrix2018_exogenic}, who suggested that the processing of organic-rich Type 2 E-ring grains during their travel to Dione would result in a coating of the moon by reddened grains. Similarly, the wispy terrains on the trailing hemisphere of the moon appear quite free of amorphous carbon, but richer in tholins than the region around Creusa crater.

On the trailing hemisphere, the volumetric abundance of tholins and of amorphous carbon appear strongly correlated. This hemisphere is the most bombarded by electrons of energies from 10 to 100 of keV \citep{Carbary2009,Schenk2011,Paranicas2012,Hendrix2018_exogenic}, so this correlation could be indicative of a genetic causal link between the two populations, as will be discussed in the following.

\section{Discussion: exogenous processes and darkening agents}
\label{sec:discussion}

Studying the agents responsible for the darkening and reddening of the surfaces of Saturn’s mid-sized icy moons requires considering each contributing process, which is challenging because they occur simultaneously and can have opposing effects \citep[e.g.][]{Paranicas2012,Howett2018}. On the map of Fig.\ref{fig:RGB}, we can see that Dione's trailing hemisphere shows the greatest concentration in tholins and amorphous carbon. As mentioned in the introduction, this hemisphere is preferentially bombarded by electrons of $\sim$10-100~keV \citep{Carbary2009,Schenk2011}, and by cold plasma particles. In the laboratory, tholins are usually synthesised either from UV irradiation or from cold plasma discharge \citep[see][and references therein]{Brasse2015}, and cold plasma particles are effective at producing tholins \citep{Khare1984,Brucato2010,Imanaka2012,SciammaOBrien2023}. \cite{Thompson1994} found as well that magnetospheric electrons of energies $<$20~keV can produce enough tholins to supply at least a significant fraction of Titan's haze, even though the production rate of tholins peaks well below the level of maximum electron energy deposition. Therefore, charged particles in the regime of energy of those impacting Dione's trailing hemisphere appear efficient at producing tholins. On the other hand, the impact of energetic electron ($\gtrsim$1~Mev) on the leading hemisphere of Dione can be considered negligible, because of the decrease of the MeV electron fluxes with distance from Saturn \citep{Paranicas2012}. In any case, such energetic particles would likely break the molecular bonds of tholins, as such high energy particles are able to break molecular bonds of hydrocarbons \citep{Tombrello1987}, which would destroy the tholins and lead to the formation of new molecules.

The reddish colour of tholins in the visible range is controlled by the abundance and size distributions of conjugated structures, which is determined by their formation chemistry, or by their modification by the breaking of bonds by hydrogen \citep{Imanaka2004,Cruikshank2005}. The optical constants of tholins are fixed in our model, so tholins cannot get numerically reddened. An increased reddening can only be accounted for by the algorithm by increasing the abundance of tholins. Therefore, it is possible that the regions where tholins appear more abundant in Dione's compositional maps (Fig.\ref{fig:compo_maps} and \ref{fig:RGB}) are in fact regions of more processed redder tholins.

Ion irradiation experiments have been performed on complex hydrocarbons, of which organic residues on the surfaces of primitive outer Solar System objects can be considered analogues \citep{Moroz2004}. The reddish organic residues exposed to long-term or heavy irradiation were found to evolve into amorphous carbon (carbonization phenomenon) by the loss of their H, O and N heteroatoms, their colour getting gradually more neutral \citep{Andronico1987,Strazzulla1998,Moroz2004,Poch2016}. In other words, the longer tholins are exposed to irradiation, the more they form a dense carbon network and the lower the albedo of the surface becomes \citep{Strazzulla1998,Moroz2004}. This could explain the strong correlation between tholins and amorphous carbon we observe on the apex of the trailing hemisphere of Dione: this region being the most bombarded by charged particles, tholins can both be produced and subsequently space-weathered on this specific region of Dione's surface.

Fig.\ref{fig:Dione_pix} shows that the dark regions of the trailing hemisphere, that we modelled as the richest in tholins and amorphous carbon, exhibit a pronounced UV downturn, a redder visible spectral slope, and shallower water ice absorption bands than brighter regions of the surface. Magnetospheric processes such as energetic electrons bombardment could both lead to the production and processing of tholins in water ice, and to the sputtering of water ice in the trailing hemisphere, leading to a loss of volatile elements and to the formation of organic-rich layers and/or a dark lag deposit \citep{Poch2016}, as hinted for Dione by \cite{Stephan2010} and suggested for the cold classical Kuiper Belt Object Arrokoth by \cite{Quirico2023}. The correlation we see between tholins and amorphous carbon could thus be evidence of a causal link, as hinted by \cite{Clark2008} in their consideration of a `dark, red' material as a contaminant for the moon's surface. The darkening and reddening of the moons could therefore be explained by considering tholins at different stages of processing, such that the neutral absorber and the contaminant responsible for UV absorption correspond to a single material on the surface of Saturn's mid-sized icy moons. The tholins and amorphous carbon considered as two different species in the modelling could thus be seen as two end-members of one single phenomenon, corresponding to the processing of tholins, going towards the formation of a lag deposit and to their carbonisation.

However, correlation does not necessarily mean causality \citep{Hendrix2018}. It is possible that dark material, here modelled as amorphous carbon, gets implanted on the surface of Dione \citep{Clark2008}. This dark material could be any other neutral absorber, such as silicates or iron-based contaminants, or could be a mix between another neutral absorber and amorphous carbon \citep{Cuzzi2018}. In that case, the correlation we see between tholins and amorphous carbon would not be evidence of a genetic link, but would result from the bombardment of the moon's surface both by exogenic dark material and charged particles. On the leading hemisphere, the impact of this bombardment could be masked by the deposition of E-ring grains on the surface \citep{Scipioni2013}, making it harder to distinguish between phenomena such as the processing of organics and the deposition of exogenic dark material.

The leading hemisphere of Dione is more water-ice rich and less contaminated than its trailing hemisphere, as noted in Sect.\ref{sec:results} and consistently with previous findings \citep[e.g.][]{Schenk2011,Hendrix2018,Hendrix2018_exogenic,Filacchione2022}. As mentioned in the introduction, E-ring particles get deposited preferentially on Dione's leading hemisphere, resulting in a bright less contaminated surface \citep{Kempf2018,Filacchione2022}. We can note on Fig.\ref{fig:RGB} that tholins appear rather uniformly present on the moon's leading hemisphere. This result is in agreement with the hypothesis made by \cite{Hendrix2018_exogenic} regarding the transport and ageing of organic species in E-ring grains: it is possible that the organics present in Type 2 E-ring grains get processed during their travel to Dione, resulting in the deposition of ice grains rich in tholins at the surface of the moon. The only pure water ice rich region on Dione's surface is Creusa crater, a young geological feature where fresh water ice was excavated \citep{Stephan2010,Scipioni2013,HirataMiyamoto2016}. This crater has been exposed to E-ring grains deposition for a shorter time than the rest of the moon, and the purity of water ice at this location compared to the rest of Dione's surface is consistent with the hypothesis of \cite{Hendrix2018_exogenic}.

The scenario proposed by \cite{Hendrix2018_exogenic} comes from the observation that there are more Type 2 grains in the E-ring than salt-rich or silicate-rich grains, as measured in Enceladus' plume \citep{Postberg2008}. Therefore, \cite{Hendrix2018_exogenic} considered this population of organics-rich grains the most relevant regarding the reddening of the moons. If this hypothesis is correct, we would expect the leading hemisphere of Rhea to be more tholin-rich than the leading hemisphere of Dione, since Rhea is located further from Enceladus, and thus E-ring grains containing more processed tholins would coat this moon's surface. Similarly, the regions of Tethys where E-ring grains get preferentially deposited \citep[above the saturnian and anti-saturnian hemispheres][]{Kempf2018,Howett2018}, should show be less tholin-rich than the leading hemisphere of Dione. This hypothesis will be tested in Ciarniello et al. (2026) (in prep.) and in future works.

However, \cite{Nolle2024} find the spectral frequency of Type 2 organics-rich grains to decrease with distance with Saturn, while the abundance of Type 3 salt-rich grains peaks slightly before Dione. More specifically, they find that the spectral frequency of Type 3 grains reaches 22\% at the orbit of Dione, while 15\% of E-ring grains show a Type 2 at this distance from Saturn. To explain this observation, they suggest that Type 2 organics-rich E-ring grains are more susceptible to chemical alteration than Type 3 grains, leading to the removal of organics from the ice particles by solar and cosmic radiations with time. Type 5 grains, the richest in salts, are most abundant between the orbits of Dione and Rhea but contribute to only 2\% at the orbit of Dione.

Furthermore, \cite{Nolle2024} found that sodium and potassium salts (NaCl and KCl) are the most abundant salt species in the E-ring. They did not find as much Na-dominated Type 5 E-ring grains than K-dominated ones, but they hypothesize that this is due to an observational bias, and that the population of Na-dominated Type 5 grains should be much larger than the K-dominated one. Therefore, the leading hemispheres of Dione and Rhea should be impacted by E-ring grains rich in mostly sodium salts.

The irradiation of sodium salts is known to give an orange-yellow-brownish colour to the salts, due to the creation of colour F-centres in the salts' lattice linked to an absorption band around 0.46 \micron \citep{HandCarlson2015,Hibbitts2025}. The absorption band in the NUV observed on Dione's spectra is located roughly around 0.46 \micron, and could correspond to the presence of irradiated NaCl-rich water ice grains. Therefore, another explanation for the reddening of Dione's leading hemisphere, modelled here by considering tholins, could be the deposition of salt-rich E-ring grains. Indeed, irradiated salts are able to explain the observed colour of Europa's surface \citep{HandCarlson2015}.

However, the presence of salts impact the water ice spectrum in various ways. Considering frozen NaCl brines at 3.5 \% w/v, \cite{Hibbitts2025} found that the IR spectrum of the brine is similar to the one of water ice, except for the presence of small features around 1800 and 1950 nm. They also noted that the 3000 nm region of the brine is strongly distorted compared to the one of pure water ice, showing a complex spectral structure from 2800 to 3500 nm. We do not observe such complex spectral structure in the spectra of Dione, arguing against the presence of highly irradiated salts at the moon's surface. No optical constant of irradiated salts over the full wavelength range considered in this study is available to date, thus salts could not be included in our modelling.

Even though \cite{Nolle2024} detect a decrease in the spectral frequency of Type 2 organics-rich grains with distance from Enceladus, these grains still encompass 15\% of E-ring grains at Dione's orbit. According to \cite{Cruikshank2005}, even small concentrations of tholins can change the colour of an object's surface. Plus, since the reddening is correlated with a darkening of the moon's surface, a neutral absorber would have to be considered to act simultaneously as the salts to explain the observed colour trend on Dione's surface. Thus, and until further studies of salts, the processing of organic-rich E-ring grains remains a valid theory to explain the reddening of icy moons surfaces. The contribution of salts on the reddening of Saturn's mid-sized icy moons should nonetheless be explored in future works, as they could at least contribute to the moons' reddening. 

Finally, solid state CO$_2$ has been detected on the surface of most of Saturn's mid-sized icy moons \citep{Buratti2005,Clark2005,Brown2006_CO2,Cruikshank2007,Cruikshank2010}, including Dione \citep{Clark2008,Cruikshank2010,Brown2025}. At the surface of Dione, the signature at 4260 nm of CO$_2$ has been studied with Cassini-VIMS data in the literature, and was found to be weak on Dione's surface, concentrated in the dark units of its trailing hemisphere \citep{Cruikshank2010}. We did not model the CO$_2$ in this work, since its characteristic bands around 2700 and 4260 nm are very shallow \citep{Clark2012,Brown2025} and, due to intrinsic noise in VIMS observations, these can be clearly isolated only after extensive averaging, while remaining elusive in the spatially-resolved spectral map.

However, \citep{Brown2025} recently exploited high-resolution JWST data and found CO$_2$ to be trapped in the dark material on the trailing hemispheres of Dione and Rhea. They hypothesise that the CO$_2$ could be carried in with E-ring particles, generated by radiolysis of embedded organic materials at the surface of Saturn's mid-sized moons, or released from the surface or sub-surface of each satellite, therefore being a native component of the moons. \cite{Brown2025} could not conclude on the matter, and they remind us that the composition of dark material on Saturn's inner moons remains unidentified. In the light of this work, the hypothesis that the CO$_2$ on Dione might be generated by radiolysis of embedded organic materials is consistent with our results, but we cannot firmly reject the other hypotheses.


\section{Conclusions}

In this work, we produced new photometrically corrected spectral maps \citep{Filacchione2022} of Saturn's mid-sized icy moon Dione at full VIMS resolution for the first time. We developed new filtering steps, allowing to improve the quality of the maps by filtering out spurious spectra. We then applied Hapke's radiative transfer model to perform spectral unmixing on the spectral maps of Dione, to derive estimates of the composition and physical properties of its surface \citep{Hapke2002,Ciarniello2011}. Following previous works \citep{Poulet2002,Poulet2003,Ciarniello2011}, we considered carbon-based contaminants, Triton tholins and hydrogenated amorphous carbon, mixed with water ice in intra-particle mixtures. Varying the grain size and abundance of the different populations, we obtained compositional maps of Dione's surface. The spectral fits obtained with the modelling algorithm are of good quality, indicating that carbon-based contaminants provide a plausible explanation for the reddening and darkening of the surfaces of Saturn's icy moons, in agreement with previous studies \citep{Moroz2004,Cruikshank2005,Ciarniello2011}.

On the obtained compositional maps, we observe a strong correlation between tholins and amorphous carbon in the trailing hemisphere of Dione. This hemisphere is preferentially bombarded by cold plasma particles and electrons of energies $\sim$10-100~keV \citep{Wahlund2005,Wahlund2009,Carbary2009,Schenk2011,Hendrix2018}, which could be efficient at processing tholins \citep{Khare1984,Thompson1994,Brucato2010,Imanaka2012,SciammaOBrien2023} and could be responsible for their carbonization \citep{Andronico1987,Strazzulla1998,Moroz2004} or for the formation of dark and red lag deposits on the ice through the removal of volatile species \citep{Stephan2010,Poch2016,Quirico2023}. Therefore, the processing of tholins alone could account for the reddening and darkening of Saturn’s mid-sized icy moons. However, the neutral absorber considered here as amorphous carbon could also be a proxy of exogenic dark material infalling on the moon's surface.

Finally, the leading hemisphere of Dione appears coated in tholin-rich water ice, and only the region around the young Creusa crater, which exposes ice from the sub-surface of the moon, appears covered in clean water ice. Hence, our results appear in agreement with the hypothesis of \cite{Hendrix2018_exogenic}, according to which organic species in E-ring grains get processed during their travel to the mid-sized moons via weathering by charged particles bombardment, leading to the deposition of tholin-rich icy grains at the surface of the moons. To further test this hypothesis, the procedure developed in this work will be applied to Saturn's moon Rhea (Ciarniello et al. in prep.). In future works, the effect of irradiated salts should be further studied and accounted for in the modelling, since they could participate in the reddening of the surface of Saturn's icy moons. The methodology developed in this work will be later applied to the moons Mimas, Enceladus and Tethys, to verify the hypothesis formulated in this work and to establish a global scenario for the surface contamination of Saturn's mid-sized icy moons.

\section*{Acknowledgements}

This work is supported by the INAF data analysis grant “Mid-sized Saturnian icy Satellites Investigation by Spectral modeling” (MISSIS) and by the project "Preliminary study of payloads for missions to Saturn's moon Enceladus"  ASI--INAF agreement n. 2024-19-HH.0. This research has used NASA's Astrophysics Data System (NASA-ADS). MG would like to thank Elsa Hénault and Lucas McClure for the interesting conversations around this work. 

\appendix

\numberwithin{figure}{section} 
\renewcommand{\thefigure}{\Alph{section}\arabic{figure}}   
\renewcommand{\theHfigure}{\Alph{section}\arabic{figure}}  

\numberwithin{table}{section} 
\renewcommand{\thetable}{\Alph{section}\arabic{table}}   
\renewcommand{\theHtable}{\Alph{section}\arabic{table}}  

\section{Spectral indicators maps}
\label{app:spectral_indic}

Using the photometrically corrected spectra of Dione, we calculated the same spectral indicators as the ones described in \cite{Filacchione2022}, namely the slope of the spectrum in the near-UV and visible wavelength range, and the depths of the spectral bands at 1500 and 2000 nm. After normalising the spectra at 550 nm, we calculated the spectral slope between 350.54 and 549.54 nm (NUV slope), and the one between 549.54 and 944.45 nm (VIS slope), using a linear fit. To be able to compare our spectral indicators maps with those of \cite{Filacchione2022}, we calculated the angular coefficient of the line best fitting the spectrum in the NUV and VIS range, respectively.

To calculate the depths of the water ice absorption bands centred at 1500 and 2000 nm, we first determined the continuum using a convex hull (\textit{python}'s \textit{ConvexHull}) over the wavelength ranges 1376.95–-1820.04 nm and 1886.79–-2249.52 nm, respectively. For each band, we then identified the minimum reflectance value $\mathrm{R_b}$ within the corresponding wavelength range. We interpolated the continuum at the wavelength corresponding to this minimum, to determine the continuum reflectance $\mathrm{R_c}$. The band depth was then calculated as $\mathrm{1-\frac{R_c}{R_b}}$, as described in \cite{Filacchione2018_dione,Filacchione2022}. These spectral indicators are all diagnostic of the grain size of water ice particles, and of the presence and abundance of contaminants responsible for a reddening and darkening of the surface \citep{Clark2008,Stephan2010,Filacchione2012,Filacchione2018_dione,Scipioni2013}.

\begin{figure*}[!htbp]
	\centering
	\begin{subfigure}{0.9\textwidth}
		\centering
		\begin{adjustbox}{clip,trim=0cm 0cm 0.3cm 0cm,max width=\linewidth}
			\includegraphics[scale=0.42]{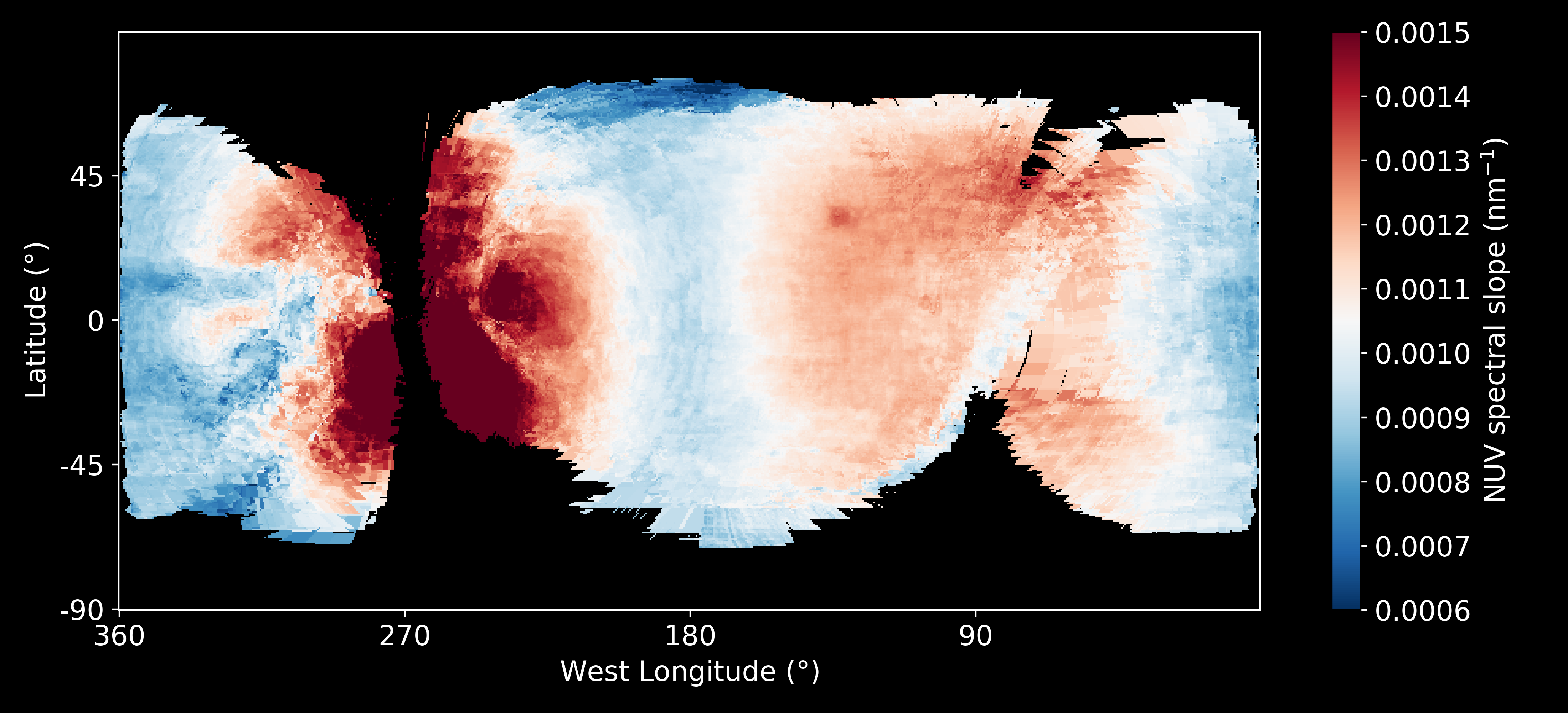}
		\end{adjustbox}
	\end{subfigure}%
    \vspace{-2pt}  
	\begin{subfigure}{0.9\textwidth}
		\centering
		\begin{adjustbox}{clip,trim=0cm 0cm 0.3cm 0cm,max width=\linewidth}
			\includegraphics[scale=0.42]{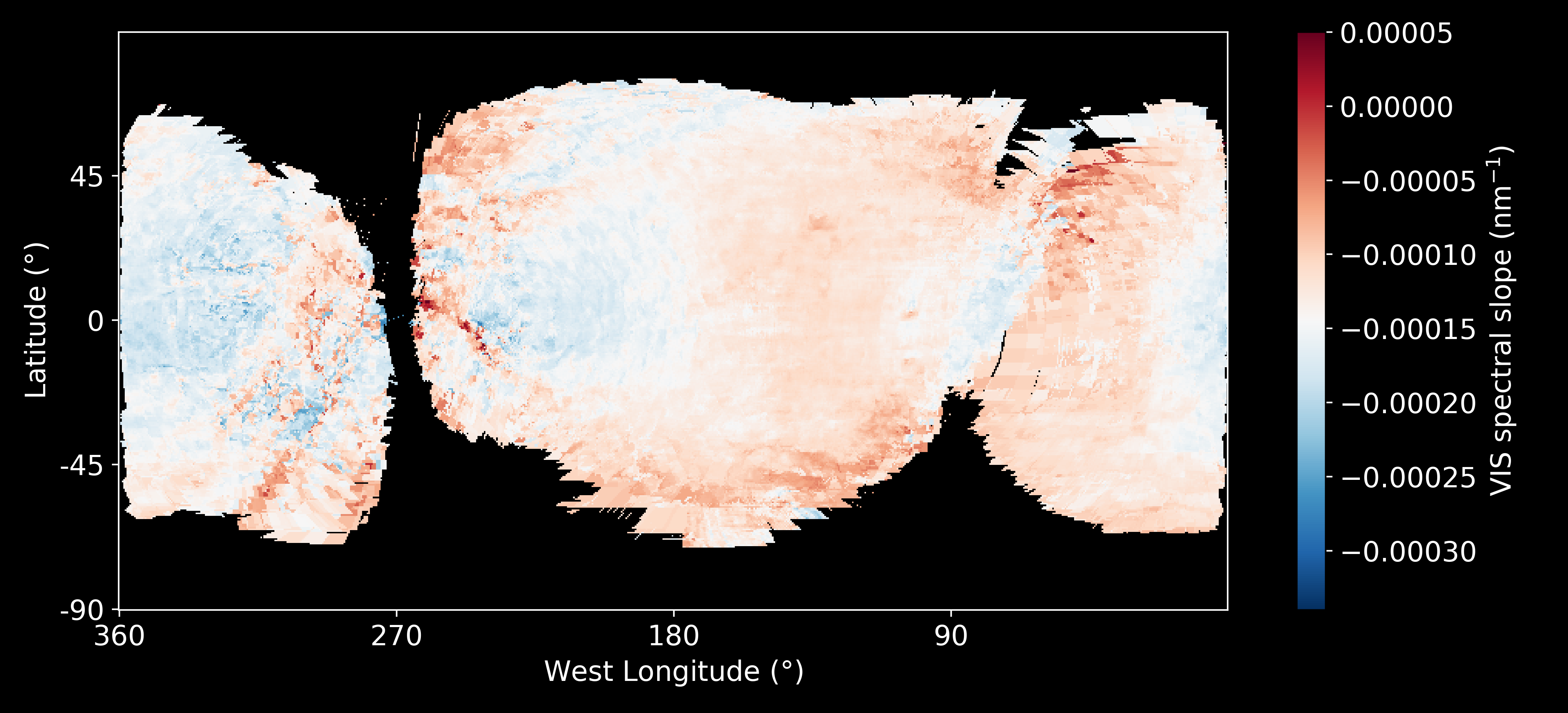}
		\end{adjustbox}
	\end{subfigure}%
	\vspace{-2pt}  
	\begin{subfigure}{0.9\textwidth}
		\centering
		\begin{adjustbox}{clip,trim=0cm 0cm 0.3cm 0cm,max width=\linewidth}
			\includegraphics[scale=0.42]{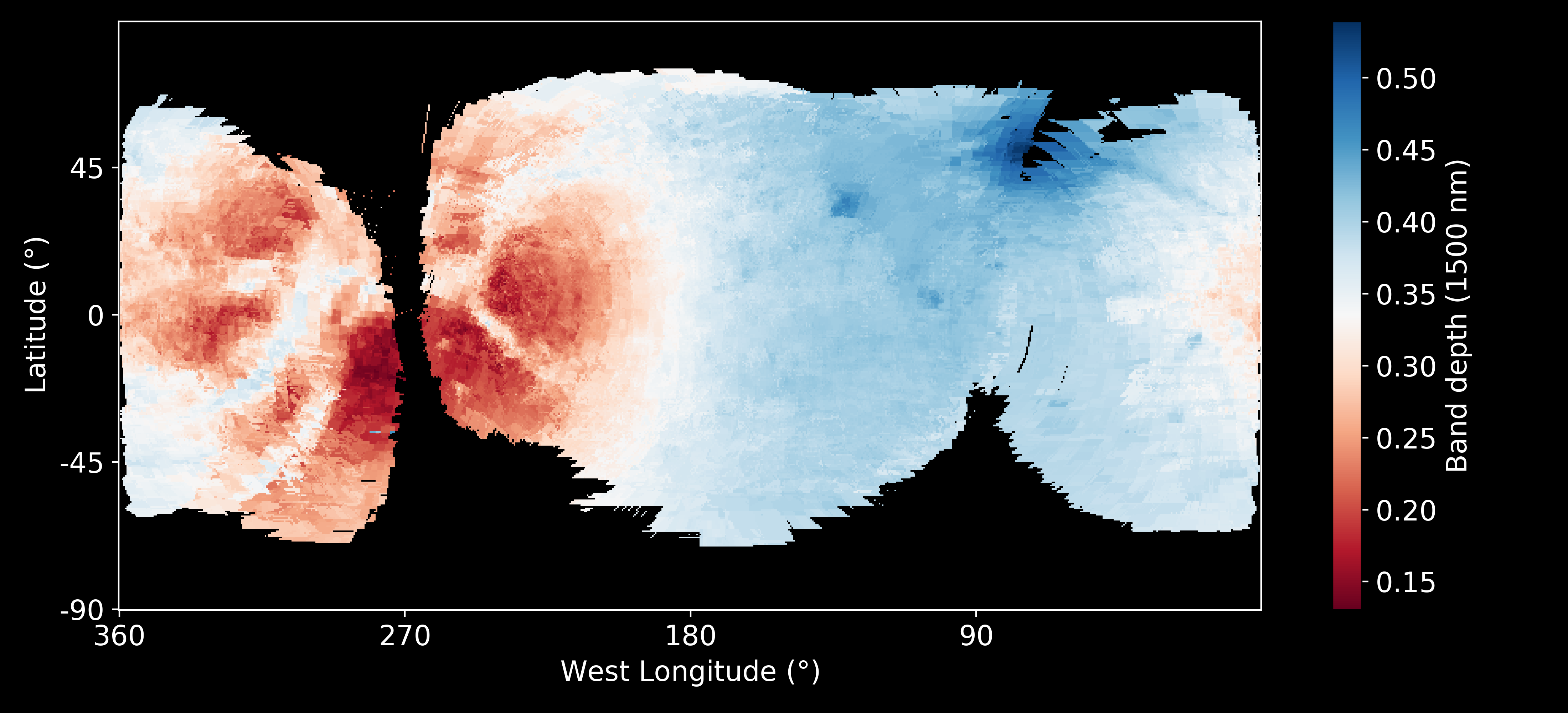}
		\end{adjustbox}
	\end{subfigure}%
    \vspace{-2pt}  
	\begin{subfigure}{0.9\textwidth}
		\centering
		\begin{adjustbox}{clip,trim=0cm 0cm 0.3cm 0cm,max width=\linewidth}
			\includegraphics[scale=0.42]{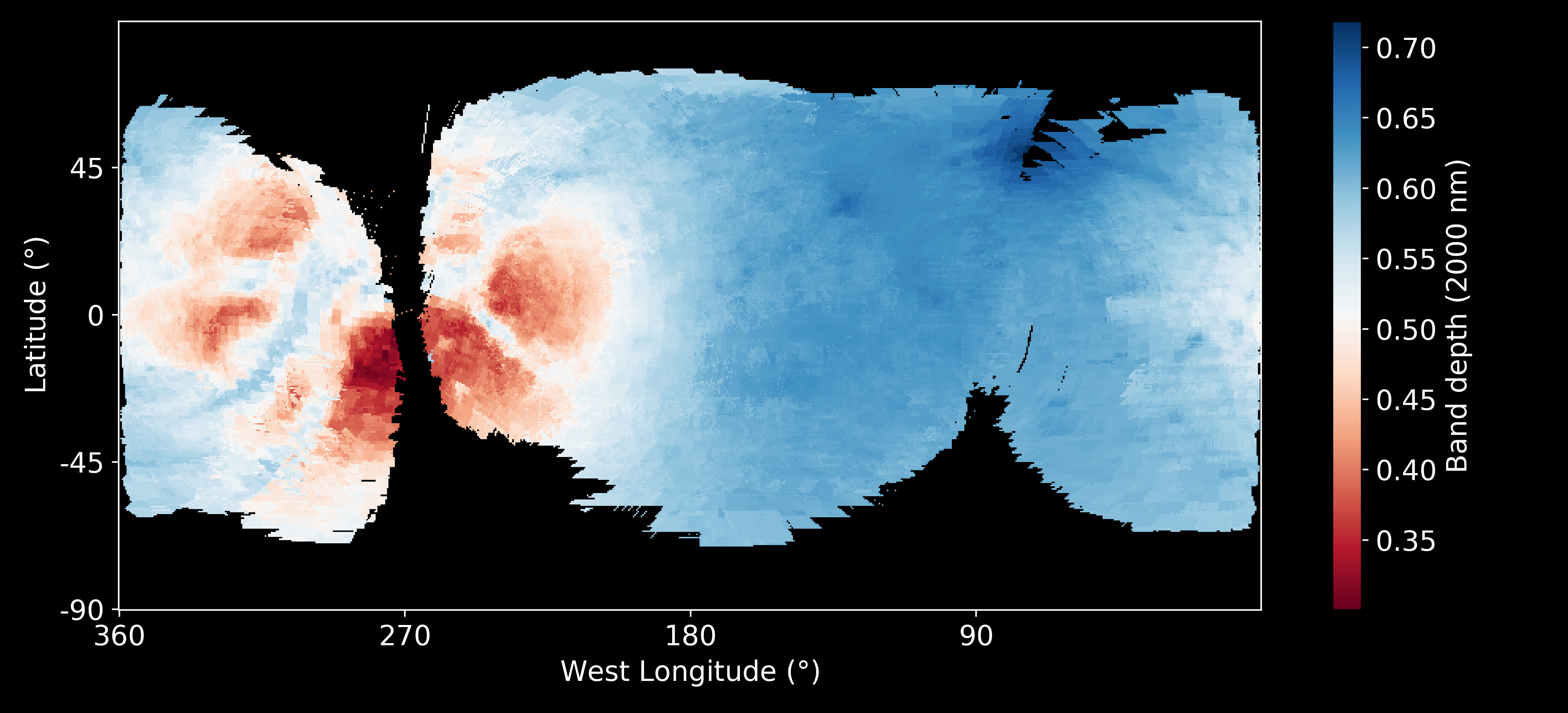}
		\end{adjustbox}
	\end{subfigure}
	\caption{Dione photometrically-corrected spectral indicators maps. From top to bottom: NUV spectral slope (350-550 nm); VIS spectral slope (550-950 nm); 1500 nm water ice band depth; 2000 nm water ice band depth.}
	\label{fig:spec_indic_maps}
\end{figure*}

The obtained spectral indicators maps are displayed in Fig.\ref{fig:spec_indic_maps}. We used the same colour palette as the one used in Fig.13 of \cite{Filacchione2022}, to allow for a direct comparison between the figures. First, we can see that the maps we obtained are consistent with the global colour patterns map of \cite{Schenk2011}, and with the maps derived by \cite{Filacchione2022}. Our spectral slopes maps (top two panels of Fig.\ref{fig:spec_indic_maps}) show few visible photometric seams or residual artefacts. One possible photometric correction seam is visible as a feature primarily characterised by blue NUV and VIS slopes at 90$^{\circ}$W, extending from 20$^{\circ}$S to 20$^{\circ}$N in latitude. Another blue region that is apparent in the NUV slope map in the northern hemisphere (centred at 180$^{\circ}$W) may also correspond to a photometric seam. However, the large photometric seam present in the maps of \cite{Filacchione2022} at 50$^{\circ}$W, 30$^{\circ}$N has disappeared, due to the filtering procedure developed in this work.

The colour scale of the NUV slope map (top panel of Fig.\ref{fig:spec_indic_maps}) has been chosen to better highlight slope differences across the surface of the moon, even though it leads to a saturation of the apex of the trailing hemisphere. Indeed, the trailing hemisphere's apex shows the highest values of the NUV slope (reaching up to $\mathrm{2.3\times10^{-3}}$ $\mathrm{nm^{-1}}$), accompanied by low values of the water ice band depths at 1500 and 2000 nm (going as low as 0.13 and 0.3 for the band at 1500 and 2000 nm, respectively). Along with the low albedo of these terrains, these trends are consistent with the presence of chromophores, agents embedded in water ice responsible for the icy surface's reddening at this location \cite{Clark2008,Clark2012}. The VIS slope shows mostly values below $\mathrm{-0.15\times10^{-3}}$ $\mathrm{nm^{-1}}$ in this hemisphere. This bluing of the VIS slope, along with the low albedo of the terrain, could indicate the presence of a neutral darkening agent mixed with water ice.

Conversely, the apex of the moon's leading hemisphere is characterised by a high value of the NUV slope, ranging from $\mathrm{1.1\times10^{-3}}$ to $\mathrm{1.5\times10^{-3}}$ $\mathrm{nm^{-1}}$, but which is not correlated with any detectable albedo variation. The high NUV slope is accompanied by higher values of the VIS slope (median value of $\mathrm{-0.12\times10^{-3}}$ $\mathrm{nm^{-1}}$ in the leading hemisphere, against $\mathrm{-0.145\times10^{-3}}$ $\mathrm{nm^{-1}}$ in the trailing) and deeper band depths than those observed on the trailing hemisphere (median value of the band depth at 1500 and 2000 nm respectively of 0.39 and 0.62 for the leading, against 0.29 and 0.52 for the trailing). Along with the high albedo of this hemisphere, these trends are consistent with the surface being coated by clean water ice grains.

\clearpage

On these maps, geological features are clearly distinguishable. The network of chasmata nicknamed the `wispy terrains' on the moon's trailing hemispheres show a bluer NUV slope, a redder VIS slope, and deeper band depths than the surrounding dark albedo terrains. As explained in the introduction, these steep faults originated from tectonic activity, and their bright albedo along with the associated spectral parameters are consistent with the exposure of fresh water ice \cite[e.g][]{Newman2009,White2017,DalleOre2021}. Similarly, Creusa crater (76$^{\circ}$W, 49$^{\circ}$N) and its ejecta, Sagaris crater (104$^{\circ}$W, 5$^{\circ}$N), and Herbesus crater (156$^{\circ}$W, 35$^{\circ}$N) show larger NUV and VIS slopes than their surroundings, and the deepest water ice band depths (going up to a maximum of 0.54 and 0.72 for the band at 1500 and 2000 nm, respectively, at the location of Creusa crater). This is consistent with these features being composed of coarser and cleaner water ice grains than the surrounding terrains, resulting from the excavation of material at the moment of the impact \citep{Stephan2010,Scipioni2013,HirataMiyamoto2016}.

\section{Tholins}
\label{app:tholins}

\begin{figure*}[!b]
	\centering 
	\begin{adjustbox}{clip,trim=0.cm 0.cm 0.5cm 0.3cm,max width=\linewidth}
		\includegraphics[scale=0.7]{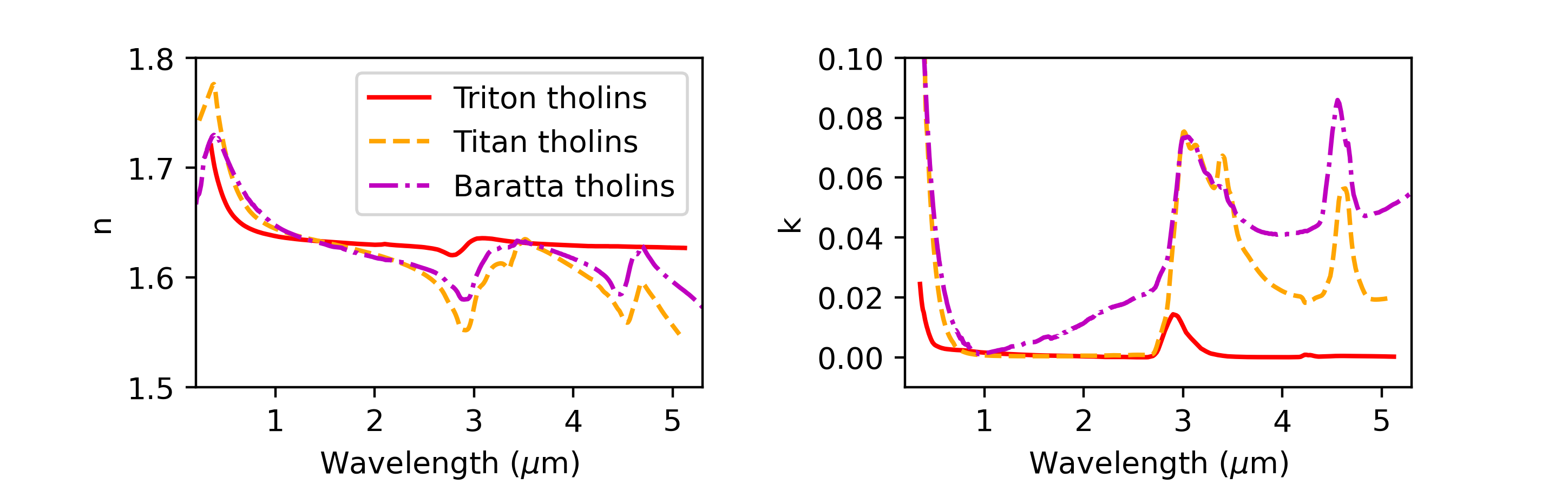}
	\end{adjustbox}
	\caption{Real (n) and imaginary (k) part of the refractive index of Triton tholins used in the spectral unmixing algorithm.}
	\label{fig:n_k_Tritontholins}
\end{figure*}

\begin{figure*}[!b]
	\centering
	\begin{subfigure}{0.48\textwidth}
		\centering
		\begin{adjustbox}{clip,trim=0.cm 0.cm 0.cm 0.cm,max width=\linewidth}
			\includegraphics{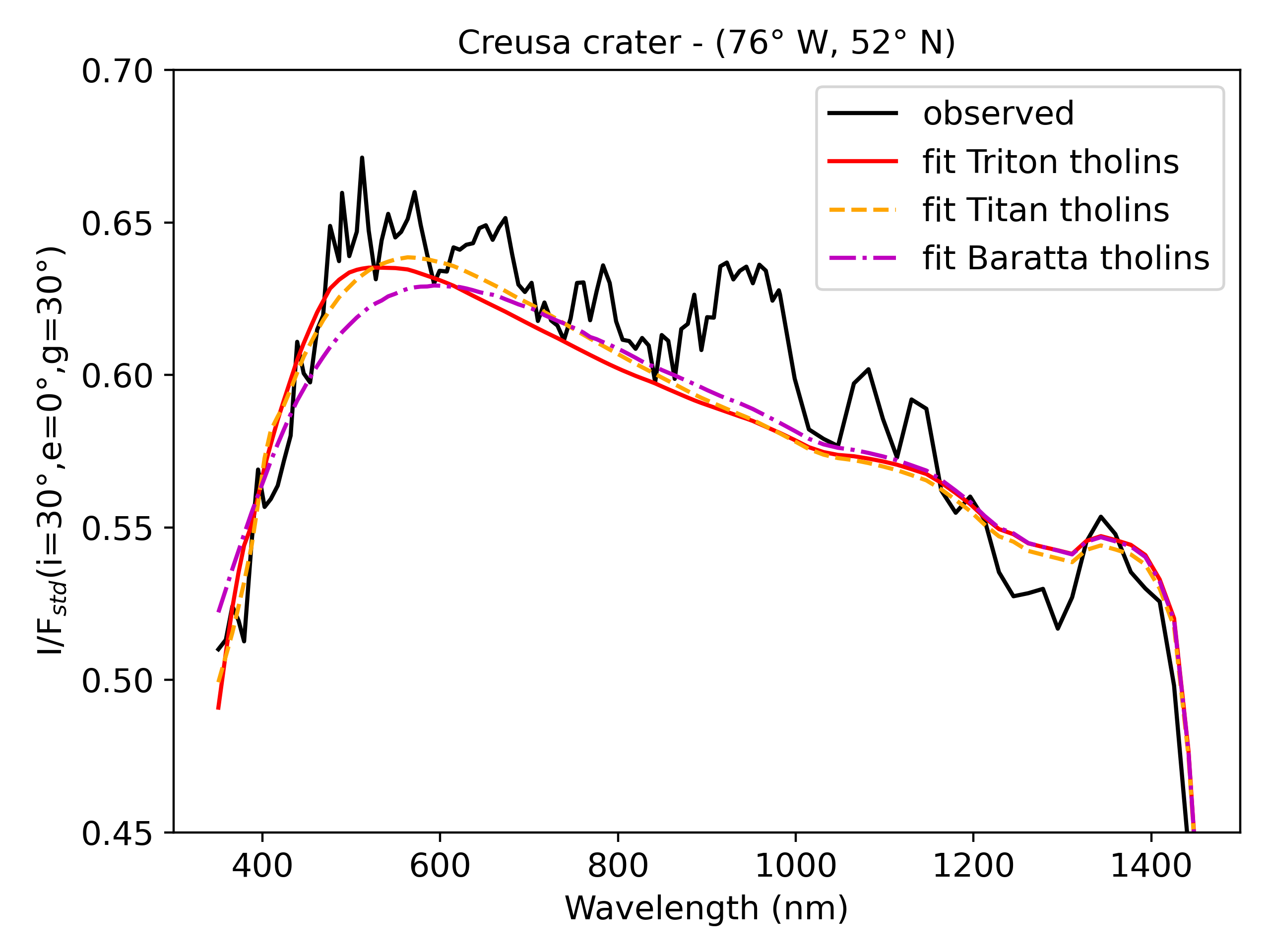}
		\end{adjustbox}
	\end{subfigure}
	\hfill
	\begin{subfigure}{0.48\textwidth}
		\centering
		\begin{adjustbox}{clip,trim=0.cm 0.cm 0.cm 0.cm,max width=\linewidth}
			\includegraphics{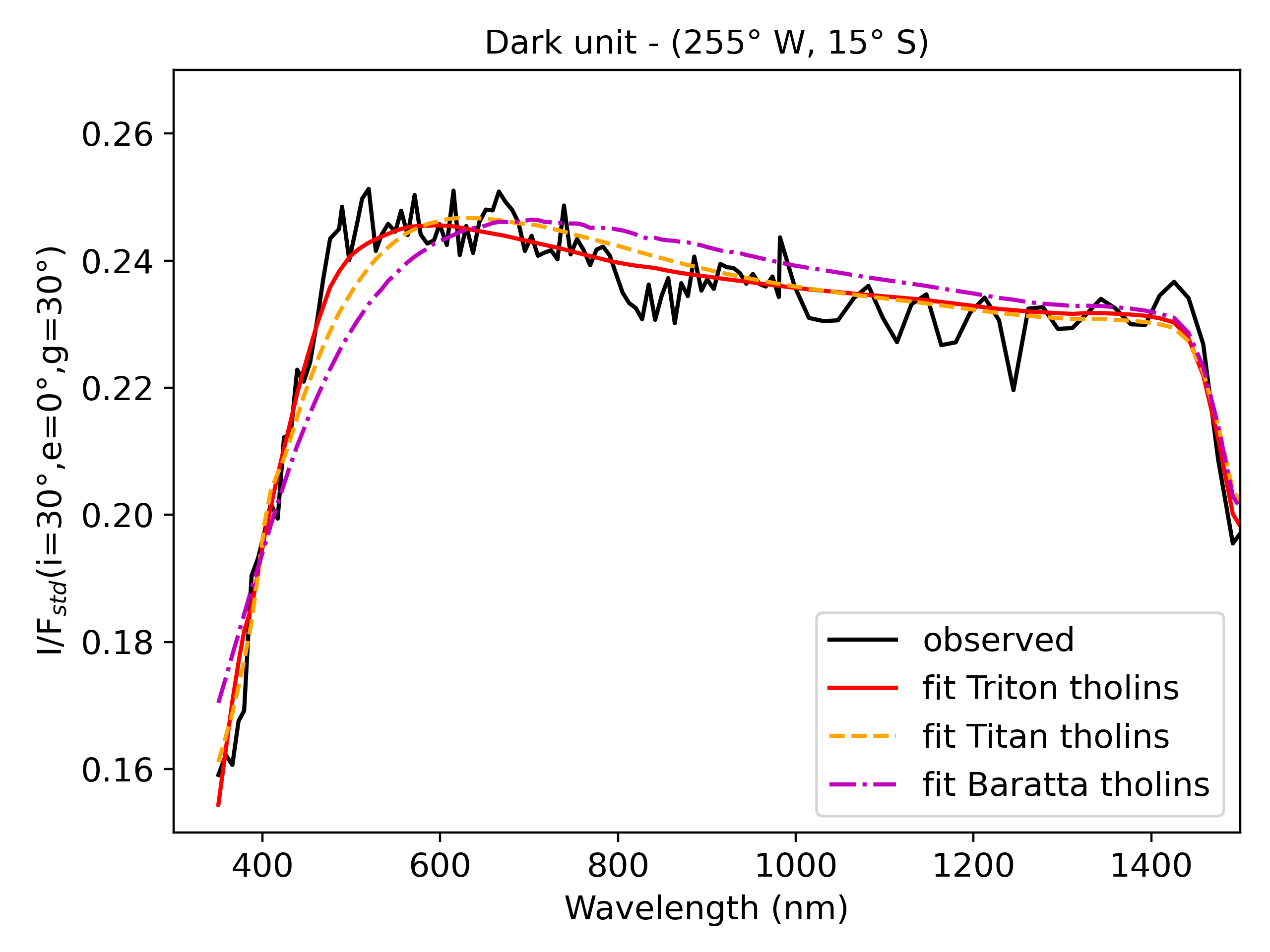}
		\end{adjustbox}
	\end{subfigure}
	\caption{Comparison of the fitted spectra obtained considering Triton tholins (red), Titan tholins (orange) and Baratta tholins (magenta) of the Creusa crater area (76$^{\circ}$W, 52$^{\circ}$N, left panel) and a dark unit (255$^{\circ}$W, 15$^{\circ}$S, right panel) of Dione in the UV-VIS wavelength range.}
	\label{fig:tholins}
\end{figure*}

As mentioned in Sect.\ref{sec:radiative_transfer_modelling}, Triton tholins were found to give better fits than other tholins in the modelling of Rhea's surface in the literature \citep{Cruikshank2005,Ciarniello2011}. To verify this on Dione, we compared the results of the modelling considering Titan tholins, and tholins generated by irradiating icy and organics mixtures by solar electromagnetic radiation on board of the International Space Station (ISS). We used the optical constants of Titan tholins determined by \cite{McDonald1994} and \cite{Khare1984}, those determined by \cite{Baratta2015} for the tholins generated by irradiating ice. The real (n) and imaginary (k) part of the refractive index for all tholins tested here are shown in Fig.\ref{fig:n_k_Tritontholins}.

The fits obtained with the Hapke IMSA modelling for the Creusa crater region (76$^{\circ}$W, 52$^{\circ}$N), that is the brightest region at the moon's surface, and a dark unit at the surface of Dione (255$^{\circ}$W, 15$^{\circ}$S) are displayed in Fig.\ref{fig:tholins}. We can see that the UV downturn observed on Dione's spectra is consistently better fitted by considering Triton tholins, in agreement with the findings of \cite{Cruikshank2005,Ciarniello2011}. Titan tholins provide a better fit than Baratta tholins, which do not fit the UV downturn correctly, but the peak around 500~nm is slightly shifted to larger wavelengths with Titan tholins compared to the peak in the observed spectra. The fit obtained for the rest of the spectrum does not show significant variations depending on the type of tholins considered, therefore we favour Triton tholins as the best proxy of the contaminant responsible for the reddening of Dione's surface.

In this work, we used Triton tholins produced in gas phase \citep{McDonald1994,Cruikshank2005} as an analogue for the organic residues that may form on the icy surface of Dione. As noted by \cite{Moroz2004}, these residues may not be compositionally equivalent to tholins produced under laboratory conditions. Triton tholins are therefore considered reasonable analogues rather than exact representations of the residues formed on the surface of Dione, in the absence of measured optical constants for the latter. To help improve our understanding of the reddening of planetary surfaces, we would benefit from a more comprehensive library of tholin optical constants.

\section{Additional compositional maps}
\label{app:maps}

\begin{figure*}[!htbp]
	\centering
	\begin{subfigure}{0.9\textwidth}
		\centering
		\begin{adjustbox}{clip,trim=0cm 0cm 0.3cm 0cm,max width=\linewidth}
			\includegraphics[scale=0.42]{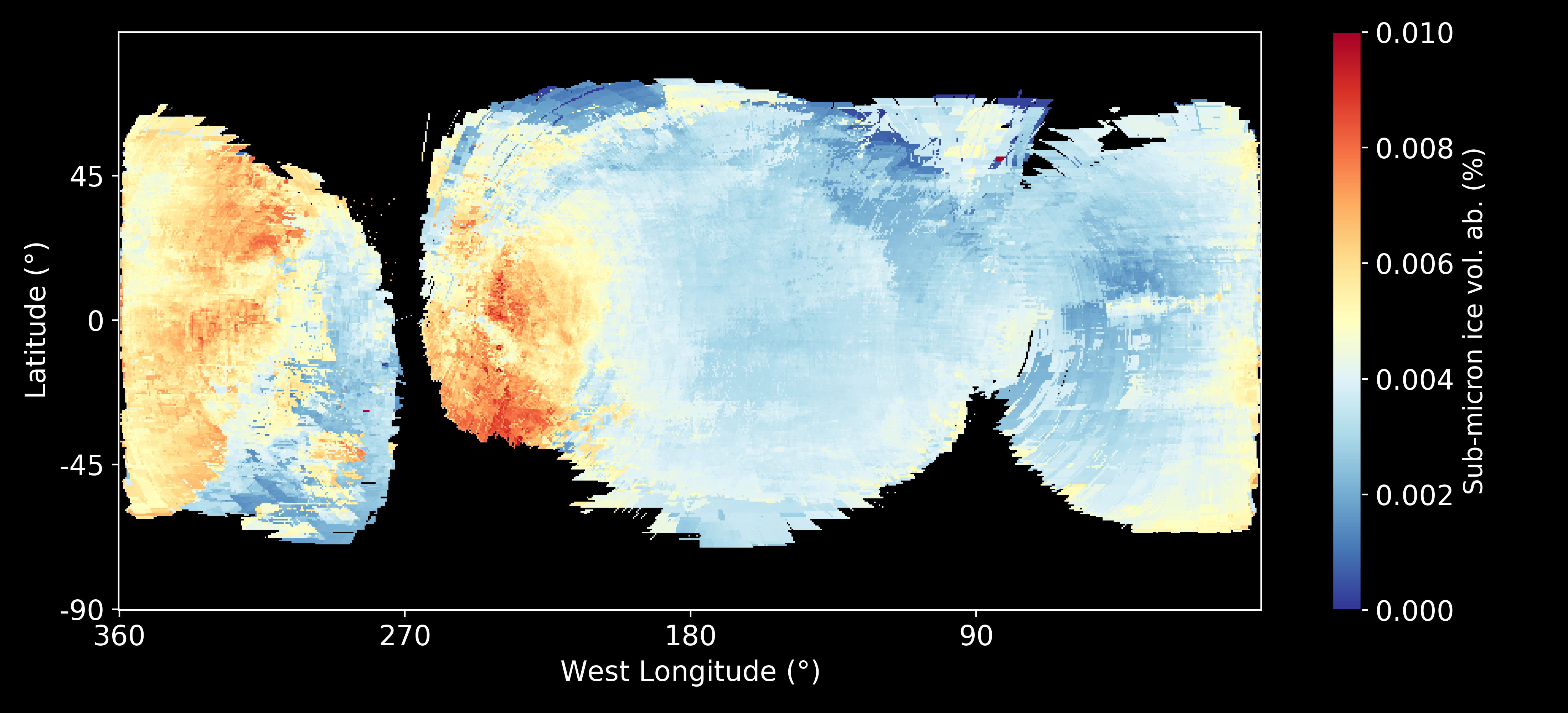}
		\end{adjustbox}
	\end{subfigure}%
    \vspace{-2pt}  
	\begin{subfigure}{0.9\textwidth}
		\centering
		\begin{adjustbox}{clip,trim=0cm 0cm 0.3cm 0cm,max width=\linewidth}
			\includegraphics[scale=0.42]{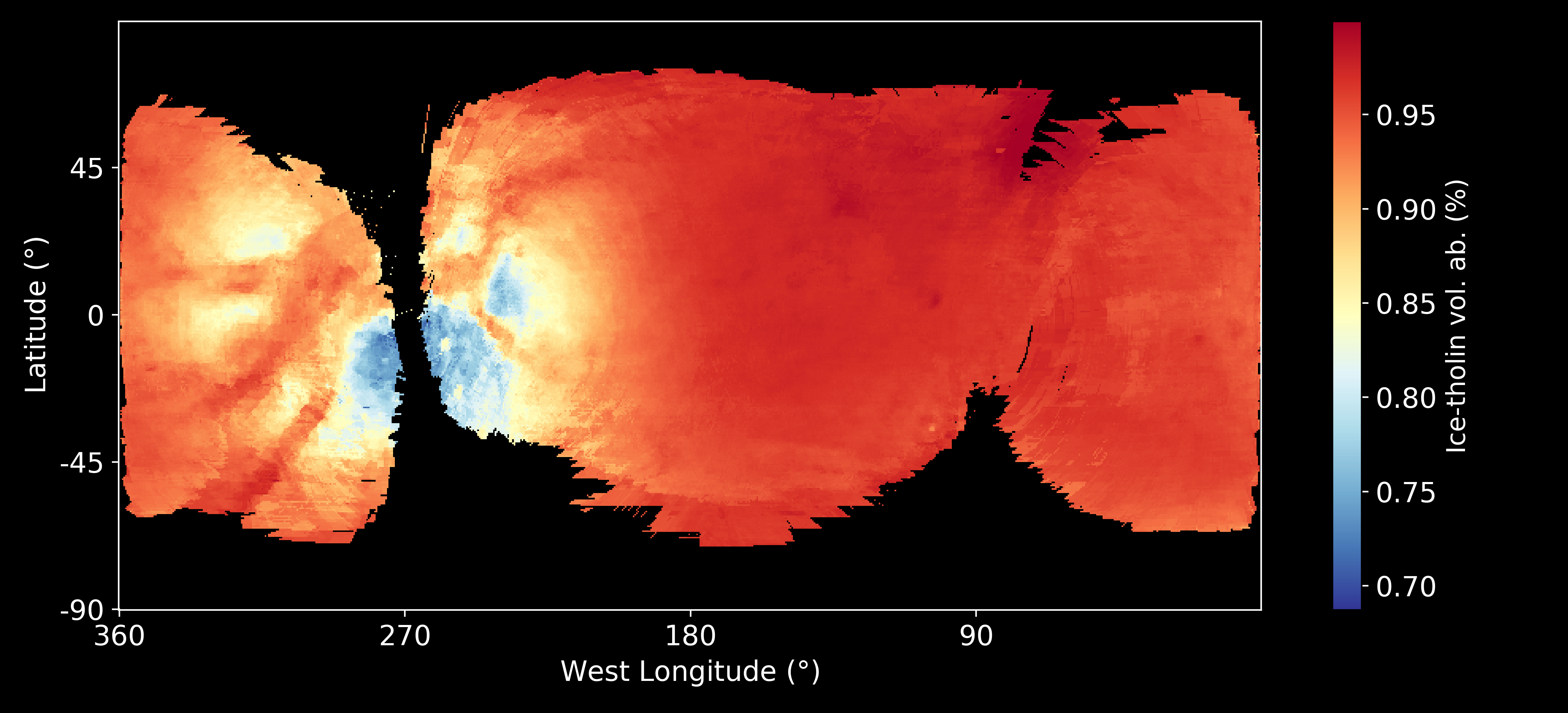}
		\end{adjustbox}
	\end{subfigure}%
	\vspace{-2pt}  
	\begin{subfigure}{0.9\textwidth}
		\centering
		\begin{adjustbox}{clip,trim=0cm 0cm 0.3cm 0cm,max width=\linewidth}
			\includegraphics[scale=0.42]{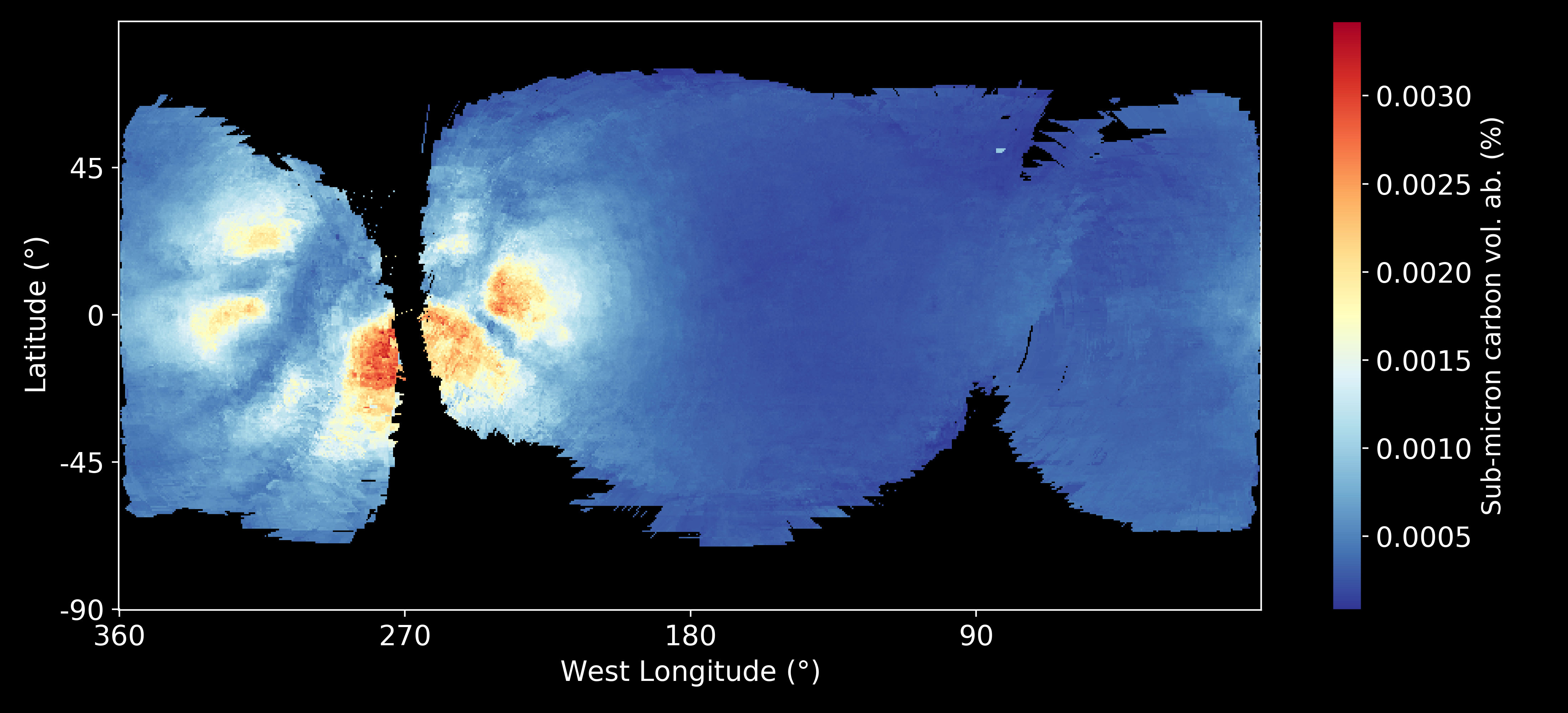}
		\end{adjustbox}
	\end{subfigure}%
    \vspace{-2pt}  
	\begin{subfigure}{0.9\textwidth}
		\centering
		\begin{adjustbox}{clip,trim=0cm 0cm 0.3cm 0cm,max width=\linewidth}
			\includegraphics[scale=0.42]{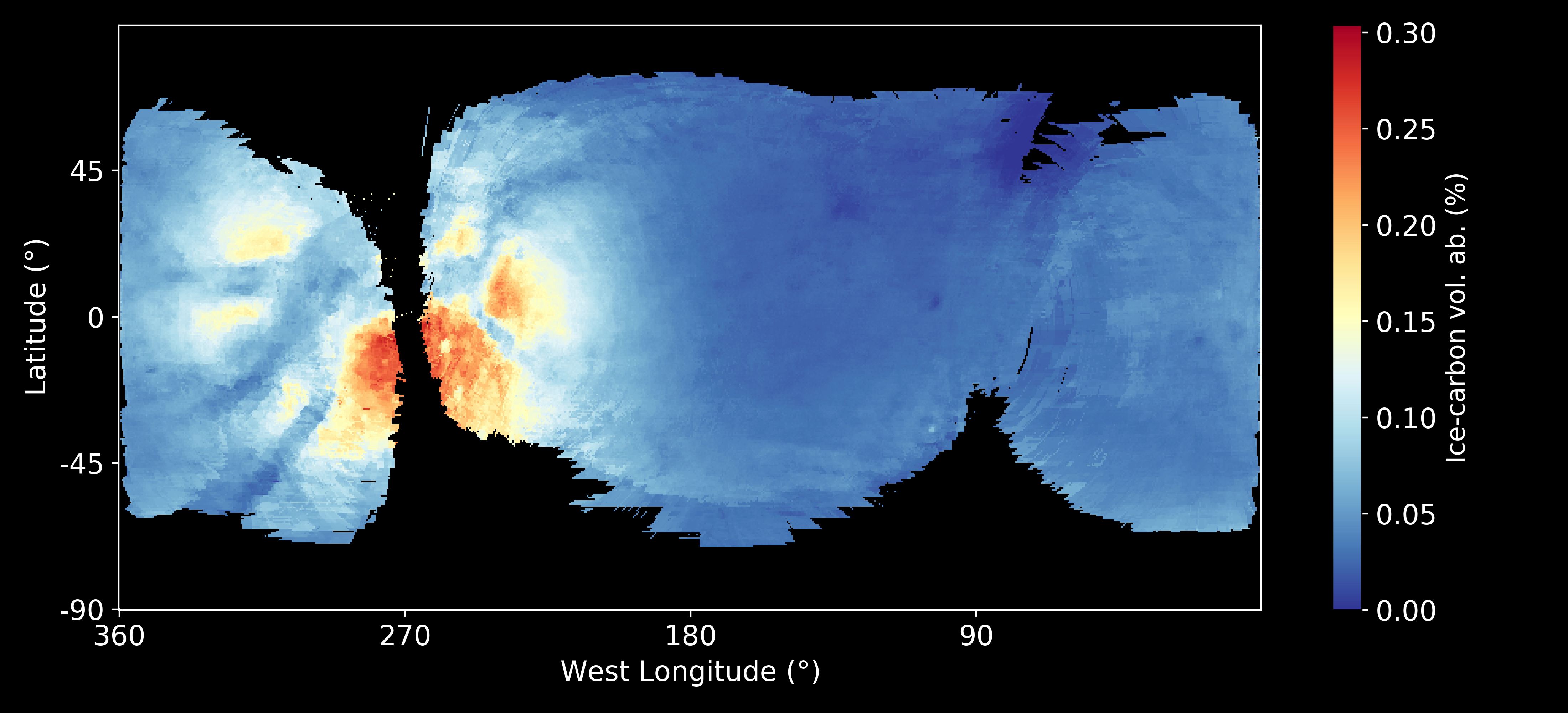}
		\end{adjustbox}
	\end{subfigure}
	\caption{Compositional maps of Dione obtained from the modelling. From top to bottom: total volumetric abundance of sub-micron water ice; of ice-tholins grains; of sub-micron amorphous carbon; and of ice-carbon. All maps share the same colour palette.}
	\label{fig:add_compo_maps}
\end{figure*}

On Fig.\ref{fig:add_compo_maps} are displayed the volumetric abundance of sub-micron ice, of ice-tholin grains, of sub-micron carbon grains, and of ice-carbon grains. On the two bottom panels of Fig.\ref{fig:add_compo_maps}, we see a correlation between sub-micron carbon and ice-carbon grains on the trailing hemisphere of Dione. Such correlation is expected, since both populations act as neutral absorbers in the modelling. Comparing the map of the volumetric abundance of sub-micron ice with the one of ice-tholin grains (top two panels of Fig.\ref{fig:add_compo_maps}), we can see that the largest abundance of sub-micron ice is located in the trailing hemisphere of Dione, where the abundance of ice-tholin grains is lower. Although there is some level of degeneracy between sub-micron and ice-tholin grains, because both small ice grains and a higher level of contaminants is able to decrease the contrast of spectral bands \citep{ClarkLucey1984}, finding smaller grains in the dark units of Dione could be explained by the preferential bombardment of this hemisphere by charged particles. Such bombardment leads to modifications of the structure and chemical composition of icy moon's surfaces, and is able among other effects to erode particles, reducing their size \citep[see e.g][]{Verbiscer2006}.

\clearpage

\section{Photometric parameters}
\label{app:phot_param}

\begin{ThreePartTable}
\footnotesize

\tablecaption{Dione photometric parameters.}
\label{tab:phot_param_dione}

\tablehead{
\hline
Wavelength (nm) & $a_0$ & $a_1$ (deg$^{-1}$) & $a_2$ (deg$^{-2}$) \\
\hline
}
\tabletail{
\hline
}
\begin{supertabular}{l c c c}
			\hline 
			\textbf{VIS} \\
			\hline
350.54  &  0.599247  &  -0.00502871  &  4.9204e-06 \\
358.95  &  0.588747  &  -0.00473498  &  2.8216e-06 \\
366.29  &  0.59575  &  -0.00479901  &  3.3229e-06 \\
373.22  &  0.590607  &  -0.00459793  &  1.9206e-06 \\
379.49  &  0.575802  &  -0.00440217  &  1.3522e-06 \\
387.9  &  0.612564  &  -0.00443703  &  -5.53e-07 \\
395.18  &  0.625705  &  -0.00444206  &  -1.1214e-06 \\
402.52  &  0.619522  &  -0.0044986  &  -8.6e-08 \\
409.55  &  0.61995  &  -0.0044331  &  -5.045e-07 \\
417.31  &  0.612717  &  -0.00429638  &  -8.236e-07 \\
424.36  &  0.616182  &  -0.00413673  &  -2.8806e-06 \\
431.84  &  0.627051  &  -0.00403059  &  -4.7431e-06 \\
439.19  &  0.644627  &  -0.00417961  &  -4.0081e-06 \\
446.52  &  0.639335  &  -0.00408106  &  -4.2891e-06 \\
453.72  &  0.647665  &  -0.0040631  &  -5.0981e-06 \\
461.63  &  0.654234  &  -0.0040831  &  -5.3815e-06 \\
468.41  &  0.664857  &  -0.0041237  &  -5.1713e-06 \\
476.22  &  0.679068  &  -0.00407884  &  -6.5893e-06 \\
486.29  &  0.666763  &  -0.00405744  &  -5.7272e-06 \\
489.67  &  0.679569  &  -0.00411606  &  -6.02e-06 \\
497.77  &  0.661962  &  -0.00400743  &  -5.7628e-06 \\
506.28  &  0.668981  &  -0.00400317  &  -6.1963e-06 \\
512.22  &  0.680692  &  -0.00402832  &  -6.5756e-06 \\
519.63  &  0.671723  &  -0.0039552  &  -6.6597e-06 \\
527.66  &  0.652581  &  -0.00383939  &  -6.1798e-06 \\
534.16  &  0.656936  &  -0.00381098  &  -6.9472e-06 \\
541.56  &  0.665445  &  -0.00384638  &  -6.9126e-06 \\
549.54  &  0.658717  &  -0.00374372  &  -7.5585e-06 \\
556.14  &  0.660122  &  -0.00371323  &  -7.8661e-06 \\
563.53  &  0.655197  &  -0.00362827  &  -8.3308e-06 \\
571.31  &  0.661891  &  -0.00365088  &  -8.5086e-06 \\
578.1  &  0.651992  &  -0.00352055  &  -9.0644e-06 \\
585.48  &  0.646346  &  -0.00351295  &  -8.6969e-06 \\
593.12  &  0.644962  &  -0.00343354  &  -9.3102e-06 \\
599.38  &  0.644792  &  -0.00338217  &  -9.7564e-06 \\
607.57  &  0.637702  &  -0.00340785  &  -9.161e-06 \\
615.05  &  0.645552  &  -0.00337684  &  -9.6684e-06 \\
622.07  &  0.637936  &  -0.00334111  &  -9.5665e-06 \\
629.4  &  0.64394  &  -0.00336907  &  -9.5616e-06 \\
637.04  &  0.634272  &  -0.00327441  &  -9.8665e-06 \\
644.08  &  0.639709  &  -0.00328903  &  -9.8563e-06 \\
651.42  &  0.642877  &  -0.00327088  &  -1.02819e-05 \\
659.1  &  0.641776  &  -0.00322004  &  -1.04904e-05 \\
666.09  &  0.647538  &  -0.00329021  &  -1.01942e-05 \\
673.42  &  0.645211  &  -0.003245  &  -1.03754e-05 \\
681.02  &  0.636019  &  -0.00321709  &  -1.006e-05 \\
688.03  &  0.626334  &  -0.00317093  &  -9.9018e-06 \\
695.35  &  0.622749  &  -0.00314218  &  -9.8839e-06 \\
702.88  &  0.626881  &  -0.00311285  &  -1.04488e-05 \\
710.0  &  0.622416  &  -0.00307722  &  -1.05057e-05 \\
717.33  &  0.620765  &  -0.00303772  &  -1.07203e-05 \\
724.84  &  0.620217  &  -0.00306129  &  -1.04619e-05 \\
731.98  &  0.615864  &  -0.00301729  &  -1.06302e-05 \\
739.3  &  0.618385  &  -0.0029834  &  -1.098e-05 \\
746.76  &  0.617685  &  -0.00298677  &  -1.08491e-05 \\
753.96  &  0.616194  &  -0.00293611  &  -1.11236e-05 \\
761.28  &  0.617555  &  -0.00290668  &  -1.14168e-05 \\
768.74  &  0.613377  &  -0.00287671  &  -1.15348e-05 \\
775.95  &  0.617193  &  -0.00291598  &  -1.12189e-05 \\
783.28  &  0.620588  &  -0.00289746  &  -1.17143e-05 \\
790.72  &  0.616044  &  -0.00288354  &  -1.15077e-05 \\
797.93  &  0.609242  &  -0.00287039  &  -1.13709e-05 \\
805.22  &  0.605121  &  -0.00292843  &  -1.04005e-05 \\
812.62  &  0.602825  &  -0.00286121  &  -1.08727e-05 \\
819.89  &  0.596561  &  -0.00282215  &  -1.08853e-05 \\
827.21  &  0.597257  &  -0.0027971  &  -1.11045e-05 \\
834.63  &  0.603196  &  -0.00284638  &  -1.09518e-05 \\
841.9  &  0.596709  &  -0.00279236  &  -1.11278e-05 \\
849.22  &  0.601109  &  -0.00281982  &  -1.09719e-05 \\
856.63  &  0.604285  &  -0.00276339  &  -1.17468e-05 \\
863.91  &  0.598068  &  -0.00276948  &  -1.1292e-05 \\
871.22  &  0.605022  &  -0.00275736  &  -1.18968e-05 \\
878.63  &  0.606745  &  -0.00279584  &  -1.15398e-05 \\
885.89  &  0.61207  &  -0.00279468  &  -1.18873e-05 \\
893.86  &  0.603152  &  -0.00274786  &  -1.17609e-05 \\
900.32  &  0.60986  &  -0.00279507  &  -1.16686e-05 \\
907.87  &  0.609153  &  -0.0027758  &  -1.17412e-05 \\
915.18  &  0.619139  &  -0.00279864  &  -1.22127e-05 \\
922.54  &  0.619068  &  -0.00279944  &  -1.2134e-05 \\
929.83  &  0.616772  &  -0.00277628  &  -1.22684e-05 \\
937.13  &  0.618336  &  -0.00279469  &  -1.21618e-05 \\
944.45  &  0.619757  &  -0.00281319  &  -1.21103e-05 \\
951.77  &  0.616653  &  -0.00282463  &  -1.1761e-05 \\
959.07  &  0.617956  &  -0.00280699  &  -1.20135e-05 \\
966.38  &  0.61711  &  -0.00281663  &  -1.17804e-05 \\
973.82  &  0.609784  &  -0.00271927  &  -1.23799e-05 \\
981.0  &  0.609702  &  -0.00275346  &  -1.19473e-05 \\
988.83  &  0.615271  &  -0.00272465  &  -1.25954e-05 \\
995.88  &  0.605794  &  -0.00270856  &  -1.22848e-05 \\
1002.95  &  0.596129  &  -0.00260174  &  -1.2971e-05 \\
1010.05  &  0.591349  &  -0.00259443  &  -1.25741e-05 \\
1016.95  &  0.589203  &  -0.00251826  &  -1.36773e-05 \\
1024.71  &  0.59224  &  -0.0024249  &  -1.43825e-05 \\
1031.95  &  0.593618  &  -0.00244714  &  -1.46508e-05 \\
1038.65  &  0.590314  &  -0.00246957  &  -1.44617e-05 \\
1045.98  &  0.603213  &  -0.00228692  &  -1.78263e-05 \\
\hline
\textbf{IR} \\
\hline
884.21  &  0.578485  &  -0.00227226  &  -1.3389e-05 \\
900.75  &  0.585534  &  -0.00222887  &  -1.41052e-05 \\
916.92  &  0.572405  &  -0.0025156  &  -1.10084e-05 \\
933.08  &  0.574745  &  -0.00224171  &  -1.33822e-05 \\
949.8  &  0.572144  &  -0.00253909  &  -1.08187e-05 \\
965.68  &  0.557337  &  -0.00242803  &  -1.09547e-05 \\
982.26  &  0.571402  &  -0.00221335  &  -1.34329e-05 \\
998.82  &  0.562062  &  -0.00246483  &  -1.0855e-05 \\
1014.79  &  0.553166  &  -0.00255658  &  -9.592e-06 \\
1031.32  &  0.551192  &  -0.00255453  &  -9.5269e-06 \\
1047.55  &  0.551658  &  -0.00262053  &  -8.9572e-06 \\
1065.41  &  0.553311  &  -0.00234726  &  -1.12816e-05 \\
1081.83  &  0.5562  &  -0.00234026  &  -1.14561e-05 \\
1098.06  &  0.551507  &  -0.00256483  &  -9.3301e-06 \\
1113.96  &  0.544684  &  -0.00259234  &  -8.7244e-06 \\
1130.24  &  0.549651  &  -0.00231284  &  -1.1245e-05 \\
1146.95  &  0.554294  &  -0.00242307  &  -1.05465e-05 \\
1163.7  &  0.542672  &  -0.00259094  &  -8.5376e-06 \\
1179.96  &  0.541502  &  -0.00255673  &  -8.7205e-06 \\
1196.22  &  0.547421  &  -0.0024325  &  -1.00372e-05 \\
1212.46  &  0.549707  &  -0.00249343  &  -9.5764e-06 \\
1228.59  &  0.5467  &  -0.00263232  &  -8.2865e-06 \\
1244.92  &  0.543418  &  -0.0026298  &  -8.1861e-06 \\
1261.66  &  0.547875  &  -0.00263817  &  -8.2355e-06 \\
1278.13  &  0.546764  &  -0.00256906  &  -8.7004e-06 \\
1294.82  &  0.545131  &  -0.00274325  &  -7.2142e-06 \\
1310.91  &  0.542988  &  -0.00259154  &  -8.3028e-06 \\
1326.95  &  0.546535  &  -0.00242502  &  -9.8183e-06 \\
1343.24  &  0.552294  &  -0.00240838  &  -1.02325e-05 \\
1359.52  &  0.55265  &  -0.0024993  &  -9.5101e-06 \\
1376.95  &  0.547391  &  -0.00261014  &  -8.3067e-06 \\
1393.26  &  0.548095  &  -0.00264692  &  -8.0401e-06 \\
1409.4  &  0.555423  &  -0.00267174  &  -8.1681e-06 \\
1425.57  &  0.553741  &  -0.00279606  &  -6.9927e-06 \\
1441.84  &  0.540683  &  -0.00316601  &  -3.158e-06 \\
1458.41  &  0.510321  &  -0.00354032  &  1.6968e-06 \\
1475.14  &  0.449996  &  -0.00358031  &  5.3483e-06 \\
1491.69  &  0.4016  &  -0.00321095  &  4.9882e-06 \\
1507.94  &  0.397923  &  -0.00302747  &  3.7261e-06 \\
1524.21  &  0.403123  &  -0.00308082  &  3.9034e-06 \\
1540.35  &  0.407045  &  -0.00315561  &  4.314e-06 \\
1556.74  &  0.409348  &  -0.00314206  &  4.081e-06 \\
1573.61  &  0.430836  &  -0.00300252  &  1.8176e-06 \\
1590.18  &  0.472097  &  -0.00305582  &  5.81e-08 \\
1602.28  &  0.4872  &  -0.00337148  &  1.8024e-06 \\
1625.23  &  0.050857  &  -0.00040957  &  6.448e-07 \\
1641.6  &  0.047717  &  -0.00033272  &  1.495e-07 \\
1655.67  &  0.507926  &  -0.00296707  &  -2.6564e-06 \\
1672.38  &  0.480046  &  -0.00259564  &  -4.1951e-06 \\
1689.01  &  0.512988  &  -0.00254683  &  -6.3469e-06 \\
1705.36  &  0.528796  &  -0.00230783  &  -9.1052e-06 \\
1721.75  &  0.543318  &  -0.00242655  &  -8.9492e-06 \\
1738.02  &  0.547304  &  -0.00239512  &  -9.4266e-06 \\
1754.36  &  0.543106  &  -0.00258979  &  -7.6762e-06 \\
1771.05  &  0.541482  &  -0.00251637  &  -8.155e-06 \\
1787.71  &  0.545254  &  -0.00246384  &  -8.7763e-06 \\
1804.01  &  0.550495  &  -0.00244224  &  -9.2004e-06 \\
1820.04  &  0.55355  &  -0.00251698  &  -8.7314e-06 \\
1836.16  &  0.539872  &  -0.00257326  &  -7.5185e-06 \\
1852.88  &  0.544921  &  -0.00280209  &  -5.8417e-06 \\
1869.33  &  0.53175  &  -0.00266892  &  -6.0952e-06 \\
1886.79  &  0.51488  &  -0.00299482  &  -2.3629e-06 \\
1902.61  &  0.466942  &  -0.00320231  &  1.9892e-06 \\
1919.16  &  0.405835  &  -0.00318517  &  5.1141e-06 \\
1935.45  &  0.350491  &  -0.00296053  &  6.2324e-06 \\
1951.91  &  0.320128  &  -0.00272374  &  6.021e-06 \\
1968.71  &  0.301509  &  -0.00257804  &  5.959e-06 \\
1985.31  &  0.288567  &  -0.00242263  &  5.466e-06 \\
2001.67  &  0.277803  &  -0.00233939  &  5.3893e-06 \\
2017.81  &  0.264968  &  -0.00226088  &  5.3611e-06 \\
2034.24  &  0.260261  &  -0.00224479  &  5.4407e-06 \\
2050.91  &  0.257  &  -0.00217889  &  5.0454e-06 \\
2067.57  &  0.27234  &  -0.00220372  &  4.5483e-06 \\
2084.0  &  0.300293  &  -0.0021857  &  2.9379e-06 \\
2100.34  &  0.3382  &  -0.00219258  &  1.0171e-06 \\
2116.67  &  0.383027  &  -0.00223811  &  -9.555e-07 \\
2133.37  &  0.41272  &  -0.00230637  &  -2.1113e-06 \\
2150.18  &  0.440622  &  -0.00240436  &  -2.9268e-06 \\
2166.52  &  0.465156  &  -0.00219071  &  -5.9493e-06 \\
2182.88  &  0.485321  &  -0.00209482  &  -7.8479e-06 \\
2199.2  &  0.505206  &  -0.00192715  &  -1.02725e-05 \\
2215.91  &  0.517241  &  -0.00190863  &  -1.10488e-05 \\
2232.82  &  0.513667  &  -0.00194833  &  -1.05529e-05 \\
2249.52  &  0.508428  &  -0.00217832  &  -8.3466e-06 \\
2266.22  &  0.494397  &  -0.00239665  &  -5.7299e-06 \\
2282.38  &  0.471227  &  -0.00251288  &  -3.4724e-06 \\
2299.21  &  0.457515  &  -0.00256125  &  -2.2207e-06 \\
2316.12  &  0.432009  &  -0.00251685  &  -1.1278e-06 \\
2333.25  &  0.416336  &  -0.00245366  &  -6.667e-07 \\
2350.43  &  0.399276  &  -0.00237858  &  -2.768e-07 \\
2367.65  &  0.387074  &  -0.00232054  &  -9.18e-08 \\
2384.72  &  0.377026  &  -0.00224218  &  -1.269e-07 \\
2401.56  &  0.361869  &  -0.00223642  &  5.803e-07 \\
2418.2  &  0.349129  &  -0.00216781  &  6.496e-07 \\
2434.71  &  0.343747  &  -0.00216743  &  1.0248e-06 \\
2450.97  &  0.340451  &  -0.00213593  &  1.0688e-06 \\
2467.23  &  0.335794  &  -0.0021379  &  1.3679e-06 \\
2483.6  &  0.331747  &  -0.00204165  &  9.247e-07 \\
2500.02  &  0.328734  &  -0.0020328  &  1.0637e-06 \\
2516.59  &  0.324238  &  -0.00199506  &  1.1069e-06 \\
2532.92  &  0.319023  &  -0.00196639  &  1.1993e-06 \\
2549.16  &  0.315129  &  -0.00185801  &  6.195e-07 \\
2564.37  &  0.312732  &  -0.00179479  &  3.142e-07 \\
2581.76  &  0.307965  &  -0.00176524  &  3.458e-07 \\
2598.07  &  0.302091  &  -0.00170443  &  3.103e-07 \\
2615.08  &  0.281256  &  -0.00166958  &  1.0475e-06 \\
2630.0  &  0.266211  &  -0.00157026  &  1.1172e-06 \\
2646.5  &  0.245353  &  -0.0015566  &  2.0746e-06 \\
2661.46  &  0.215798  &  -0.00149337  &  3.1015e-06 \\
2680.85  &  0.180532  &  -0.00139067  &  3.9715e-06 \\
2696.2  &  0.139526  &  -0.00117628  &  4.1278e-06 \\
2712.05  &  0.106029  &  -0.00092965  &  3.6658e-06 \\
2732.7  &  0.073711  &  -0.00070128  &  3.1592e-06 \\
2747.7  &  0.048785  &  -0.00048388  &  2.3611e-06 \\
2763.05  &  0.032454  &  -0.00032926  &  1.657e-06 \\
2781.18  &  0.021724  &  -0.00021149  &  1.0221e-06 \\
2798.89  &  0.01514  &  -0.00013247  &  5.598e-07 \\
2816.06  &  0.011564  &  -8.474e-05  &  2.627e-07 \\
2832.47  &  0.01025  &  -6.77e-05  &  1.508e-07 \\
2849.54  &  0.00943  &  -5.898e-05  &  8.65e-08 \\
2866.09  &  0.009265  &  -5.493e-05  &  5.5e-08 \\
2882.42  &  0.009649  &  -5.94e-05  &  6.48e-08 \\
2898.78  &  0.010012  &  -7.15e-05  &  1.599e-07 \\
2915.4  &  0.010268  &  -7.778e-05  &  1.911e-07 \\
2931.43  &  0.010822  &  -9.107e-05  &  2.678e-07 \\
2947.26  &  0.010877  &  -9.291e-05  &  2.571e-07 \\
2963.27  &  0.008795  &  -8.091e-05  &  2.475e-07 \\
2977.2  &  0.008718  &  -8.26e-05  &  2.679e-07 \\
3000.72  &  0.008367  &  -8.994e-05  &  3.742e-07 \\
3013.82  &  0.007671  &  -9.718e-05  &  4.651e-07 \\
3029.7  &  0.008554  &  -0.00011592  &  5.866e-07 \\
3048.06  &  0.009547  &  -0.00013126  &  6.49e-07 \\
3064.46  &  0.011471  &  -0.00016187  &  7.877e-07 \\
3080.36  &  0.013817  &  -0.00019742  &  9.247e-07 \\
3096.89  &  0.015647  &  -0.00022299  &  1.023e-06 \\
3112.13  &  0.014947  &  -0.00021496  &  9.985e-07 \\
3129.62  &  0.013527  &  -0.00018864  &  8.719e-07 \\
3146.67  &  0.013102  &  -0.00017991  &  8.276e-07 \\
3163.04  &  0.013263  &  -0.0001798  &  8.214e-07 \\
3179.74  &  0.013845  &  -0.00018557  &  8.372e-07 \\
3197.08  &  0.015485  &  -0.00021048  &  9.608e-07 \\
3213.64  &  0.017811  &  -0.00023987  &  1.0821e-06 \\
3231.5  &  0.022594  &  -0.00030371  &  1.3841e-06 \\
3248.06  &  0.028454  &  -0.00035443  &  1.5013e-06 \\
3265.61  &  0.036903  &  -0.00046171  &  1.939e-06 \\
3282.98  &  0.045277  &  -0.00055905  &  2.2949e-06 \\
3299.46  &  0.053756  &  -0.00065583  &  2.6385e-06 \\
3316.19  &  0.062185  &  -0.00074752  &  2.9557e-06 \\
3333.38  &  0.070334  &  -0.00082145  &  3.0948e-06 \\
3349.81  &  0.077626  &  -0.00088189  &  3.1835e-06 \\
3365.64  &  0.083848  &  -0.0009308  &  3.2353e-06 \\
3381.83  &  0.090779  &  -0.00098454  &  3.2532e-06 \\
3398.72  &  0.098845  &  -0.00106488  &  3.4604e-06 \\
3415.46  &  0.10543  &  -0.00111703  &  3.5016e-06 \\
3431.78  &  0.114957  &  -0.00119658  &  3.5996e-06 \\
3448.74  &  0.123688  &  -0.00127144  &  3.7053e-06 \\
3464.75  &  0.131274  &  -0.00134114  &  3.8615e-06 \\
3481.37  &  0.137781  &  -0.00140198  &  3.968e-06 \\
3497.95  &  0.142401  &  -0.00143718  &  3.9636e-06 \\
3512.84  &  0.144729  &  -0.0014638  &  4.0791e-06 \\
3530.15  &  0.145763  &  -0.00146885  &  4.0556e-06 \\
3546.64  &  0.147348  &  -0.00147668  &  4.0234e-06 \\
3562.74  &  0.14917  &  -0.00149809  &  4.155e-06 \\
3580.34  &  0.15014  &  -0.00150173  &  4.1224e-06 \\
3596.1  &  0.149945  &  -0.00149644  &  4.1418e-06 \\
3613.87  &  0.148785  &  -0.00150268  &  4.2839e-06 \\
3630.85  &  0.146444  &  -0.0014747  &  4.1918e-06 \\
3648.53  &  0.144707  &  -0.00147655  &  4.3485e-06 \\
3665.22  &  0.141622  &  -0.00144016  &  4.2442e-06 \\
3682.83  &  0.138173  &  -0.00141858  &  4.307e-06 \\
3699.53  &  0.136593  &  -0.00139605  &  4.2502e-06 \\
3717.43  &  0.133583  &  -0.00138391  &  4.3887e-06 \\
3734.39  &  0.128005  &  -0.00133859  &  4.3332e-06 \\
3751.03  &  0.122161  &  -0.00127433  &  4.1534e-06 \\
3767.63  &  0.116107  &  -0.00122922  &  4.1282e-06 \\
3784.44  &  0.110525  &  -0.00118779  &  4.1408e-06 \\
3800.83  &  0.107634  &  -0.00116174  &  4.1079e-06 \\
3817.42  &  0.102404  &  -0.0011082  &  3.9566e-06 \\
3834.72  &  0.099589  &  -0.00109905  &  4.0912e-06 \\
3851.41  &  0.093491  &  -0.00108468  &  4.2546e-06 \\
3861.84  &  0.089782  &  -0.0010881  &  4.4649e-06 \\
3881.67  &  0.088861  &  -0.00096299  &  3.5934e-06 \\
3898.59  &  0.084536  &  -0.00095302  &  3.7924e-06 \\
3914.78  &  0.080161  &  -0.00089482  &  3.4882e-06 \\
3930.69  &  0.076135  &  -0.00085969  &  3.4198e-06 \\
3947.62  &  0.07468  &  -0.00084468  &  3.3883e-06 \\
3963.75  &  0.071044  &  -0.00079575  &  3.1648e-06 \\
3980.15  &  0.068098  &  -0.00076687  &  3.0944e-06 \\
3996.72  &  0.065626  &  -0.00073815  &  2.9896e-06 \\
4012.8  &  0.063652  &  -0.00071203  &  2.8888e-06 \\
4029.44  &  0.061432  &  -0.00069939  &  2.8897e-06 \\
4047.3  &  0.058386  &  -0.00066149  &  2.7444e-06 \\
4062.95  &  0.057339  &  -0.00064509  &  2.6709e-06 \\
4080.86  &  0.055403  &  -0.00063636  &  2.7087e-06 \\
4097.43  &  0.053729  &  -0.00061266  &  2.6006e-06 \\
4114.5  &  0.051768  &  -0.00060247  &  2.6356e-06 \\
4131.83  &  0.049196  &  -0.00056734  &  2.4626e-06 \\
4148.83  &  0.048971  &  -0.00055767  &  2.3829e-06 \\
4166.44  &  0.047594  &  -0.00055187  &  2.4344e-06 \\
4182.99  &  0.04627  &  -0.00054015  &  2.3905e-06 \\
4198.39  &  0.044532  &  -0.00052323  &  2.3452e-06 \\
4211.2  &  0.042395  &  -0.00049584  &  2.2206e-06 \\
4224.02  &  0.040412  &  -0.0004878  &  2.245e-06 \\
4242.2  &  0.037705  &  -0.00045156  &  2.0944e-06 \\
4260.28  &  0.036343  &  -0.0004382  &  2.0453e-06 \\
4278.4  &  0.036  &  -0.0004285  &  1.998e-06 \\
4296.5  &  0.034448  &  -0.0004211  &  2.0013e-06 \\
4314.7  &  0.033225  &  -0.00039495  &  1.8433e-06 \\
4332.8  &  0.032579  &  -0.00039059  &  1.8375e-06 \\
4350.94  &  0.030442  &  -0.00035356  &  1.6072e-06 \\
4366.46  &  0.030154  &  -0.00035798  &  1.6687e-06 \\
4382.95  &  0.029552  &  -0.00035107  &  1.6286e-06 \\
4397.93  &  0.02858  &  -0.00034256  &  1.6414e-06 \\
4415.37  &  0.02803  &  -0.00032781  &  1.5301e-06 \\
4431.72  &  0.028524  &  -0.00033493  &  1.5847e-06 \\
4447.72  &  0.02861  &  -0.00034051  &  1.604e-06 \\
4465.73  &  0.028176  &  -0.00033463  &  1.5874e-06 \\
4482.4  &  0.028864  &  -0.00033731  &  1.5602e-06 \\
4499.51  &  0.029683  &  -0.00035482  &  1.6669e-06 \\
4515.91  &  0.029654  &  -0.00034979  &  1.6195e-06 \\
4533.79  &  0.030387  &  -0.0003204  &  1.2183e-06 \\
4551.87  &  0.031412  &  -0.00037566  &  1.7683e-06 \\
4567.97  &  0.03235  &  -0.00038033  &  1.7709e-06 \\
4585.56  &  0.032949  &  -0.00038691  &  1.8137e-06 \\
4602.9  &  0.035547  &  -0.00042721  &  1.9909e-06 \\
4620.1  &  0.036268  &  -0.00042524  &  1.9233e-06 \\
4636.15  &  0.037588  &  -0.00044037  &  1.9915e-06 \\
4654.16  &  0.038833  &  -0.00043402  &  1.8819e-06 \\
4670.34  &  0.041372  &  -0.00048014  &  2.1633e-06 \\
4687.21  &  0.042189  &  -0.00047587  &  2.0835e-06 \\
4702.9  &  0.044466  &  -0.000497  &  2.1553e-06 \\
4719.56  &  0.045232  &  -0.00049294  &  2.0694e-06 \\
4737.06  &  0.046242  &  -0.00050791  &  2.1237e-06 \\
4753.51  &  0.047944  &  -0.00053044  &  2.2493e-06 \\
4770.31  &  0.04929  &  -0.00052074  &  2.0292e-06 \\
4786.73  &  0.049853  &  -0.00055874  &  2.4029e-06 \\
4803.49  &  0.05061  &  -0.00055767  &  2.3403e-06 \\
4819.52  &  0.051195  &  -0.00055574  &  2.2691e-06 \\
4835.77  &  0.051771  &  -0.00056792  &  2.3893e-06 \\
4852.92  &  0.053784  &  -0.00059227  &  2.4817e-06 \\
4869.4  &  0.05422  &  -0.00059735  &  2.4712e-06 \\
4885.53  &  0.055231  &  -0.00060568  &  2.5255e-06 \\
4902.65  &  0.056629  &  -0.00062411  &  2.5913e-06 \\
4919.83  &  0.057048  &  -0.00062337  &  2.5964e-06 \\
4936.85  &  0.05759  &  -0.00063049  &  2.6013e-06 \\
4953.89  &  0.05876  &  -0.00065208  &  2.7385e-06 \\
4971.78  &  0.059534  &  -0.00067789  &  2.9091e-06 \\
4988.96  &  0.057363  &  -0.00061961  &  2.5084e-06 \\
5005.76  &  0.058174  &  -0.00068023  &  2.9785e-06 \\
5022.4  &  0.057574  &  -0.00064886  &  2.7362e-06 \\
5040.78  &  0.056562  &  -0.00065753  &  2.8545e-06 \\
5057.34  &  0.054306  &  -0.00060966  &  2.5398e-06 \\
5074.02  &  0.054137  &  -0.00062693  &  2.7281e-06 \\
5091.06  &  0.051907  &  -0.00060673  &  2.6401e-06 \\
5106.8  &  0.050891  &  -0.00059437  &  2.5462e-06 \\
5122.5  &  0.049574  &  -0.00058995  &  2.5383e-06 \\
\hline
\end{supertabular}
\end{ThreePartTable}

\printcredits

\bibliographystyle{cas-model2-names}

\bibliography{bib}



\end{document}